\documentclass[aps,twocolumn,reprint]{revtex4-2}
\usepackage{amsmath}
\usepackage{graphicx}
\usepackage{subfigure}
\usepackage{dcolumn}
\newcolumntype{d}[1]{D{.}{.}{#1}}

\usepackage{bm}
\usepackage{epstopdf}
\usepackage{stmaryrd}
\usepackage{tikz}
\usepackage{lipsum}
\usepackage{pgf}
\usepackage{float}
\usepackage{hyperref}
\usepackage{braket}
\usepackage{tabularx}
\usepackage{appendix}
\usepackage[section]{placeins}
\usepackage[none]{hyphenat}

\begin{document}
	\preprint{APS/123-QED}
	\title{A Semiclassical theory of Quantum Geometry induced Third-order Anomalous Thermal Hall effect}
    
	\author{Manideep Gone}
	\email{22pph001@lnmiit.ac.in}
	\affiliation{Department of Physics, The LNM-Institute of Information Technology, Jaipur 302031, India}
	
	\author{Pankaj Bhalla}
	\email{pankaj.b@srmap.edu.in}
	\affiliation{Department of Physics, SRM University, AP, Andhra Pradesh 522503, India}
	\affiliation{Asian Consortium on Computational Materials Science – Global Research Centre, SRM University, AP, Andhra Pradesh 522503, India}
    
	\author{Nabyendu Das}
	\email{nabyendu@lnmiit.ac.in}
	\affiliation{Department of Physics, The LNM Institute of Information Technology, Jaipur 302031, India}
	
	\begin{abstract}
		Recent works on nonlinear anomalous Hall responses governed by electric field-driven quantum geometry have inspired us to derive thermal analogs. In this paper, we developed a mathematical framework for third-order anomalous thermal Hall response within a semiclassical treatment of Bloch electrons, viewed as heat carriers under an applied thermal field. We derived the first- and second-order thermal field-induced positional shifts of the heat carrier's wave packet and the associated Berry connections. These quantities pertain to thermally weighted band geometric properties, such as the thermal Berry connection polarization and the thermal Berry connection polarizability tensor. The thermal weighted band geometrical quantites are central for understanding nonlinear thermal Hall responses. Using the semiclassical Boltzmann transport formalism, we evaluate the third-order thermal Hall conductivity for two prototype systems: a gapped Dirac model and a Rashba spin orbit-coupled model, with and without time-reversal symmetry, respectively. These conductivities include both intrinsic and extrinsic contributions to the transport heat current, which can be measured experimentally. Our results show that nonlinear thermal responses are sensitive to the gap and chemical potential in the Dirac model, whereas the Rashba spin-orbit model is sensitive to chemical potential, identifying these as potential experimental control parameters. The low-temperature divergence in the third-order thermal Hall response cancels when the geometrical contributions from the two bands are equal and opposite in sign.

	\end{abstract}
	
	\maketitle
	

	\section{Introduction}
		\label{sec:Introduction}
	The manifestation of quantum geometry in various condensed matter systems has drawn considerable attention in recent years \cite{1.1984,2.PhysRevLett.62.2747,3.PhysRevLett.49.405,4.PhysRevLett.61.2015,5.RevModPhys.82.1959}. In condensed matter physics, the underlying geometrical structures of the Bloch states are being understood through quantum geometry tensor (QGT)\cite{5.b.Provost1980,fubini1904sulle,Study1905}. It consists of two parts: a real part known as quantum metric and an imaginary part known as Berry curvature. The quantum metric describes the distance between two neighboring quantum states where as Berry curvature describes the geometric phase structures of the Bloch states (quantum states under periodic crystal potential). The change in the geometric phase between  Bloch states are described by Berry connection. The closed loop integral of it gives Berry phase and curl of it gives Berry curvature. A fascinating class of materials know as chern insulators (topological materials) has been well understood through quantum geometric structures~\cite{9.RevModPhys.82.3045,10.RevModPhys.83.1057,11.RevModPhys.88.021004}. Also these underlying quantum geometric structures explain phenomena like adiabatic charge pumping~\cite{12.PhysRevB.27.6083}, the modern theory of polarization, magnetization \cite{6.PhysRevB.47.1651,7.RevModPhys.66.899,8.PhysRevLett.95.137205} and various Hall-like transport phenomena related to transverse flow of the elementary excitations at low temperature quantum regime \cite{13.Yasuda2016,14.Huimin2025,15.PhysRevLett.93.096806,16.PhysRevLett.102.186602,17.PhysRevLett.102.186601,18.PhysRev.95.1154}. The finite Berry curvature in the system leads to an anomalous velocity for the electrons when an electric field is applied in semiclassical treatments. This anomalous velocity plays a cricual role in various types of Hall responses, such as the anomalous Hall effect (AHE)~\cite{19.Onoda2002,20.PhysRevLett.88.207208,21.RevModPhys.82.1539,22.PhysRevLett.126.256601}, the quantum spin Hall effect (QSHE) \cite{23.Ghiasi2025,24.RevModPhys.87.1213,25.PhysRevLett.95.146802,26.Bernevig2006}, and the valley Hall effect (VHE) \cite{27.Rycerz2007,28.PhysRevLett.99.236809,29.Tahir2013,30.PhysRevB.111.094411}. In this scenario, the Hall responses are linear, i.e., they are directly proportional to the applied field, and the Berry curvature determines the corresponding transport coefficients. Berry curvature-driven Hall responses are crucial for understanding transport in chern insulators at topological phase transitions \cite{31.Weng2015}. Moreover, these topological phase transitions are connected via symmetries and the topology  of electronic bands. For example, a magnetic order is required to break time-reversal symmetry (TRS) in the AHE, whereas in the integer quantum Hall effect (IQHE), an external strong magnetic field is used to achieve the same. On the other hand, QSHE and VHE arise due to TRS. In addition to Berry curvature, the real part of QGT i.e., quantum metric, is related to nonlinear Hall responses \cite{31.1.PhysRevLett.112.166601,31.2.PhysRevB.91.214405,31.3.PhysRevB.103.045401,31.4.PhysRevLett.129.086602}. The underlying symmetries modifies the quantum metric to probe different geometrical quantities, which can leads to nonlinear Hall responses. For example, Berry curvature dipole (a first-order moment of Berry curvature) directs a second-order Hall response in systems with broken inversion symmetry (IS) and a preserved TRS \cite{32.PhysRevLett.115.216806,33.Morimoto2016,34.Sinha2022,35.PhysRevB.103.L201202}. Another geometric quantity, called Berry connection polarization (BCP) arising from the quantum metric, gives rise to third-order Hall responses in systems with both IS and TRS~\cite{36.Lai2021,37.PhysRevB.105.045118,38.PhysRevB.107.245141}. In addition to BCP, the Berry connection polarizability tensor (BPT) also causes third-order Hall responses in systems with broken TRS~\cite{38.2.PhysRevB.107.075411}. In all these cases, the electric field modifies the Bloch states by interband mixing through changing the crystal momentum $\hbar\mathbf{k}\to\hbar\mathbf{k}-e\mathbf{E}$ in the Hamiltonian. Thus each symmetry class generate distinct geometrical quantites leading to non-linear electrical Hall transport phenomena.\\
	
     So far, the effects of quantum geometrical quantities are related to mechanical forces casued by electric field but a temperature gradient driven Hall transport can also probe the quantum geometry of the Bloch states. The anomalous thermal Hall and Nernst responses are such examples when a Berry phase correction to orbital magnetization are considered at finite temperatures  \cite{38.3.Xiao2006}. In the semiclassical picture, the presence of Berry phase renders the equations of motion into a non-canonical form, resulting in the violation of Liouville's theorem~\cite{39.PhysRevB.53.7010,40.PhysRevB.59.14915,41.PhysRevD.37.441,42.PhysRevA.44.5239,43.Panati2003}. But a modified phase-space volume and density of states through quantum geometric aspects not only conserve Liouville's theorem but also explain the AHE and orbital magnetization \cite{44.PhysRevLett.95.137204}. Thus, the geometrical aspects arise naturally at finite temperatures in terms of  intrinsic magnetic moments supporting the existing transport relations of Onsager, Einstein, and Mott \cite{1931PhRv...37..405O,Marder2010-vk}. Apart from these, the interaction of thermal gradient in the absence of mechanical forces leads to various thermal transport phenomena. Studies also found that the linear thermal Hall effect in magnons is related to Berry curvature \cite{59.PhysRevB.84.184406,60.PhysRevB.85.134411}. Recent studies on nonlinear thermal Hall responses are related to geometric quantities such as the Berry curvature dipole and the thermal Berry connection polarization (T-BCP) \cite{61.PhysRevB.111.165424,62.PhysRevResearch.4.013186,63.PhysRevB.107.245426,64.Li2024}. However, a theoretical description of these effects faces serious challenges because a temperature gradient is a statistical force. A thermal gradient primarly describes how the occupation of states varies  in space and does not correspond to any mechanistic perturbation on a single particle hamiltonian. So in semiclassical treatments, using the Boltzmann transport equation (BTE), the drift term $\boldsymbol{v_{\boldsymbol{k}}}\cdot \boldsymbol{\nabla}_{\boldsymbol{r}} f^{(0)}$ can be written as effective thermal force as $\boldsymbol{F}_T\cdot \boldsymbol{v}_{\boldsymbol{k}}\frac{\partial f^{(0)}}{\partial\epsilon_{\boldsymbol{k}}}$ where $\boldsymbol{v_{\boldsymbol{k}}}$ is the group velocity, $f^{(0)}$ is an equilibrium  distribution function and $\boldsymbol{F}_T=-(\epsilon_{n,\boldsymbol{k}}-\mu)\frac{\boldsymbol{\nabla}T}{T}$ is the thermal force which has the same mathematical structure of the real force with coupling term as heat charge $(\epsilon_{\boldsymbol{k}}-\mu)$. This analogue fails for the higher-order corrections to the distribution function because the coupling terms only capture the heat charge of a single band and primarily  fails to capture the interband mixing heat charges. Due to the introduction of the thermal gradient as a mechanical force, Boltzmann diffusion force in the wave-packet dynamics gives no controlled way to obtain interband thermal induced corrections to the band geometry. Therefore, a standard way to replace a effect of thermal gradient in the Hamiltonian is either Luttinger's scalar potential approach or Tatara's vector potential approach \cite{78.PhysRev.135.A1505,66.PhysRevLett.114.196601}. Luttinger's scalar approach introduces an auxilliary graviational potential that couples to the energy densities to formulate the thermal transport driven by temperature gradient and later Tatara extended it by using vector potential approach. But both of these theories need an additional treatment of  circulating equilibrium currents and Bloch-band geometry respectively and cannot be extended reliably to nonlinear order.
	 
	In this work, we develop a mathematical framework for third-order anomalous thermal Hall response within a semiclassical picture, using the Boltzmann equations under the relaxation-time approximation. In Sec.(\ref{sec:Mathematical framework}), we used the semi-classical theory of Bloch electrons as heat carrier and corrected the heat carrier's wave packet up to second-order in field using Tatara's vector potential approach, which couples to the position gauge. This approach leads to associated thermal-weighted band geometric quantities arise from the first- and second-order positional shifts \cite{31.1.PhysRevLett.112.166601}. The last two parts of Sec. {\ref{sec:Mathematical framework}} consist of corrections to the equilibrium distribution function using Boltzmann's approach and account for the equilibrium circulating currents through correction in orbital magetization currents, leads to third-order transport current densities. In Sec.(\ref{sec:Model Hamiltonian}), we evaluate the third-order thermal Hall conductivity on the gapped Dirac model and the Rashba spin-orbit coupling model. In the last section, results and conclusions are discussed.

	\section{Mathematical framework}
	\label{sec:Mathematical framework}
	\subsection{Semiclassical approach}
	Using thermal vector potential (TVP) theory  by Tatara, the effect of thermal field is described by a modified  Luttinger Hamiltonian as follows \cite{64.Li2024,65.PhysRevB.106.035148,66.PhysRevLett.114.196601}:
	\begin{equation}
		H_{L}=-\int d^3r \boldsymbol{J}_{q}(\boldsymbol{r},t)\cdot\boldsymbol{A}_{T}(\boldsymbol{r},t),
	\end{equation}
	where $\boldsymbol{J}_{q}$ is the heat current density \cite{67.PhysRevB.55.2344} and $\boldsymbol{A}_{T}$ is the TVP, which satisfies the relation as:
	\begin{equation}
	\boldsymbol{E}_{T}=	-\frac{\partial \boldsymbol{A}_{T}(\boldsymbol{r},t)}{\partial t}=-\frac{\boldsymbol{\nabla_r}T}{T}.
	\end{equation}
     Here, $\boldsymbol{E}_{T}$ represents the thermal field. To study thermal transport, we will apply the TVP theory to a system described by the total Hamiltonian $H_{T}=H_{0}+H^{'}$, where $H_{0}$ is the unperturbed part of the Hamiltonian that satisfies $H_{0}|u_n({\bm k}) = \varepsilon_{n}|u_n({\bm k})$ with $|u_n({\bm k})$ the Bloch state of electron, and the effects of $\boldsymbol{E}_T$ are incorporated in the perturbed part of the Hamiltonian
	\begin{equation}
		H^{'}= -\frac{1}{2} \Big\{(H_{0}-\mu I),\hat{\boldsymbol{r}}\Big\}\cdot\boldsymbol{E}_{T},
	\end{equation}
	where $\{\cdot , \cdot \}$ represents anti-commutation, $\hat{\boldsymbol{r}}$ is position unit vector of an electron and $\mu$ is the chemical potential.\\
    Under the influence of perturbing field $\boldsymbol{E}_{T}$, the normalized wavepacket of heat carrier is corrected up to the second-order in thermal field $\mathcal{O}(\boldsymbol{E}_{T}^{2})$, is:
	%
    %
	\begin{equation}\label{eq:4}
		\begin{split}
			\ket{\Psi}=\int_{k}e^{ik \cdot r}&\Bigg(C_{n}^{(0)}(\boldsymbol{k}\ket{u_{n}(\boldsymbol{k})}\\
            &
            +\sum_{m\neq n}[C_{m}^{(1)}(\boldsymbol{k})+C_{m}^{(2)}(\boldsymbol{k})]\ket{u_{m}(\boldsymbol{k})}\Bigg).
		\end{split}
	\end{equation}
    Here, $C_{n}^{(0)}(\boldsymbol{k})$ is the zeroth-order, field-independent coefficient follows $|C_{n}^{(0)}(\boldsymbol{k})|^2=\delta(\boldsymbol{k}-\boldsymbol{k}_{c})$. Here, $\boldsymbol{k}_c$ represents the peak of the heat carrier's wavepacket in momentum space.
    The wave packet coefficients $C_{m}^{(1)}(\boldsymbol{k})$ and $C_{m}^{(2)}(\boldsymbol{k})$ are the first- and second-order terms with respect to the thermal field $\boldsymbol{E}_{T}$. Both of these coefficients can be derived by solving the time-dependent Schrodinger equation and are related to field independent coefficient $C_{n}^{(0)}(\boldsymbol{k})$ (refer Appendix \ref{app:A} for more details). The first-order coefficient $C_{m}^{(1)}(\boldsymbol{k})$ is:
    \begin{equation}
			C_{m}^{(1)}(\boldsymbol{k})=\mathcal{M}^{T}_{mn}C_{n}^{(0)}(\boldsymbol{k}),
	\end{equation}
	where
	\begin{equation}
		\mathcal{M}^{T}_{nm}=-\frac{1}{2}\boldsymbol{E}_T\cdot\frac{(\epsilon_{m,\boldsymbol{k}}^{(0)}-\mu)+(\epsilon_{n,\boldsymbol{k}}^{(0)}-\mu)}{\epsilon_{m,\boldsymbol{k}}^{(0)} - \epsilon_{n,\boldsymbol{k}}^{(0)}}\boldsymbol{\mathcal{R}}_{nm}.
	\end{equation}
	Here, $\epsilon_{m,\boldsymbol{k}}^{(0)}$ is the unperturbed energy. 
    $\boldsymbol{\mathcal{R}}_{mn}=\bra{u_{m}(\boldsymbol{k})}i\nabla_{\boldsymbol{k}}\ket{u_{n}(\boldsymbol{k})}$ is the Berry connection.  The superscript $T$ on $\mathcal{M}_{nm}^{T}$ indicates to a thermal weighted quantity. The second-order coefficient $C_{n}^{(2)}(\boldsymbol{k})$ is given as:
	\begin{equation}\label{eq:7}
			\begin{split}
				C_{m}^{(2)}(\boldsymbol{k})=&-\frac{1}{2}\boldsymbol{E_{T}}\Bigg[\sum_{p\neq n}\frac{\Big(\epsilon_{m,\boldsymbol{k}}^{(0)}+\epsilon_{p,\boldsymbol{k}}^{(0)}-2\mu\Big)}{\epsilon_{nm}}\boldsymbol{\mathcal{R}_{mp}}\mathcal{M}^T_{pn}\\&+\frac{2(\epsilon_{m,\boldsymbol{k}}^{(0)}-\mu)}{\epsilon_{nm}}i\partial_{\boldsymbol{k}}\mathcal{M}^{T}_{mn}+\frac{\mathcal{M}^T_{mn}}{\epsilon_{nm}}i\partial_{\boldsymbol{k}}(\epsilon_{m,\boldsymbol{k}}^{(0)}-\mu)\\&
				+\boldsymbol{E_{T}}\frac{\mathcal{M}^{T}_{mn}}{\epsilon_{nm}}\Big((\epsilon_{m,\boldsymbol{k}}^{(0)}-\mu)i\partial_{\boldsymbol{p}}-(\epsilon_{n,\boldsymbol{k}}^{(0)}-\mu)r_c\Big)\Bigg]\\&C_{n}^{(0)}(\boldsymbol{k})
			\end{split}
		\end{equation}
	where $r_c$ is the center of mass position of the carrier wavepacket in real space.\\
	
	 To ensure the normalization of heat carrier's wavepacket up to the second-order  coefficients, $\delta C_{n}^{(2)}(\boldsymbol{k})$  a second-order correction in terms of thermal field $\boldsymbol{E}_{T}$ is added to zeroth-order coefficient and $\delta C_{n}^{(2)}(\boldsymbol{k})$ is given as  \cite{31.2.PhysRevB.91.214405}:
	\begin{equation}
		\delta C_{n}^{(2)}(\boldsymbol{k})=	\sum_{m\neq n}\frac{\mathcal{M}^{T}_{nm}\mathcal{M}^{T}_{mn}}{2}C_{n}^{(0)}(\boldsymbol{k}).
	\end{equation}
   The applied field $\boldsymbol{E}_{T}$ will induce a thermal field-dependent positional shift to the center of mass position $\boldsymbol{r}_c$. Using Eq.~(\ref{eq:4}), $\boldsymbol{r}_c$ can be given as \cite{38.2.PhysRevB.107.075411}:
	
	\begin{equation}
		\boldsymbol{r}_c \equiv \bra{\Psi}\hat{\boldsymbol{r}}\ket{\Psi}=\partial_{\boldsymbol{k}_c}\gamma+\boldsymbol{\mathcal{R}}_{n} + \boldsymbol{\mathcal{R}}_{n}^{(1)} +\boldsymbol{\mathcal{R}}_{n}^{(2)},
	\end{equation} 
	where $\gamma=$$-$arg$(C_{n}^{(0)}(\boldsymbol{k}))$. $\boldsymbol{\mathcal{R}}_{n} \equiv\boldsymbol{\mathcal{R}}_{nn}=\bra{u_{n}(\boldsymbol{k})}i\nabla_{\boldsymbol{k}_c}\ket{u_{n}(\boldsymbol{k})}$ is the intra-band Berry connection, by taking the curl gives conventional Berry curvature $\Omega_{n,\boldsymbol{k}}^{(0)}$. The first-order positional shift $\boldsymbol{\mathcal{R}}_{n}^{(1)}$ is given by (details in Appendix.(\ref{app:B})):
    \begin{equation}\label{eq:10}
     \boldsymbol{\mathcal{R}}_{n}^{(1)}=-Re\sum_{m\neq n}\Big[\frac{(\epsilon_{n,\boldsymbol{k}}^{(0)}-\mu)+(\epsilon_{m,\boldsymbol{k}}^{(0)}-\mu)}{\epsilon_{nm}}\boldsymbol{\mathcal{R}}_{nm}\boldsymbol{\mathcal{R}}_{mn}\Big]\cdot\boldsymbol{E}_{T},
    \end{equation}
    
	expressing the first-order positional shift in terms of thermal field $\boldsymbol{E}_{T}$ by defining $\boldsymbol{\mathcal{R}}_{n}^{\alpha,(1)}\equiv \mathcal{G}^{T}_{n,\alpha\beta} \boldsymbol{E}_{T,\beta}$ where, $\mathcal{G}^{T}_{0,\alpha\beta}$ is the thermal weighted Berry connection polarization (T-BCP) and is given as 
	\begin{equation}\label{eq:11}
		\mathcal{G}^{T}_{n,\alpha\beta}=-Re\sum_{m\neq n}\Big[\frac{(\epsilon_{m,\boldsymbol{k}}^{(0)}-\mu)+(\epsilon_{n,\boldsymbol{k}}^{(0)}-\mu)}{\epsilon_{nm}}\boldsymbol{\mathcal{R}}_{mn}^{\alpha}\boldsymbol{\mathcal{R}}_{nm}^{\beta}\Bigg].
	\end{equation}
	Here, $\boldsymbol{\mathcal{R}}_{mn}^{\alpha}=\bra{u_{m}(\boldsymbol{k})}i\partial_{\alpha}\ket{u_{n}(\boldsymbol{k})}$ where $\partial_{\alpha}\equiv\partial/\partial k_{c}^{\alpha}$. T-BCP arises from the coupling  between thermal field and the thermal weighted quantum metric $\text{Re}\sum_{m \neq n}\boldsymbol{\mathcal{R}}_{mn}^{\alpha}\boldsymbol{\mathcal{R}}_{nm}^{\beta}$ \cite{68.PhysRevLett.131.240001}.\\
	
	In contrast to the electric field-dependent second-order positional shift, the thermal field-dependent second-order positional shift cannot be incorporated in a standard gauge choice $\boldsymbol{r}_c-\partial_{\boldsymbol{k}_c}\gamma=\boldsymbol{\mathcal{R}_{n}}$ \cite{38.2.PhysRevB.107.075411,40.PhysRevB.59.14915}. Because of this reason nonphysical terms appears in the calculation. In an electric field case, the electron carries momentum $\boldsymbol{k}$ and an independent electric charge $e$. However in the thermal field case, the electron carries a heat charge $(\epsilon_{n,\boldsymbol{k}}^{(0)}-\mu)$ which depends on momentum $\boldsymbol{k}$. Hence, the electric charge doesn't  affects the band-geometric structure, where as band geometry is sensitive to heat charge, leading  to nonphysical term in the second-order positional shift. Incorporating certain gauge choice will resolve this nonphysical terms in the calculations \cite{69.gopalakrishnan2026intrinsicanomalousthermalhall}. Therefore, the second-order positional shift with a gauge choice $\boldsymbol{E}_{T}\cdot \partial_{\boldsymbol{k_c}}\gamma=0$ is given as follows (details in Appendix.(\ref{app:B})):

	\begin{figure*}
	    \begin{equation}\label{eq:12}
		\begin{split}
			\boldsymbol{\mathcal{R}}_{n}^{(2)}=&Re\sum_{m \neq n}\Bigg[\frac{2(\epsilon_{n,\boldsymbol{k}}^{(0)}-\mu)}{\epsilon_{nm}} \boldsymbol{\mathcal{R}}_{nm} \mathcal{M}_{mn}^{T} \boldsymbol{E}_{T} \cdot \boldsymbol{\mathcal{R}}_{nn}+ \mathcal{M}^{T}_{nm}\mathcal{M}^{T}_{mn}\boldsymbol{\mathcal{R}}_{nn}\Bigg]
			-Re\sum_{m \neq n}^{p \neq n}\Bigg[\frac{(\epsilon_{m,\boldsymbol{k}}^{(0)}+\epsilon_{p,\boldsymbol{k}}^{(0)}-2\mu)}{\epsilon_{nm}}\boldsymbol{\mathcal{R}}_{nm} \boldsymbol{E}_{T} \cdot \boldsymbol{\mathcal{R}}_{mp} \mathcal{M}_{pn}^{T}\\&
            +\mathcal{M}^{T}_{nm}\boldsymbol{\mathcal{R}}_{mp}\mathcal{M}^{T}_{pn}\Bigg]
			-Re\sum_{m \neq n}\Bigg[\mathcal{M}^{T}_{nm}i\partial_{\boldsymbol{k}_c} \mathcal{M}^{T}_{mn}
			+\frac{(\epsilon_{m,\boldsymbol{k}}^{(0)}-\mu)}{\epsilon_{nm}}\boldsymbol{\mathcal{R}}_{nm}  \boldsymbol{E}_{T} \cdot i\partial_{\boldsymbol{k}_c}\mathcal{M}_{mn}^{T}
			-\frac{(\epsilon_{m,\boldsymbol{k}}^{(0)}-\mu)}{\epsilon_{nm}}
            \mathcal{M}_{mn}^{T}
			\boldsymbol{E}_{T} \cdot i\partial_{\boldsymbol{k}_c}\boldsymbol{\mathcal{R}}_{nm}\Bigg]\\&
            -Re\sum_{m \neq n}\Bigg[\frac{\mathcal{M}^{T}_{mn}}{\epsilon_{nm}}\mathcal{R}_{nm}\boldsymbol{E}_{T}\cdot i\partial_{\boldsymbol{k}_c}\epsilon_{m,\boldsymbol{k}}^{(0)}
            -\mathcal{M}^{T}_{mn}\mathcal{R}_{nm}\boldsymbol{E}_{T}\cdot i\partial_{\boldsymbol{k}_c}\Bigg(\frac{\epsilon_{m,\boldsymbol{k}}^{(0)}-\mu}{\epsilon_{nm}}\Bigg)\Bigg].
		\end{split}
	\end{equation}
	\end{figure*}
    By defining the second-order positional shift in terms of thermal field $\boldsymbol{E}_{T}$, $\boldsymbol{R}_{n}^{\alpha,(2)}\equiv \mathcal{T}_{n,\alpha\beta\gamma}^{T}\boldsymbol{E}_{T,\beta}\boldsymbol{E}_{T,\gamma}$ where, $\mathcal{T}_{n,\alpha\beta\gamma}^{T}$ is the thermal weighted second-order Berry-connection polarizability tensor (T-BPT) and is given as:
	
	\begin{equation}\label{eq:13}
		\begin{split}
			\mathcal{T}_{n,\alpha\beta\gamma}^{T}=&Re\sum_{m \neq n}\Bigg[\frac{2(\epsilon_{n,\boldsymbol{k}}^{(0)}-\mu)}{\epsilon_{nm}}\boldsymbol{\mathcal{R}}_{nm}^{\alpha}\mathcal{M}_{mn}^{T,\gamma} \mathcal{\boldsymbol{R}}_{nn}^{\beta}\\&
			\hspace{4cm}+\mathcal{M}^{T,\beta}_{nm}\mathcal{M}^{T,\gamma}_{mn}\mathcal{R}_{nn}^{\alpha}\Bigg]\\&
			-Re\sum_{m \neq n, p \neq n}\Bigg[\mathcal{M}^{T,\beta}_{nm}\mathcal{R}_{mp}^{\alpha}\mathcal{M}^{T,\gamma}_{pn}\\&
			\hspace{1cm}+\frac{(\epsilon_{m,\boldsymbol{k}}^{(0)}+\epsilon_{p,\boldsymbol{k}}^{(0)}-2\mu)}{\epsilon_{nm}}\boldsymbol{\mathcal{R}}_{nm}^{\alpha} \boldsymbol{\mathcal{R}}_{mp}^{\beta}\mathcal{M}_{pn}^{T,\gamma}\Bigg]\\&
			-Re\sum_{m \neq n}\Bigg[\mathcal{M}^{T,\beta}_{nm}i\partial_{\alpha}\mathcal{M}^{T,\gamma}_{mn}\\&\hspace{2.5cm}+\frac{(\epsilon_{m,\boldsymbol{k}}^{(0)}-\mu)}{\epsilon_{nm}}\boldsymbol{\mathcal{R}}_{nm}^{\alpha} i\partial_{\beta}\mathcal{M}_{mn}^{T,\gamma}\\& \hspace{2.5cm}-\frac{(\epsilon_{m,\boldsymbol{k}}^{(0)}-\mu)}{\epsilon_{nm}}\mathcal{M}_{mn}^{T,\gamma}
			i\partial_{\beta}\boldsymbol{\mathcal{R}}_{nm}^{\alpha}\Bigg]\\&
        -Re\sum_{m \neq n}\Bigg[\frac{\mathcal{M}^{T,\gamma}_{mn}}{\epsilon_{nm}}\mathcal{R}^{\alpha}_{nm}i\partial_{\beta}\epsilon_{m,\boldsymbol{k}}^{(0)}\\&
            \hspace{1.5cm}-\mathcal{M}^{T,\gamma}_{mn}\mathcal{R}^{\alpha}_{nm} i\partial_{\beta}\Bigg(\frac{\epsilon_{m,\boldsymbol{k}}^{(0)}-\mu}{\epsilon_{nm}}\Bigg)\Bigg].\\
		\end{split}
	\end{equation}
	 The effects of the first- and the second-order positional shifts are manifested in the thermal-field corrected Berry curvature for $n^{th}$-band as:
	\begin{equation}
		\tilde{\Omega}_{n,\boldsymbol{k}}=\Omega_{n,\boldsymbol{k}}^{(0)}+\Omega_{n,\boldsymbol{k}}^{(1)}+\Omega_{n,\boldsymbol{k}}^{(2)}
	\end{equation}
	where
	\begin{equation}
		\Omega_{n,\boldsymbol{k}}^{(1)}=\boldsymbol{\nabla_k}\times\boldsymbol{\mathcal{R}}_n^{(1)}, \qquad \Omega_{n,\boldsymbol{k}}^{(2)}=\boldsymbol{\nabla_k}\times\boldsymbol{\mathcal{R}}_n^{(2)}.
	\end{equation}
	Furthermore, using the semi-classical theory the $n^{th}$-band energy is corrected till third-order as follows:
	\begin{equation}
		\tilde{\epsilon}_{n,\boldsymbol{k}}= \sum_{i=0}^{3} \epsilon_{n,\boldsymbol{k}}^{(i)},
	\end{equation}
	with $\epsilon_{n,\boldsymbol{k}}^{(1)}=0$ \cite{38.PhysRevB.107.245141,31.1.PhysRevLett.112.166601}. The second- and third-order energy corrections in terms of thermal field $\boldsymbol{E}_{T}$ is given as (details in Appendix.(\ref{app:C})):
	\begin{equation}\label{eq:17}
		\epsilon_{n,\boldsymbol{k}}^{(2)}=-\frac{1}{2}Re\sum_{m \neq n}\Bigg[\Big(\epsilon_{n,\boldsymbol{k}}^{(0)}+\epsilon_{m,\boldsymbol{k}}^{(0)}-2\mu\Big)\mathcal{G}^{T}_{n,\alpha\beta}\Bigg]\boldsymbol{E}_{T,\alpha} \boldsymbol{E}_{T,\beta},
	\end{equation}
	\begin{equation}\label{eq:18}
		\begin{split}
			\epsilon_{n,\boldsymbol{k}}^{(3)}&=3Re\sum_{m \neq n}\Bigg[\sum_{p \neq n}\Big(\frac{\epsilon_{m,\boldsymbol{k}}^{(0)}+\epsilon_{p,\boldsymbol{k}}^{(0)}-2\mu}{2}\Big)\mathcal{M}_{nm}^{T,\alpha}\boldsymbol{\mathcal{R}}_{mp}^{\beta}\mathcal{M}_{pn}^{T,\gamma}\\&
			\hspace{0.3cm}+\mathcal{M}_{nm}^{T,\alpha}\left((\epsilon_{m,\boldsymbol{k}}^{(0)}-\mu)i\partial_{\beta}-(\epsilon_{n,\boldsymbol{k}}^{(0)}-\mu)\boldsymbol{\mathcal{R}}_{nn}^{\beta}\right)\mathcal{M}_{mn}^{T,\gamma}\Bigg]\\&
			\hspace{5.5cm}\boldsymbol{E}_{T,\alpha}\boldsymbol{E}_{T,\beta}\boldsymbol{E}_{T,\gamma}.
		\end{split}
	\end{equation}
	Note that all the geometrical quantities $\mathcal{G}_{n,\alpha\beta}^{T},\boldsymbol{\mathcal{R}}_{mp}$,$\mathcal{M}_{mp}^{T}$ and $\mathcal{T}_{0,\alpha\beta\gamma}^{T}$ are the function of momentum $\boldsymbol{k}$. Because of these thermal weighted geometrical quantities,  the heat carrier's wavepacket of the Bloch electrons gets distorted. This distortion gets the electron to access different $\boldsymbol{k}$-values within the band and also from other bands. This results in virtual transition between the bands causing intraband mixing and leads to higher-order thermal field corrections to the equilibrium distribution function. \\
	  
	  \subsection{Boltzmann approach}
	  
	  To derive the thermal field corrections to the equilibrium distribution function, we follow the semi-classical Boltzmann transport formalism in relaxation time approximation\cite{70.ashcroft1976solid,71.PhysRevLett.119.176804}. To begin with, the Boltzmann transport equation (BTE) is as follows:
	\begin{equation}\label{eq:1}
		\left(\frac{\partial}{\partial t}+\Dot{\boldsymbol{r}} \cdot \boldsymbol{\nabla}_{\boldsymbol{r}} + \Dot{\boldsymbol{k}} \cdot \boldsymbol{\nabla}_{\boldsymbol{k}} \right)g(\boldsymbol{r},\boldsymbol{k},t)= I_{coll},
	\end{equation}
	where $g(\boldsymbol{r},\boldsymbol{k},t)=f^{(0)}+\delta g$ represents the thermal field corrected distribution function. Here, $f^{(0)}$ is equilibrium an Fermi-Dirac distribution function defined as
	$f^{(0)}=[1+e^{\beta(\epsilon^{(0)}_{n,\boldsymbol{k}}-\mu})]^{-1}$,
	where $\beta=1/k_BT$, $\mu$ is chemical potential and $T$ is a temperature of an electron which is function of $\boldsymbol{r}$ and $\delta g= \sum_{i=1}^{n}g^{(i)}$ is the corrections to equilibrium distribution function, where $g^{(i)}$ is the $i^{th}$-order correction to the distribution function, proportional to $\mathcal{O}(\boldsymbol{E}_{T}^{i})$. The collision integral $I_{coll}= -(g(\boldsymbol{r,k},t)-f^{(0)})/\tau$, carries the information about the electron scattering processes with scattering time $\tau$ considered to be constant \cite{52.Nag2020}. Since there are no external electric and magnetic fields, the steady-state BTE in semiclassical dynamics for a thermal field with suitable substitution is as follows:
	
	\begin{equation}\label{eq:6}
		\frac{1}{\hbar}\boldsymbol{\nabla}_{\boldsymbol{k}}\tilde{\epsilon}_{n,\boldsymbol{k}}\cdot\boldsymbol{\nabla}_{\boldsymbol{r}}\left(f^{(0)}+\delta g\right)= -\frac{\delta g}{\tau}.
	\end{equation}
	On solving Eq.(\ref{eq:6}), the corrections to equilibrium distribution function proportional to the thermal field till third-order are as follows:
		
		\begin{equation}\label{eq:21}
				g^{(1)} = \tau 
				\Bigg(\frac{\epsilon_{n,\boldsymbol{k}}^{(0)}-\mu}{T}\Bigg)
				\frac{\partial f^{(0)}}{\partial \epsilon_{n,\boldsymbol{k}}^{(0)}}
				\bm{v}_{n,{\bm k}}^{(0)}\cdot\boldsymbol{\nabla}_{\boldsymbol{r}}T, 
		\end{equation}
		
		\begin{equation}\label{eq:22}
			\begin{split}
				g^{(2)} =& \tau \Bigg[\Bigg(\frac{\epsilon_{n,\boldsymbol{k}}^{(0)}-\mu}{T}\Bigg)\frac{\partial g^{(1)}}{\partial \epsilon_{n,\boldsymbol{k}}^{(0)}}+ \frac{g^{(1)}}{T}\Bigg]\bm{v}_{n,{\bm k}}^{(0)} \cdot \boldsymbol{\nabla}_{\boldsymbol{r}}T,
			\end{split}
		\end{equation}
		
		\begin{equation}\label{eq:23}
			\begin{split}
				g^{(3)}&=\tau \Bigg[\frac{x}{T}\frac{\partial g^{(2)}}{\partial \epsilon_{n,\boldsymbol{k}}^{(0)}}+ \frac{g^{(2)}}{T}\Bigg]\bm{v}_{n,{\bm k}}^{(0)} \cdot \boldsymbol{\nabla}_{\boldsymbol{r}}T\\&+\tau^2 \Bigg[\frac{x}{T^2}\frac{\partial g^{(1)}}{\partial \epsilon_{n,\boldsymbol{k}}^{(0)}}+ \frac{g^{(1)}}{T^2}\Bigg]\bm{v}_{n,{\bm k}}^{(0)} \cdot \boldsymbol{\nabla}_{\boldsymbol{r}}T~~
				\bm{v}_{n,{\bm k}}^{(0)} \cdot \boldsymbol{\nabla}_{\boldsymbol{r}}T\\&
				 +\tau \frac{x}{T}\frac{\partial f^{(0)}}{\partial \epsilon_{n,\boldsymbol{k}}^{(0)}}\bm{v}_{n,{\bm k}}^{(2)}\cdot \boldsymbol{\nabla}_{\boldsymbol{r}}T
			\end{split}     
		\end{equation}
where $x=(\epsilon_{n,\boldsymbol{k}}^{(0)}-\mu)$, $\bm{v}_{n,{\bm k}}^{(0)} = \frac{1}{\hbar}\boldsymbol{\nabla}_{\boldsymbol{k}}\epsilon_{n,\boldsymbol{k}}^{(0)}$, $\bm{v}_{n,{\bm k}}^{(2)} = \frac{1}{\hbar}\boldsymbol{\nabla}_{\boldsymbol{k}}\epsilon_{n,\boldsymbol{k}}^{(2)}$, $g^{(1)},g^{(2)},$ and $g^{(3)}$ represent first-order, second-order and third-order corrections to equilibrium distribution function driven by linear, quadratic and cubic thermal fields respectively. Note that the Berry curvature associated part in Eq.~\eqref{eq:6} vanishes due to vector property $\boldsymbol{\nabla}_{\boldsymbol{r}}T  \cdot (\tilde{\boldsymbol{\Omega}}_{n,\boldsymbol{k}}\times \boldsymbol{\nabla}_{\boldsymbol{r}}T )=0$.

		\subsection{Transport current}
		
		In the semiclassical treatment, heat carrier's wavepacket dynamics involve two components: the center-of-mass position motion and the internal rotation around the center, as described in reference \cite{38.3.Xiao2006}. Both components contribute to the local thermal current density as follows:
		\begin{equation}\label{eq:24}
			\boldsymbol{J_{Q}}= \int[\boldsymbol{dk}]\left(\tilde{\epsilon}_{n,\boldsymbol{k}}-\mu\right)\dot{\boldsymbol{r}}g(\boldsymbol{r},\boldsymbol{k}) + \boldsymbol{\nabla_r} \times \int[\boldsymbol{dk}]f^{(0)}\boldsymbol{m}(\boldsymbol{k}),
		\end{equation}
		where $\int[d\boldsymbol{k}]=\int d\boldsymbol{k}/(2\pi)^2$ and $\boldsymbol{m}(\boldsymbol{k})$ is the orbital magnetic moment. The statistical sum of these moments gives rise to the thermal magnetization current seen in the second term. This current is also called a bound current, which is circular in nature and averages out to zero in the thermodynamic limit. The current from the second term is non-negligible when the temperature varies in space. Since conventional transport studies cannot measure the magnetization currents, for experimental studies, one measures the thermal transport current as given below:
		
		\begin{equation}\label{eq:25}
			\boldsymbol{J}=\boldsymbol{J_{Q}}- \boldsymbol{\nabla_r}\times\boldsymbol{M}_{Q},
		\end{equation}
		where $\boldsymbol{M}_{Q}$ is thermal magnetization density. Note that in this study the particle magnetization is zero because of no mechanical forces. Moreover, the thermal magnetization $\boldsymbol{M}_{Q}$ of heat carrier's wavepacket involves geometric contribution as:

		\begin{equation}\label{eq:26}
			\boldsymbol{M}_Q = \int[\boldsymbol{dk}]f(\boldsymbol{r},\boldsymbol{k})\boldsymbol{m}(\boldsymbol{k}) + \frac{e}{h}\frac{1}{\beta^2}\int[\boldsymbol{dk}]\tilde{\Omega}_{n,\boldsymbol{k}}\cdot S,
		\end{equation}
		where S is given as:
		\begin{equation}\label{eq:27}
			\begin{split}
					S =\frac{\pi^2}{3}+ \beta^2\left(\tilde{\epsilon}_{n,\boldsymbol{k}}-\mu\right)^2g(\boldsymbol{r},\boldsymbol{k})&-\left[ln\left(1+e^{-\beta(\tilde{\epsilon}_{n,\boldsymbol{k}}-\mu)}\right)\right]^2\\&-2Li_{2}\left(1-g(\boldsymbol{r},\boldsymbol{k})\right).
			\end{split}
		\end{equation}
		Here $\pi^2/3$ originates from the Fermi sea which is independent of temperature. At low temperatures it has significant impact on the orbital magnetization currents. The second term of $S$ is the thermal scaled energy contribution which are measured from the chemical potential and are weighted by corrections to equilibrium distribution function.  The logarithm terms related to the entropic corrections which are in grand canonical potential and  term $Li_2$ is the dilogarithmic function related to the quantum statistical correlation between occupied and unoccupied states for a given temperature and  is defined for a complex argument $|z| < 1$ as
		
		\begin{equation*}
			Li_{2}= \sum_{u=1}^{\infty}\frac{z^{u}}{u^2}.
		\end{equation*}
		Upon substitution of local current and thermal magnetization current in Eq.(\ref{eq:11}), the transport thermal current is given as:
		
		\begin{equation}\label{eq:28}
			\boldsymbol{J}= \boldsymbol{J}_{Q}+\boldsymbol{J}_{M}  
		\end{equation}
		
		\begin{equation*}
			\boldsymbol{J}_{Q}=\int[\boldsymbol{dk}]\left(\tilde{\epsilon}_{n,\boldsymbol{k}}-\mu\right)\dot{\boldsymbol{r}}g(\boldsymbol{r},\boldsymbol{k})
		\end{equation*}
		\begin{equation*}
			\begin{split}
				\boldsymbol{J}_{M}=&-\frac{\boldsymbol{\nabla_r} T}{T} \times\frac{e}{h}\frac{1}{\beta^2}\int[\boldsymbol{dk}]\tilde{\Omega}_{n,\boldsymbol{k}}\Bigg( \beta^2\left(\tilde{\epsilon}_{n,\boldsymbol{k}}-\mu\right)^2g(\boldsymbol{r},\boldsymbol{k})\\&\hspace{1cm}+  \frac{\pi^2}{3}-\left[ln\left(1+e^{-\beta(\tilde{\epsilon}_{n,\boldsymbol{k}}-\mu)}\right)\right]^2\\&\hspace{1cm}-2Li_{2}\left(1-g\left(\boldsymbol{r},\boldsymbol{k}\right)\right)\Bigg).
			\end{split}
		\end{equation*}
		where $\boldsymbol{J}_{Q}$ is the new local thermal current and $\boldsymbol{J}_{M}$ is called orbital magnetic current. On considering the corrections to the energy, Berry curvature and corrections to equilibrium distribution functions, the expression for third-order  local thermal current is as follows:
		
		\begin{equation}\label{eq:29}
			\begin{split}
				J_{Q}^{(3)}=& \int\boldsymbol{[dk]}(\epsilon_{n,\boldsymbol{k}}^{(0)}-\mu)\Big[\bm{v}_{n,{\bm k}}^{(3)}f^{(0)}+\bm{v}_{n,{\bm k}}^{(2)}g^{(1)}+\bm{v}_{n,{\bm k}}^{(0)}g^{(3)}\Big]\\&+
				\int\boldsymbol{[dk]}\bm{v}_{n,{\bm k}}^{(0)}\Big[\epsilon_{n,\boldsymbol{k}}^{(2)}g^{(1)}+\epsilon_{n,\boldsymbol{k}}^{(3)}f^{(0)}\Big]\\&
			\end{split}
		\end{equation}
		where $x=(\epsilon_{n,\boldsymbol{k}}^{(0)}-\mu)$, the first part is the contribution of heat charge weighted by the corrected velocities over the corrected distribution function. The second part is due to the anomalous velocities from the thermal field-induced Berry curvatures over the corrected distribution function. The last part is related to the energy corrections combined with corrected distribution functions. The expression for orbital magnetic current is given as :
		
		\begin{equation}\label{eq:30}
		\begin{split}
			\boldsymbol{J}_{M}^{(3)}=&-\frac{\boldsymbol{\nabla_r} T}{T} \times\frac{e}{h}\frac{1}{\beta^2}\int[\boldsymbol{dk}]\Omega_{n,\boldsymbol{k}}^{(2)}\Bigg( \beta^2\left(\epsilon_{n,\boldsymbol{k}}^{(0)}-\mu\right)^2f^{(0)}\\&+\frac{\pi^2}{3}-\left[ln\left(1+e^{-\beta(\epsilon_{n,\boldsymbol{k}}^{(0)}-\mu)}\right)\right]^2-2Li_{2}\left(1-f^{(0)}\right)\Bigg)\\&-
			\frac{\boldsymbol{\nabla_r} T}{T} \times\frac{e}{h}\frac{1}{\beta^2}\int[\boldsymbol{dk}]\Omega_{n,\boldsymbol{k}}^{(1)}\beta^2(\epsilon_{n,\boldsymbol{k}}^{(0)}-\mu)^2g^{(1)}
		\end{split}
	\end{equation}
	where the first term is the intrinsic contribution probed  by T-BPT and the second term is the scattering involved intrinsic contribution probed by T-BCP. 

	\section{Model Hamiltonian}
	\label{sec:Model Hamiltonian}
	
		In this section, we apply our theoretical framework to two distinct model Hamiltonians associated with different symmetric classes, generating a third-order thermal Hall signal with a distant geometric mechanism. The first one is the two-dimensional gapped Dirac model having preserved time-reversal (TRS) and broken IS which retains the rich physics of system such as graphene\cite {72.RevModPhys.82.3045,73.RevModPhys.81.109,74.RevModPhys.83.1057}. The second one is the Rashba spin-orbit coupled model with a magnetic warping term, which breaks TRS and corresponds to the topological insulators with magnetic surface states like Cr-doped Bi$_{2}$Te$_{3}$, Sb$_{2}$Te$_3$, and SrMnBi$_2$ \cite{75.PhysRevLett.103.266801,76.PhysRevB.107.115142}. 
        
		\subsection{Gapped Dirac system}
		The low-energy Hamiltonian of the two-dimensional gapped Dirac model can be written as \cite{37.PhysRevB.105.045118}:
		\begin{equation}
		\mathcal{H}(\boldsymbol{k})= v_{x}k_{x}\sigma_{x}+v_{y}k_{y}\sigma_{y}+\Delta\sigma_{z},
		\end{equation}
		where $v_{i}$ $\left(i=x,y\right)$ is the component of the velocity along the $i^{\text{th}}$-direction, $k_{i}$ is the corresponding momentum, $\Delta$ is the gap parameter at the Dirac spectrum with $2\Delta$ is the gap, and $\sigma_{i}$ $\left(i=x,y,z\right)$ is the Pauli matrices. The dispersion for the corresponding Hamiltonian is:
		\begin{equation}
		E({\bm k})= \lambda\sqrt{v_{x}^2k_{x}^2+v_{y}^2k_{y}^2+\Delta^2}.
		\end{equation}
		Here $\lambda=\pm$ represents the conduction and the valence bands. The corresponding eigenvector is given as:
		\begin{equation}
			\ket{u_{\boldsymbol{k}}^{\pm}}= \frac{1}{\sqrt{2}}\begin{pmatrix}
				\sqrt{1\pm b_{\boldsymbol{k}}}e^{-i\phi}\\
				
				\pm \sqrt{1\mp b_{\boldsymbol{k}}}    \end{pmatrix},
		\end{equation}
		where $b_{\boldsymbol{k}}=\Delta/\epsilon_{0}$, $\epsilon_{0}=\sqrt{v_{x}^2k_{x}^2+v_{y}^2k_{y}^2+\Delta^2}$ and $\phi=\tan^{-1}\left(v_yk_y/v_xk_x\right)$. The  Berry curvature is even function of $k$ but its effect get cancelled between both $\boldsymbol{K}$ and $\boldsymbol{K'}$ valleys in the system. The Berry curvature dipole is odd function of $k$, so the first- and second-order Hall responses vanishes in this system. However in the presence of a thermal gradient a thermal weighted geometric quantity the 
			T-BCP appears and can be calculated from Eq.~(\ref{eq:11}) as follows for $n=1$ conduction band:
			
			\begin{equation}\label{eq:35}
				\mathcal{G}_{1,\alpha\beta}^{T}=\frac{\mu v_x^2v_y^2}{4T\epsilon_{0}^5}\begin{pmatrix}
					k_y^2+\frac{\Delta^2}{v_y^2}& -k_xk_y\\
					-k_xk_y&k_x^2+\frac{\Delta^2}{v_x^2}
				\end{pmatrix}.
			\end{equation}

    \begin{figure*}[htpb]
			\centering
			\subfigure{\includegraphics[width=0.18\textwidth]{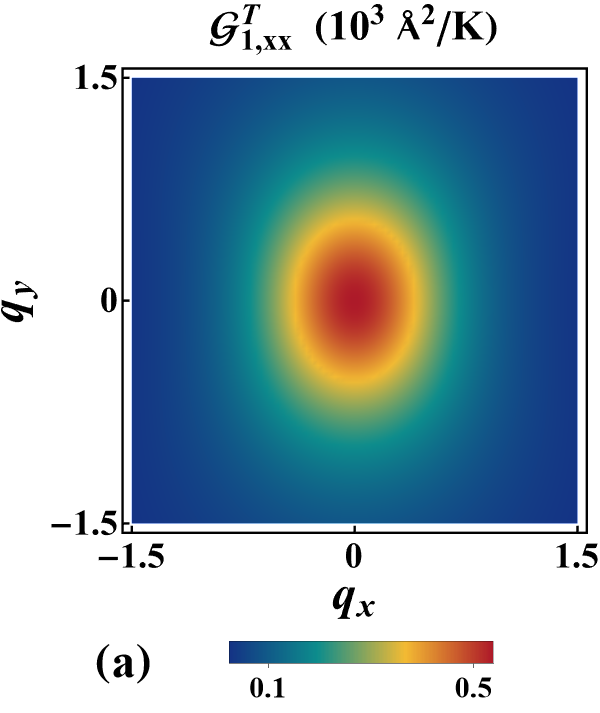}}
			\subfigure{\includegraphics[width=0.18\textwidth]{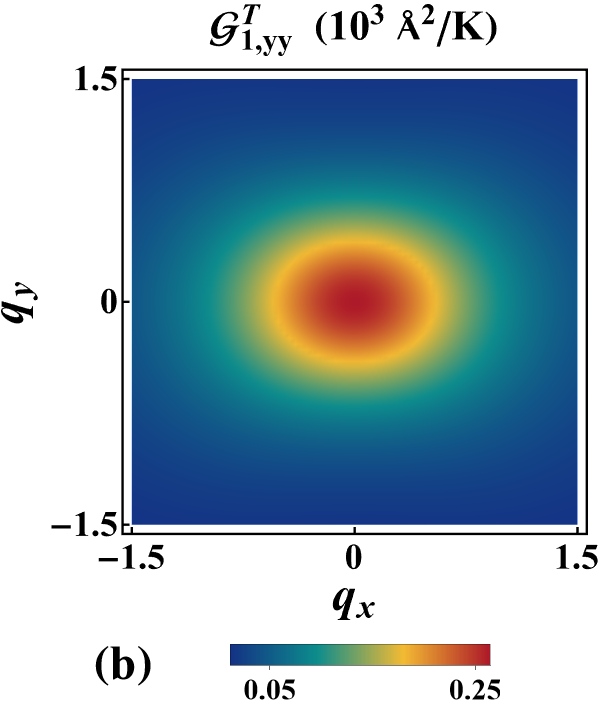}}
			\subfigure{\includegraphics[width=0.18\textwidth]{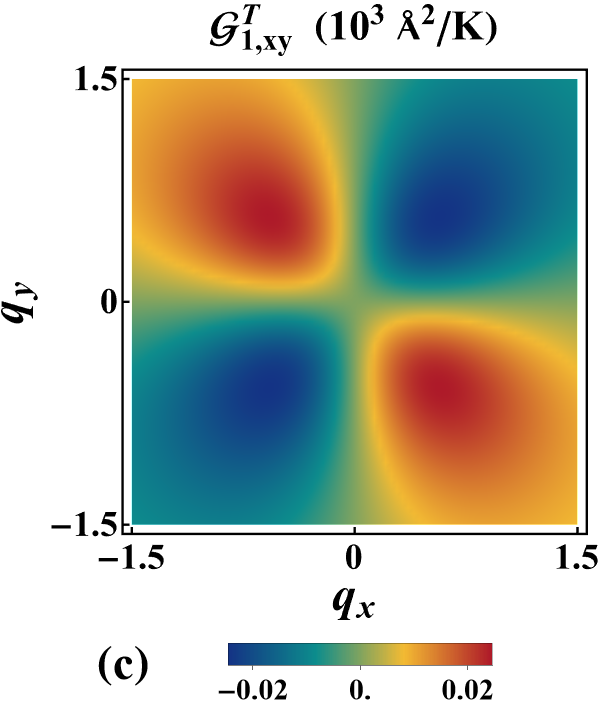}}
			\subfigure{\includegraphics[width=0.18\textwidth]{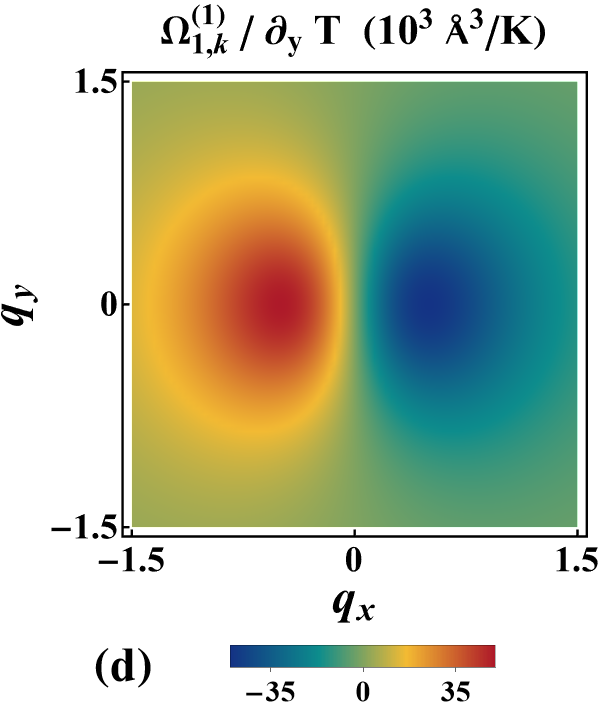}}
			\subfigure{\includegraphics[width=0.18
            \textwidth]{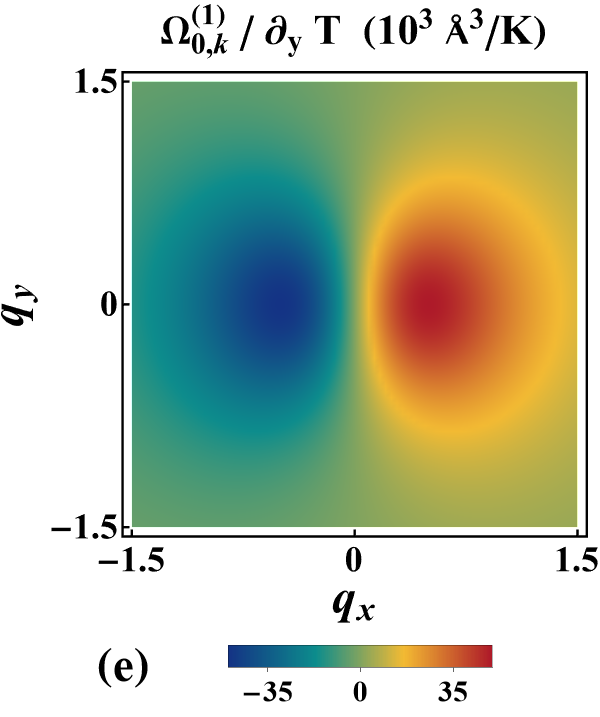}}
			\caption{Pictorial representations of the T-BCP and the thermal field-induced first-order Berry curvature $\Omega_{n,\boldsymbol{k}}^{(1)}$ in a gapped Dirac model. Plots (a)-(c) represents the $\mathcal{G}_{1,xx}^{T}$, $\mathcal{G}_{1,yy}^{T}$ and $\mathcal{G}_{1,xy}^{T}$ components of T-BCP for conduction band. Plots (d) and (e) show the thermal field-induced first-order Berry curvature $\Omega_{0/1,\boldsymbol{k}}^{(1)}$ for valency/conduction band when the thermal field is along y direction. Here $q_x=v_xk_x/\Delta$ and $q_y=v_yk_y/\Delta$ with the values of $v_x=6.58 \text{eV}\cdot\text{Å}$, $v_y=0.7v_x$,$\Delta=20$meV, $T=50$K  and $\mu=$-20meV.}
			\label{fig:1}
		\end{figure*}
	
        		\begin{figure}[htpb]
			\subfigure{\includegraphics[width=0.18\textwidth]{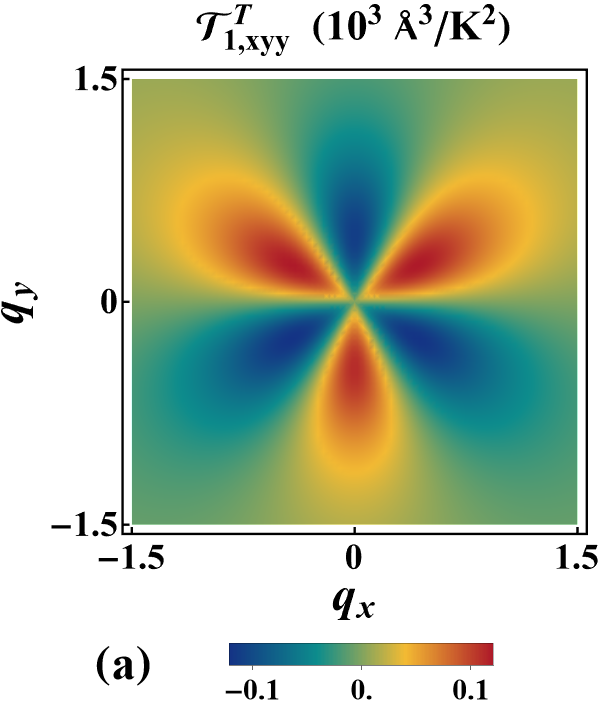}}
			\subfigure{\includegraphics[width=0.18\textwidth]{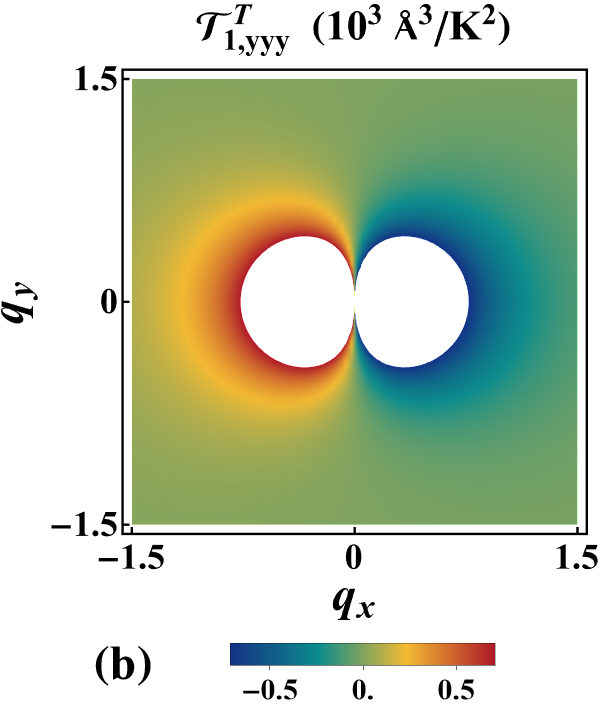}}
			\subfigure{\includegraphics[width=0.18\textwidth]{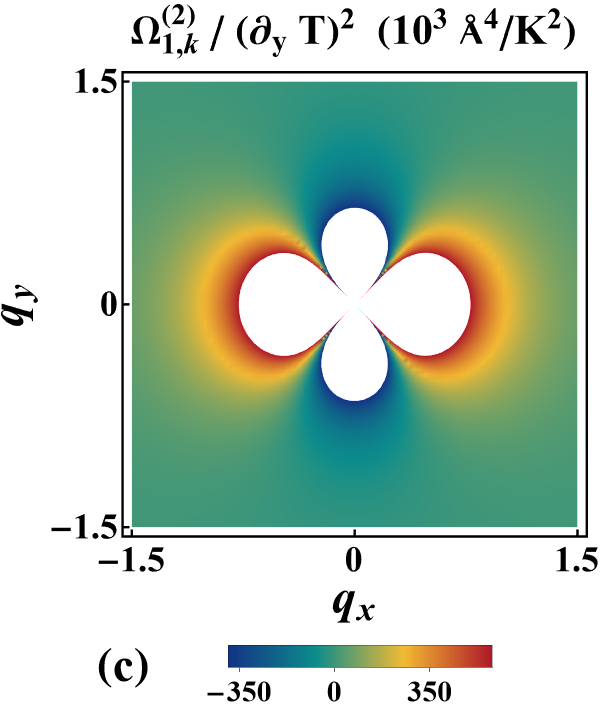}}
            \subfigure{\includegraphics[width=0.18\textwidth]{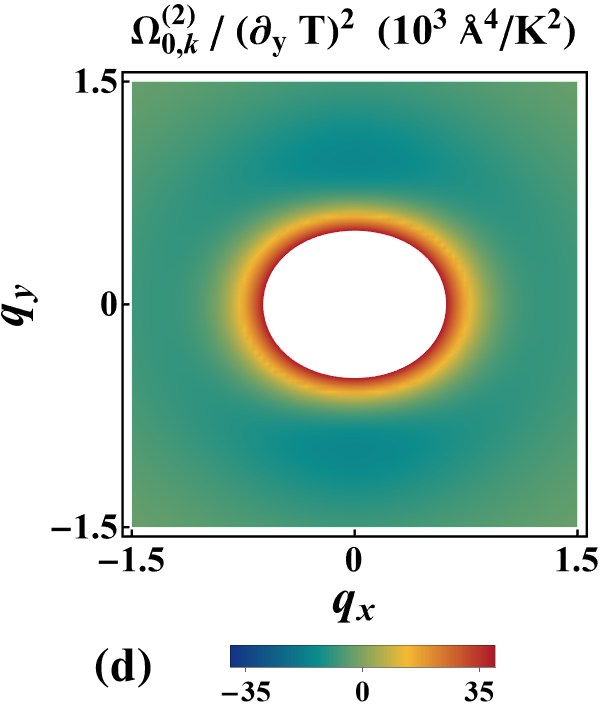}}
			\caption{Pictorial representation of the T-BPT components and the thermal field-induced second-order Berry curvature $\Omega_{n,\boldsymbol{k}}^{(2)}$ in a gapped Dirac model. Plots (a) and (b) represents the $\mathcal{T}_{1,xyy}^{T}$ and $\mathcal{T}_{1,yyy}^{T}$ components of T-BPT for conduction band. Plot (c) and (d) represents the thermal field-induced second-order Berry curvatures $\Omega_{1,\boldsymbol{k}}^{(2)}$ (conduction band) and $\Omega_{0,\boldsymbol{k}}^{(2)}$ (valency band) respectively when the induced field is in y-direction. For all the plots the values are same as in fig.(\ref{fig:1}). The white regions indicate the magnitudes larger than maximum values of blue and red color scales.}
			\label{fig:2}
		\end{figure}
			
			 Through T-BCP a first-order positional shift occurs, resulting a field-induced first-order Berry curvature as follows:
			 
			 \begin{equation}
			\begin{split}
					&\Omega_{0,\boldsymbol{k}}^{(1)}/\partial_y T= \frac{\mu v_{y}^2 v_{x}^2 k_x}{2T\epsilon_0^{5}},  \qquad \Omega_{1,\boldsymbol{k}}^{(1)}/\partial_y T=-\frac{\mu v_{y}^2 v_{x}^2 k_x}{2T\epsilon_0^{5}}
			\end{split}.
		\end{equation}
        
		  Interestingly the components of T-BCP for a two-band model with symmetric energies, $\mu$ plays a significant role in probing T-BCP.  A graphical illustration of the components of T-BCP for conduction band is shown in Fig.(\ref{fig:1}). The $\mathcal{G}_{1,xx}^{T}$ and $\mathcal{G}_{1,yy}^{T}$ components of T-BCP exhibit a elliptical monopole structure near the minimal band gap region, where as $\mathcal{G}_{1,xy}^{T}$ have a quadruple structure.  At the minimal gap, unlike the monopole structure of the Berry curvature, the field-induced Berry curvature exhibits dipole behaviour, which is proportional to chemical potential $\mu$. Furthermore, the orientation of the dipole can also be controlled by the direction of the thermal gradient which is similar to the electrical case \cite{37.PhysRevB.105.045118}. Extending this description to second-order in thermal gradient gives rise to another geometric quantity T-BPT. This generates the second-order positional shift which results in the thermal field-induced second-order Berry curvature. The second-order Berry curvature is expressed as:
        
        \begin{equation*}
            \frac{\Omega_{0,\boldsymbol{k}}^{(2)}}{(\partial_y T)^2}= \frac{\mu v_xv_y^3(\Delta A+\epsilon_{0}B)}{16T^2C^2\epsilon_{0}^8},
        \end{equation*}
        \begin{equation}\label{eq:36}
        \frac{\Omega_{1,\boldsymbol{k}}^{(2)}}{(\partial_y T)^2}= \frac{\mu v_x v_y^3(\Delta A-\epsilon_{0}B)}{16T^2C^2\epsilon_{0}^8}, 
 	\end{equation}
    where the symbols $A=-2\Delta^4(x-y)-\Delta^2C(11x-y)+C^2(-9x+5y)$, $B=2\Delta^4(x-y)+2\Delta^2C(4x-y)+6C^2x$, $C=x+y$ having $x=v_x^2k_x^2$ and $y=v_y^2k_y^2$. A pictorial representation of T-BPT components and field-induced $\Omega_{n,\boldsymbol{k}}^{(2)}$ is show in Fig.(\ref{fig:2}). The components $\mathcal{T}_{1,yyy}^{T}$  exhibits dipole like structure where as $\mathcal{T}_{1,xyy}^{T}$ exhibits six-lobed structure near the minimal band gap region. The thermal field-induced second-order Berry curvature for conduction band $\Omega_{1,\boldsymbol{k}}^{(2)}$ behaves like quadrupole, where as for valency band $\Omega_{0,\boldsymbol{k}}^{(2)}$ behvaes like a elliptical monopole. Here $\Omega_{0,\boldsymbol{k}}^{(2)} \neq-\Omega_{1,\boldsymbol{k}}^{(2)}$ which has a significant effect in third-order anamalous thermal Hall responses.  With the understanding of thermal weighted geometrical quantities and the thermal field-induced $\Omega_{n,\boldsymbol{k}}^{(1)}$ and $\Omega_{n,\boldsymbol{k}}^{(2)}$, the third order anomalous thermal Hall responses for gapped dirac model is evaluated. \\

 \subsubsection{Results and Discussion}

 \begin{figure}[htpb]
			\centering
			\subfigure{\includegraphics[width=0.348\textwidth]{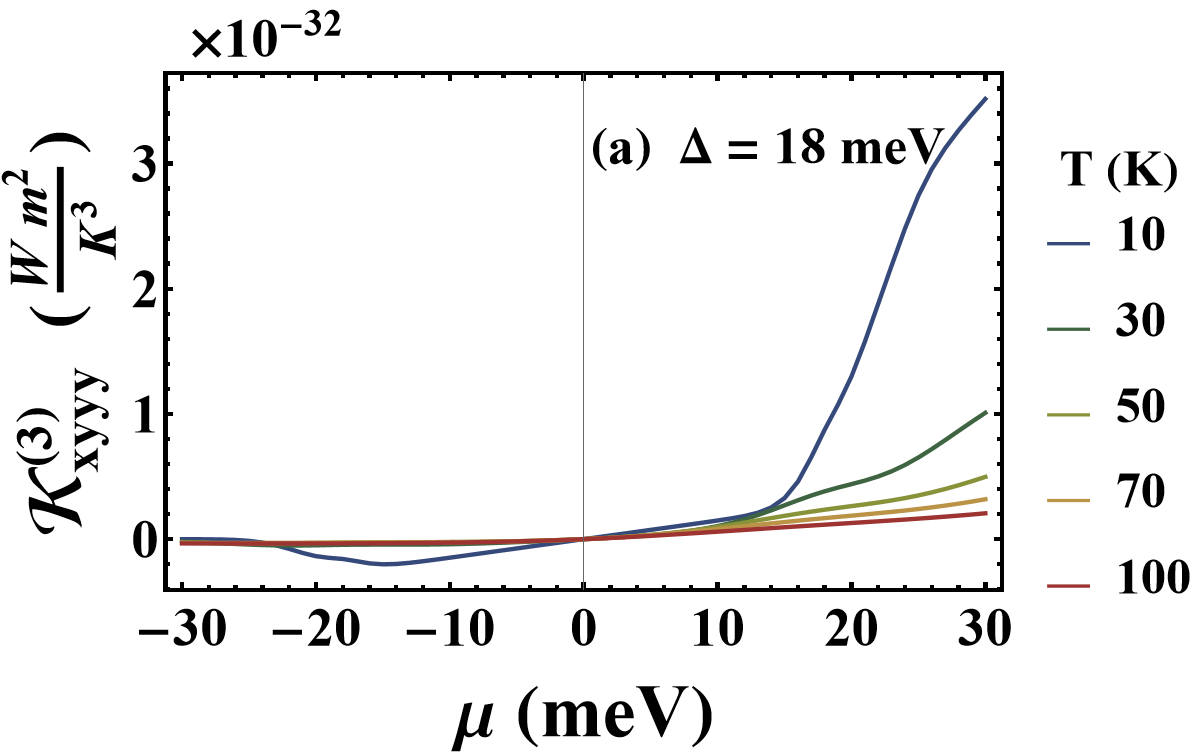}}
			\subfigure{\includegraphics[width=0.35\textwidth]{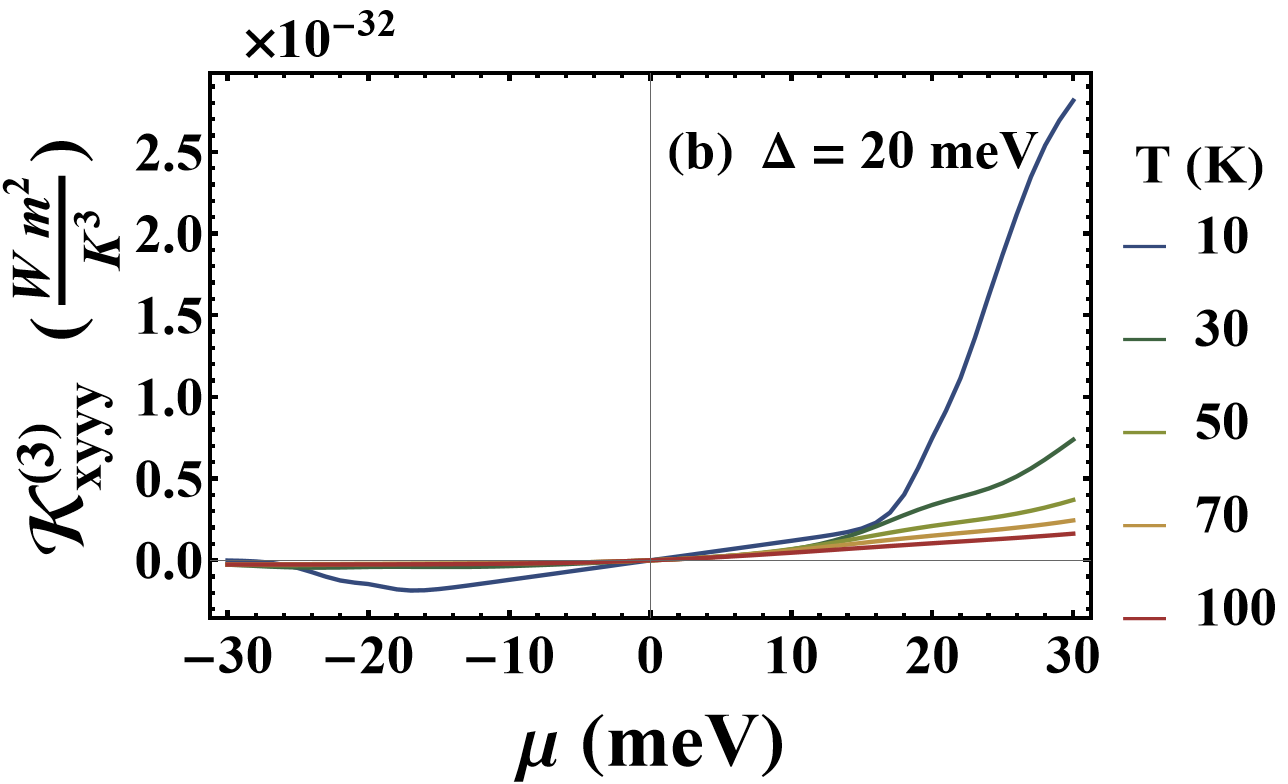}}
			\subfigure{\includegraphics[width=0.35\textwidth]{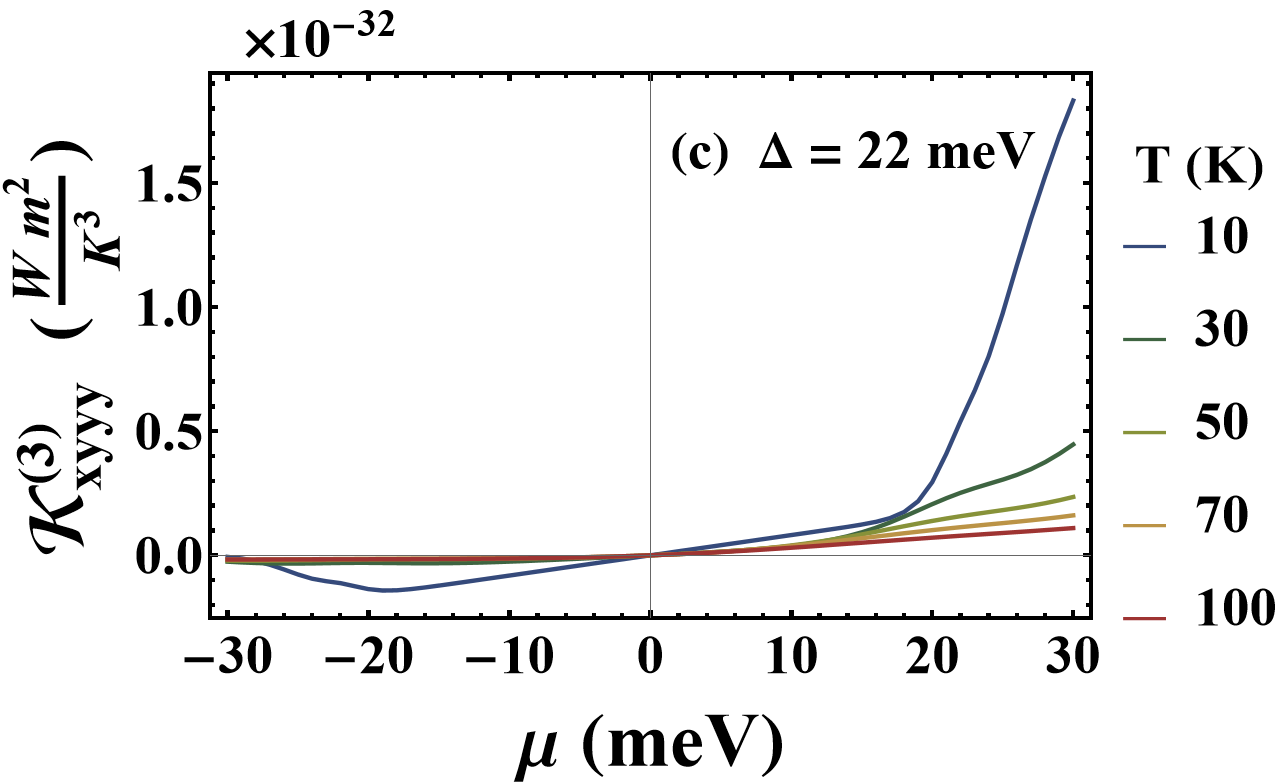}}	
            
			\caption{Third-order anomalous thermal Hall conductivities in gapped Dirac model is plotted as  a function of chemical potential when the applied thermal field is in the y-direction. Plots (a)-(c) are evaluated when $\Delta=18$meV, $\Delta=20$meV and $\Delta=20$meV respectively with different temperature points. For all the plots the model parameters $v_x=6.58 \text{eV}\cdot\text{Å}$, $v_y=0.7v_x$, $\tau=10^{-13}\text{s}$}
			\label{fig:3}
	\end{figure}

  \begin{figure}[htpb]
			\centering
			\subfigure{\includegraphics[width=0.35\textwidth]{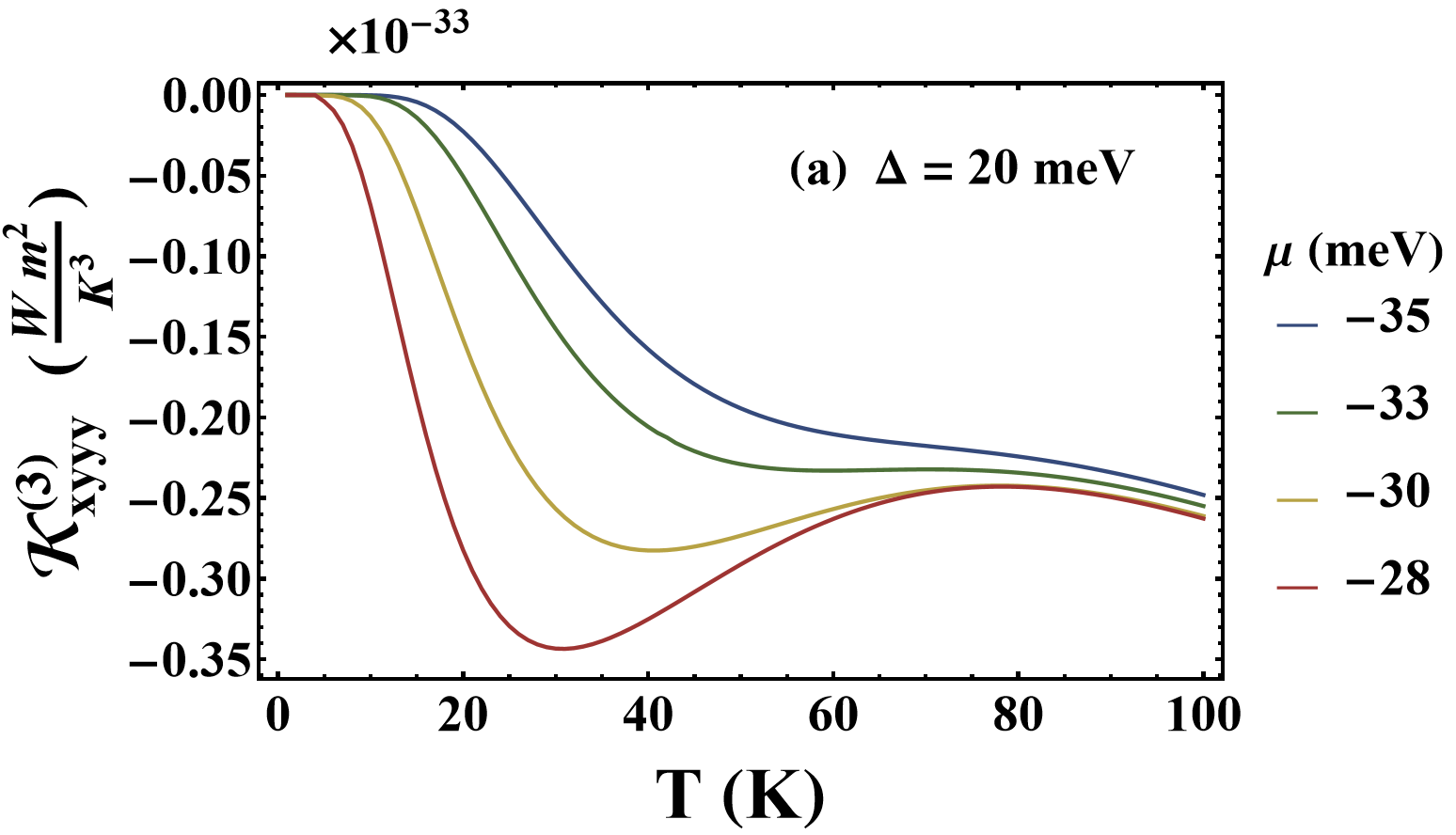}}
            
			\caption{Third-order anomalous thermal Hall conductivities in gapped Dirac model is plotted as  a function of temperature when the applied thermal field is in the y-direction. Plots (a) is evaluated when $\Delta=20$meV, with  chemical potential $\mu$ far from lower band edge. For all the plots the model parameters $v_x=6.58 \text{eV}\cdot\text{Å}$, $v_y=0.7v_x$, $\tau=10^{-13}\text{s}$}
			\label{fig:4}
	\end{figure}
    
  Fig(\ref{fig:3}) represents the third-order anomalous thermal Hall conductivity $\kappa_{xyyy}^{(3)}$ as a function of chemical potential for different temperatures at $\Delta=$ 18, 20 and 22 meV. The magnitude of the non-linear Hall signal increases as the chemical potential is tuned from the lower to the upper band. At $\mu=0$, the responses vanish for all temperatures and $\Delta$ values. This is an immediate outcome of the Berry curvature corrections, which are proportional to $\mu$ for symmetric bands. When $\mu$ is moving towards the upper band or above the $\mu=0$ point, the Hall signal spikes up. These rapid responses at low temperature are manifested by the Fermi-sea contribution \cite{76.PhysRevB.107.115142}. From Eq.(\ref{eq:36}), it is clear that the $\Omega_{0,\boldsymbol{k}}^{(2)} \ne-\Omega_{1,\boldsymbol{k}}^{(2)}$ leads to non-cancellation of filled states Fermi-sea contribution leading to low temperature divergence. Extending the orbital magnetization current to third-order introduces a $1/T$ prefactor and a temperature-independent $\pi^2/3$ saturated thermal kernel (S) response from the filled states in Eq.(\ref{eq:30}), which leads to this low-temperature divergence. This divergence is not present in the linear- and second- order for two reasons: 1) The orbital magnetization current is proportional to $T$ and $T^0$ for linear- and second-order, respectively. 2) The Berry curvature first-order correction for the upper and lower bands are equal and opposite. So the saturated filled states Fermi-sea contribution cancels from both bands at low temperatures. Either of these two reasons eliminates the low-temperature Fermi-sea divergence at linear and second order for filled bands, but neither is operative for the gapped Dirac model at third-order.\\
  
  Futher to study the supressed thermal excitations, this paper focus only on the empty states contributions. This can be adapted by chosing a  chemical potential restricted to the lower-band sufficiently far from the band edge  with a maximum $\boldsymbol{k}$ cutoff. A maximum $\boldsymbol{k}$ cutoff will decide whether a filled state or an empty state is contributing to the response. These choices isolate the unbalanced Fermi-sea contributions from filled states. This is the reason $\mu$ is choosen  inside the valency band. As shown in fig.(\ref{fig:4}) $\kappa_{xyyy}^{(3)}$ vanishes as $T \rightarrow0$ and rises as temperature increases and majorily contributing from the thermally activated states from the lower band. The response reaches its first peak when $k_BT \approx (\epsilon^{(0)}_{0,\boldsymbol{k}}-\mu)$. Beyond this point the lower band response is suppressed by $1/T$, but the upper band states starts thermally active for higher $k_BT$ values relative to lower band. This produces a second peak in the response which is purely contributing from upper band. Since this paper focus on the excitation of empty states in the valency bands, the second peak is not showed. These two peaks can be spectroscopically measured for a gapped symmetric two band models which are controlled by thermal excitations relavive to $\mu$. Finally as $\Delta$ decreases both peaks shifts towards low temperature due to the enhanced interband mixing leading to larger $\Omega^{(2)}_{n,\boldsymbol{k}}$ and activate the thermal response at lower $k_BT$.  To get an estimate in the magnitude with $\tau=10^{-13}$s and  $\partial_y T=1K/mm$, the order of  third-order current density $J \sim 10^{-26}\,\mathrm{W\,m^{-1}}$. Since the first- and second-order Hall responses  vanishes in this model the third-order Hall signal is the leading nonzero Hall response.
		
		\subsection{Magnetic Rashba Model }
		The low-energy Hamiltonian for the two-band magnetic Rashba model near $\Gamma$-point can be written as \cite{69.gopalakrishnan2026intrinsicanomalousthermalhall}: 
		
		\begin{equation}
			\mathcal{H}(\boldsymbol{k})=-4w+ wk^2+v(k_{y}\sigma_{x}-k_{x}\sigma_{y})+ m(k_{y}^{2}-k_{x}^{2})\sigma_{z},
		\end{equation}
		where $w$ represents the nearest neighbour hopping term, $v$ is the Rashba spin-orbit coupling term and $m$ represents the magnetic warping parameter. The dispersion for the magnetic Rashba Hamiltonian is given as:
		
		\begin{equation}
			E(k)=-4w+wk^2+\lambda\sqrt{v^2k^2+m^2(k_y^2-k_x^2)^2}.
		\end{equation}
		Here $\lambda=\pm1$ represents the conduction and the valency bands respectively. The corresponding eigenvector is given as:
		
		\begin{equation}
			\ket{u_{\boldsymbol{k}}^{\pm}}= \frac{1}{\sqrt{2}}\begin{pmatrix}
				\sqrt{1\pm \tilde{a}_{\boldsymbol{k}}}e^{-i\tilde{\phi}}\\
				
				\pm \sqrt{1\mp \tilde{a}_{\boldsymbol{k}}}    \end{pmatrix},
		\end{equation}
		where $\tilde{a}_{\boldsymbol{k}}=m(k_x^2-k_y^2)/h_{0}$, $h_{0}=\sqrt{v^2k^2+m^2(k_y^2-k_x^2)^2}$ and $\tilde{\phi}=tan^{-1}\left(-k_x/k_y\right)$. Since this model breaks TRS the traditional Berry curvature is given as follows:
		 \begin{equation}\label{eq:40}
		 	\Omega_{0,\boldsymbol{k}}^{(0)}=-\frac{v^2m(k_{y}^2-k_{x}^2)}{2h^3_0}.
		 \end{equation}
		        \begin{figure*}[htpb]
			\centering
			\subfigure{\includegraphics[width=0.18\textwidth]{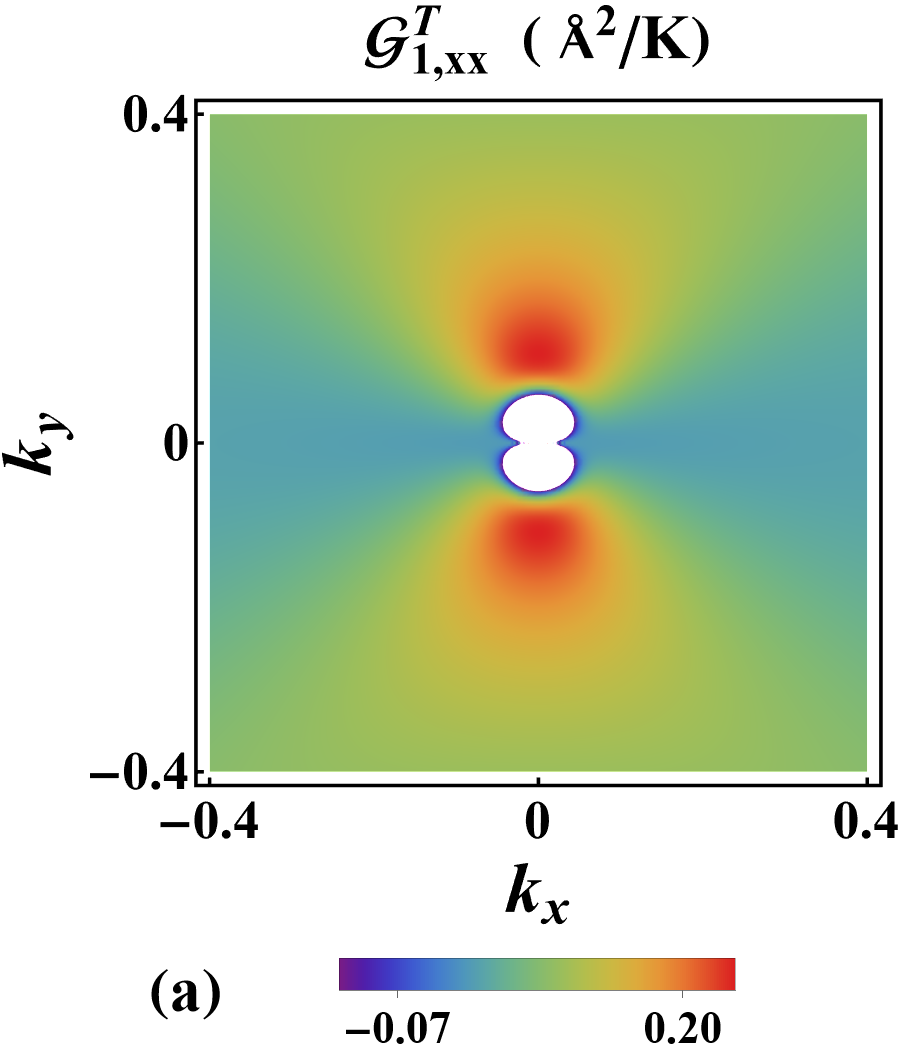}}
			\subfigure{\includegraphics[width=0.18\textwidth]{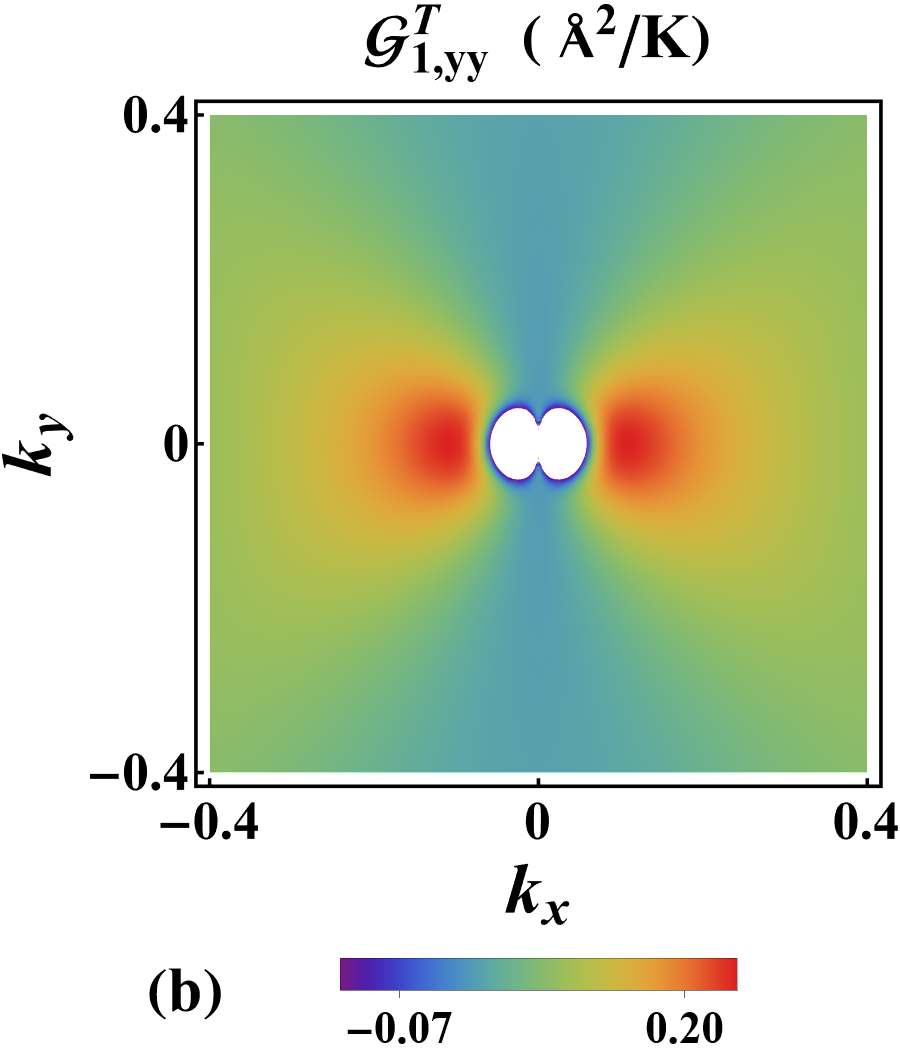}}
			\subfigure{\includegraphics[width=0.18\textwidth]{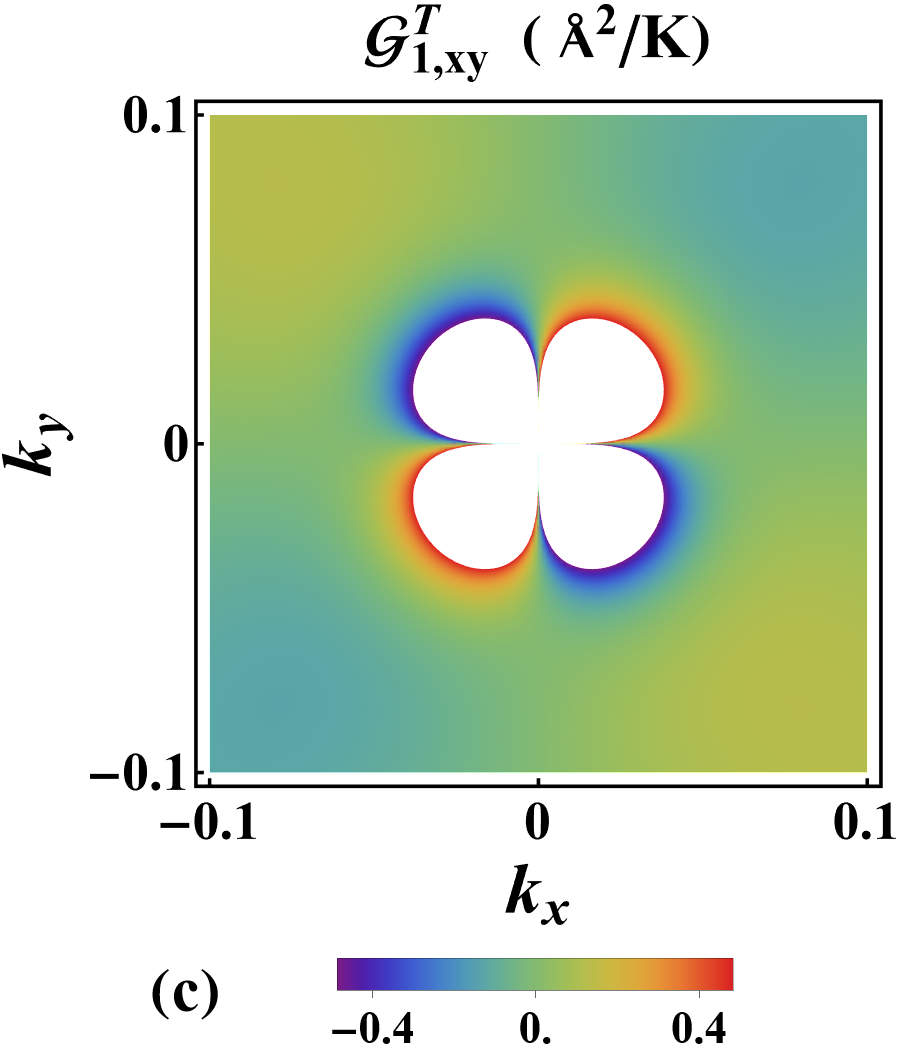}}
			\subfigure{\includegraphics[width=0.18\textwidth]{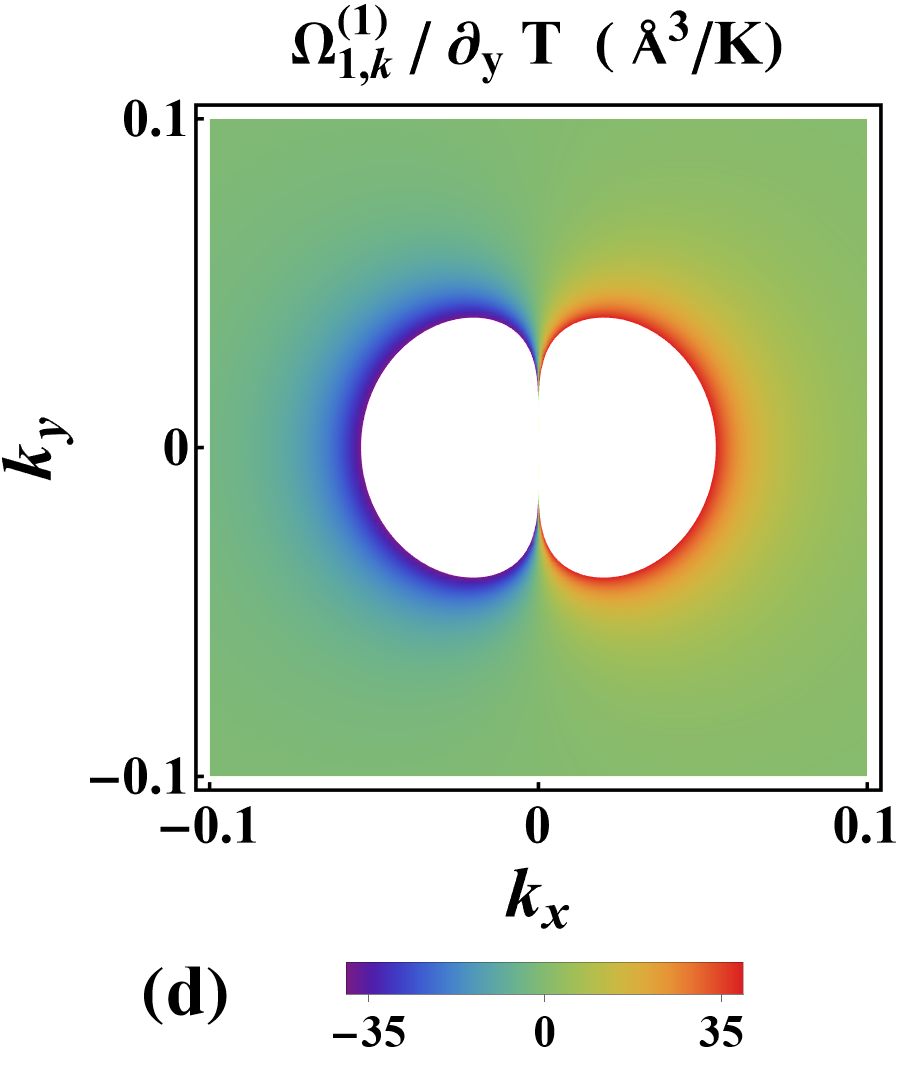}}
			\subfigure{\includegraphics[width=0.18\textwidth]{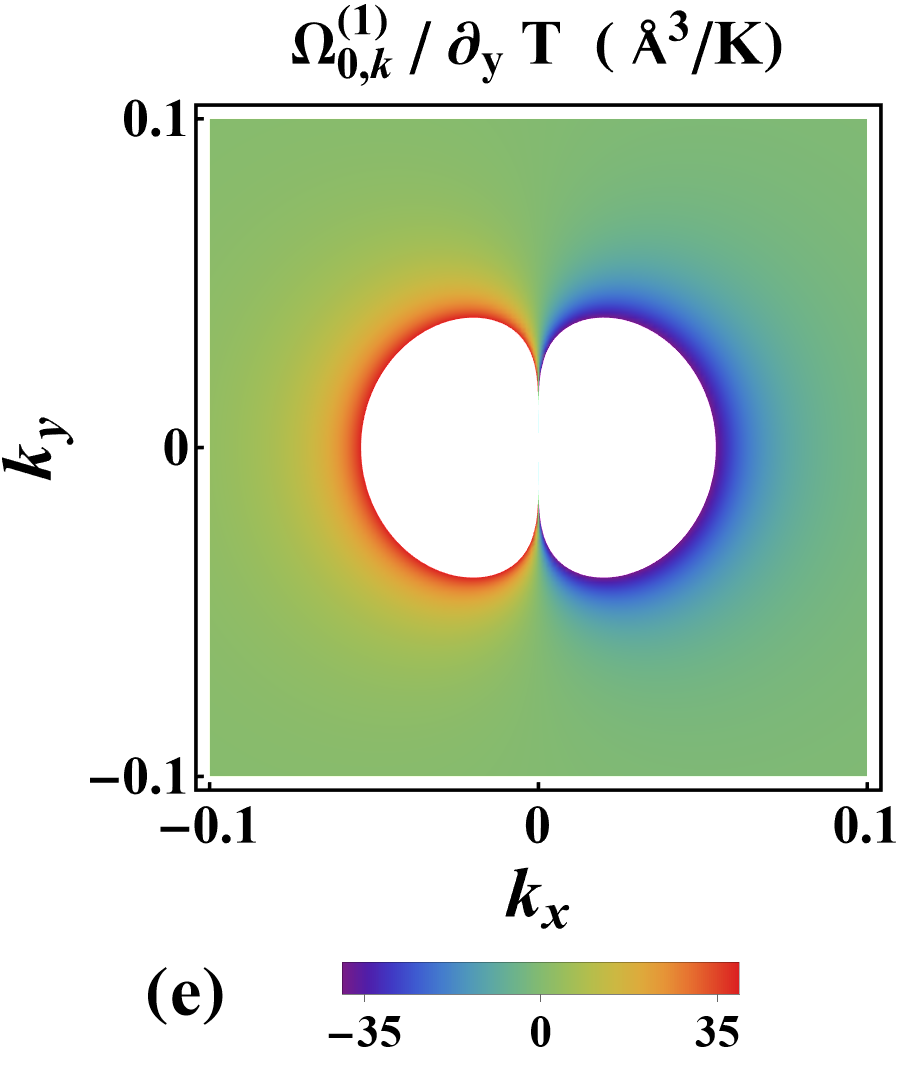}}
			\caption{A pictorial representation of the components of T-BCP and thermal field-induced first-order Berry curvature $\Omega_{n,\boldsymbol{k}}^{(1)}$ for a magnetic Rashba model. Plots (a)-(c) represents the $\mathcal{G}_{1,xx}^{T}$, $\mathcal{G}_{1,yy}^{T}$ and $\mathcal{G}_{1,xy}^{T}$ components of T-BCP for conduction band. Plots (d) and (e) show the thermal field-induced Berry curvature $\Omega_{1,\boldsymbol{k}}^{(1)}$ (conduction band) and $\Omega_{0,\boldsymbol{k}}^{(1)}$ (valency band) when the thermal field is along  y direction respectively. For all the plots the numerical values are as $w=1\text{eV}$, $v=0.6w$, $ m=0.5w$, $T=10$K  and $\mu=-3.996$eV. The white regions indicate the magnitudes larger than maximum values of blue and red color scales.} 
			\label{fig:5}
		\end{figure*}

		Similar to the electric case, linear Hall responses is zero, because the integral of it over Brillouin zone is zero because of mirror symmetry \cite{38.2.PhysRevB.107.075411}. However in the presence of a thermal gradient a thermal weighted geometric quantity the  T-BCP appears in this model and is given as

		\begin{equation}\label{eq:41}
			\mathcal{G}_{1,\alpha\beta}^{T}=-\frac{R v^2}{4Th_{0}^5}\begin{pmatrix}
				v^2k_y^2+m^2Q& -k_xk_yD\\-k_xk_yD&v^2k_x^2+m^2Q
			\end{pmatrix},
		\end{equation}
		
		where $R=\mu+4w-wk^2$, $Q=k^2+4k_x^2k_y^2$ and $D=v^2+4m^2k^2$. The T-BCP induced first-order thermal field-induced Berry curvature is given as:

		\begin{equation}\label{eq:42}
			\begin{split}
            \Omega_{0,\boldsymbol{k}}^{(1)}/\partial_y T= \frac{v^2k_x}{2Th_0^{5}}(\mathcal{A}+2\mathcal{B}),
			\end{split}.
		\end{equation}

		  where $\mathcal{A}=(4w+\mu)(v^2+m^2(k^2+2k_y^2))$ and $\mathcal{B}=m^2k_y^2(3k^2-2k_y^2)$. Pictorial representations of the components of T-BCP for conduction band  and $\Omega_{n,\boldsymbol{k}}^{(1)}$ for both the bands are shown in Fig.(\ref{fig:5}). The $\mathcal{G}_{1,xx}^{T}$ and $\mathcal{G}_{1,yy}^{T}$ components exhibit a pair of lobes along $k_y$ and $k_x$ respectively. Also these two paired lobes are mirror symmetric under $k_y\rightarrow-k_y$ and $k_x\rightarrow-k_x$. The $\mathcal{G}_{1,xy}^{T}$ component exhibits quadruple like structure. The first-order Berry curvature $\Omega_{n,\boldsymbol{k}}^{(1)}$ exhibits a dipole like structure with opposite magnitude for both the bands. These diploes can be oriented when we change the orientation of thermal field. As mentioned in the Fig.(\ref{fig:5}) caption white regions indicate the magnitudes larger than maximum values of blue and red color scales.\\

	Futher, the second-order positional shift can be generated by T-BPT, which results in the thermal field-induced second-order Berry curvature. Here the leading order term in second-order Berry curvature for conduction band is given as:
    \begin{equation}
       \frac{\Omega_{1,\boldsymbol{k}}^{(2)}}{(\partial_y T)^2}= \frac{(4w+\mu)\Big(-3v^2k_x^2+m(11k_x^2+k_y^2)\Big)}{8v^3k^7T^2}.
    \end{equation}

     \begin{figure*}[htpb]
		\subfigure{\includegraphics[width=0.18\textwidth]{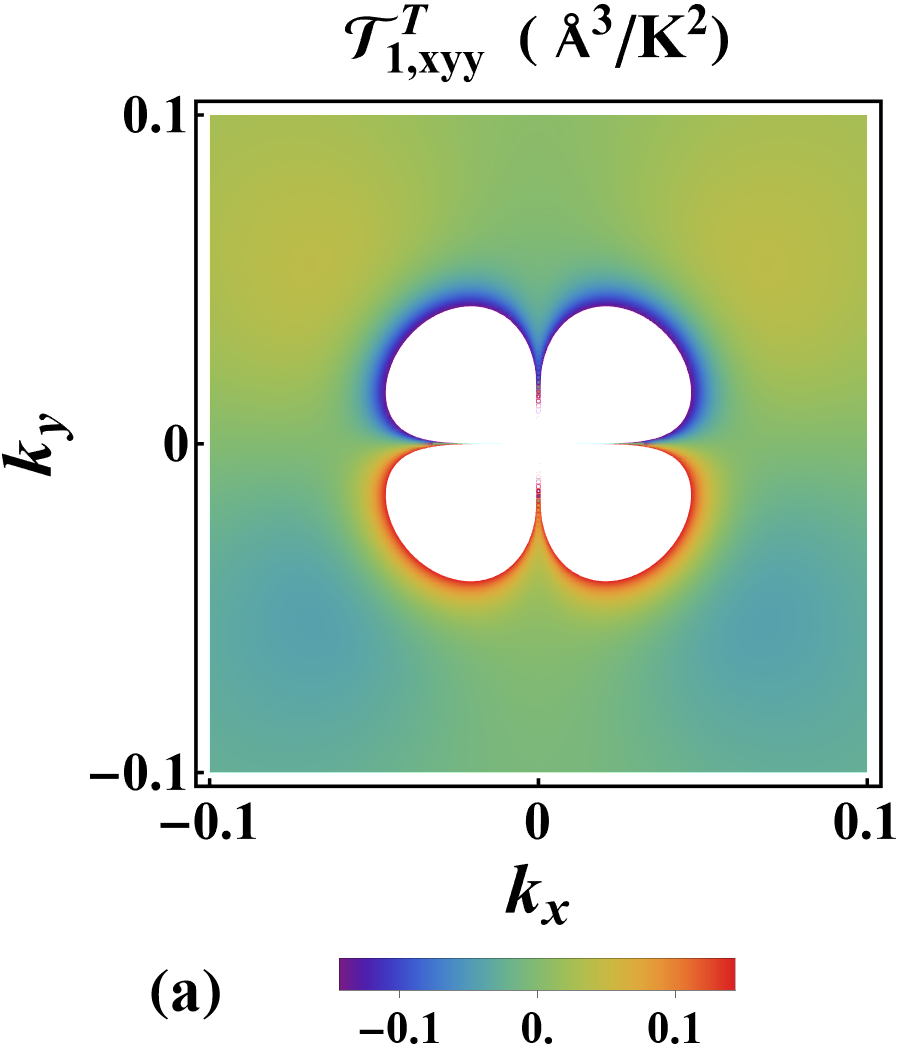}}
		\subfigure{\includegraphics[width=0.18\textwidth]{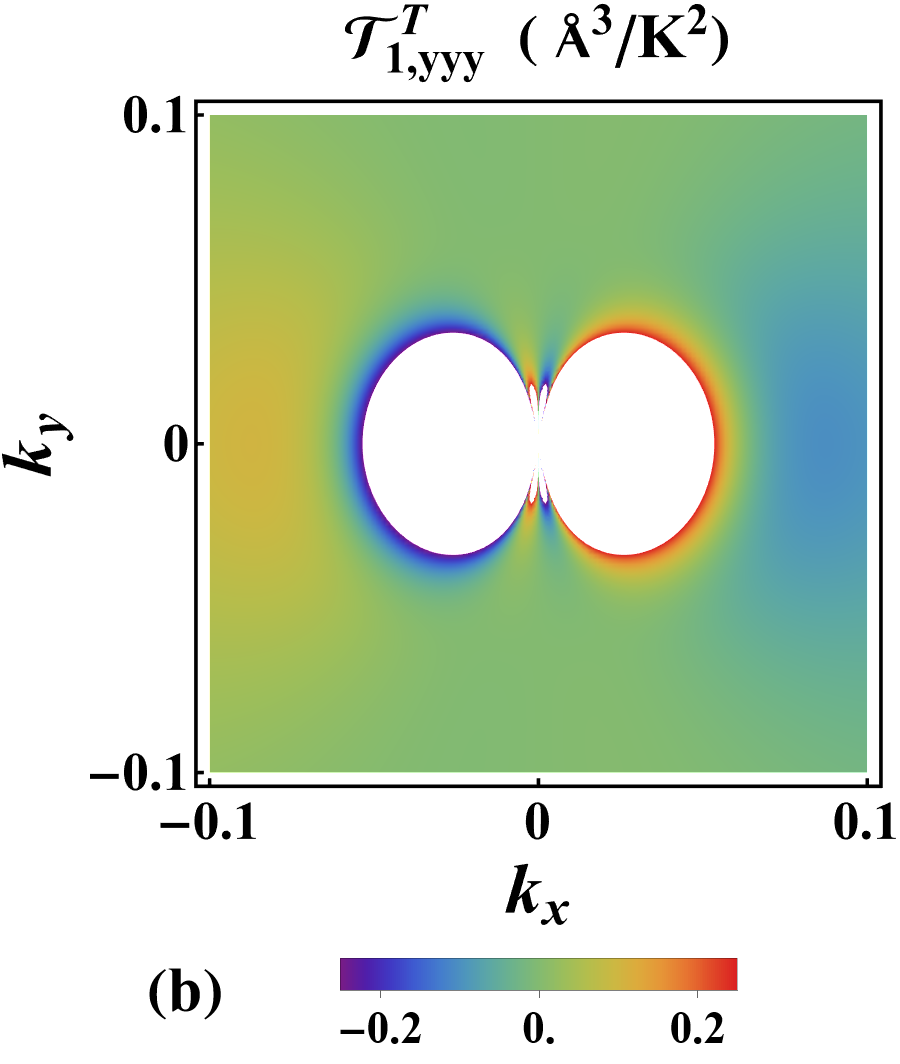}}
		\subfigure{\includegraphics[width=0.18\textwidth]{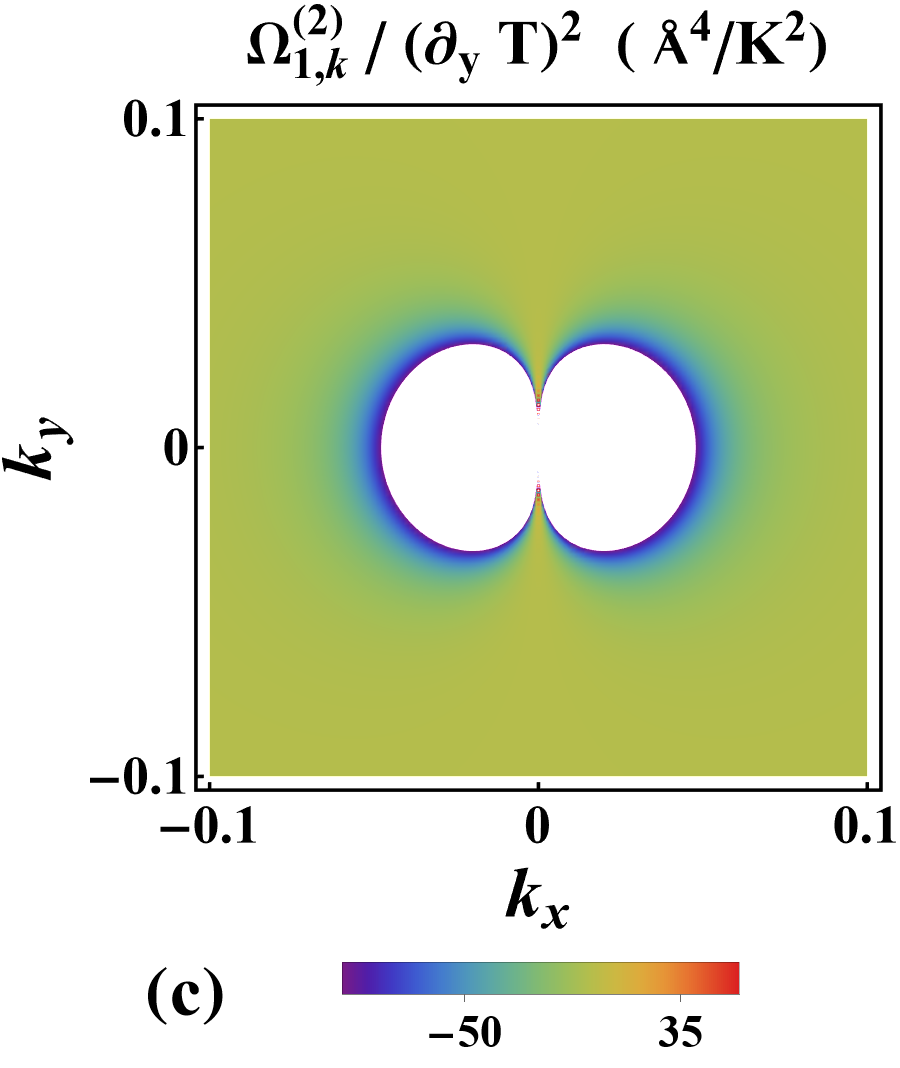}}
        \subfigure{\includegraphics[width=0.18\textwidth]{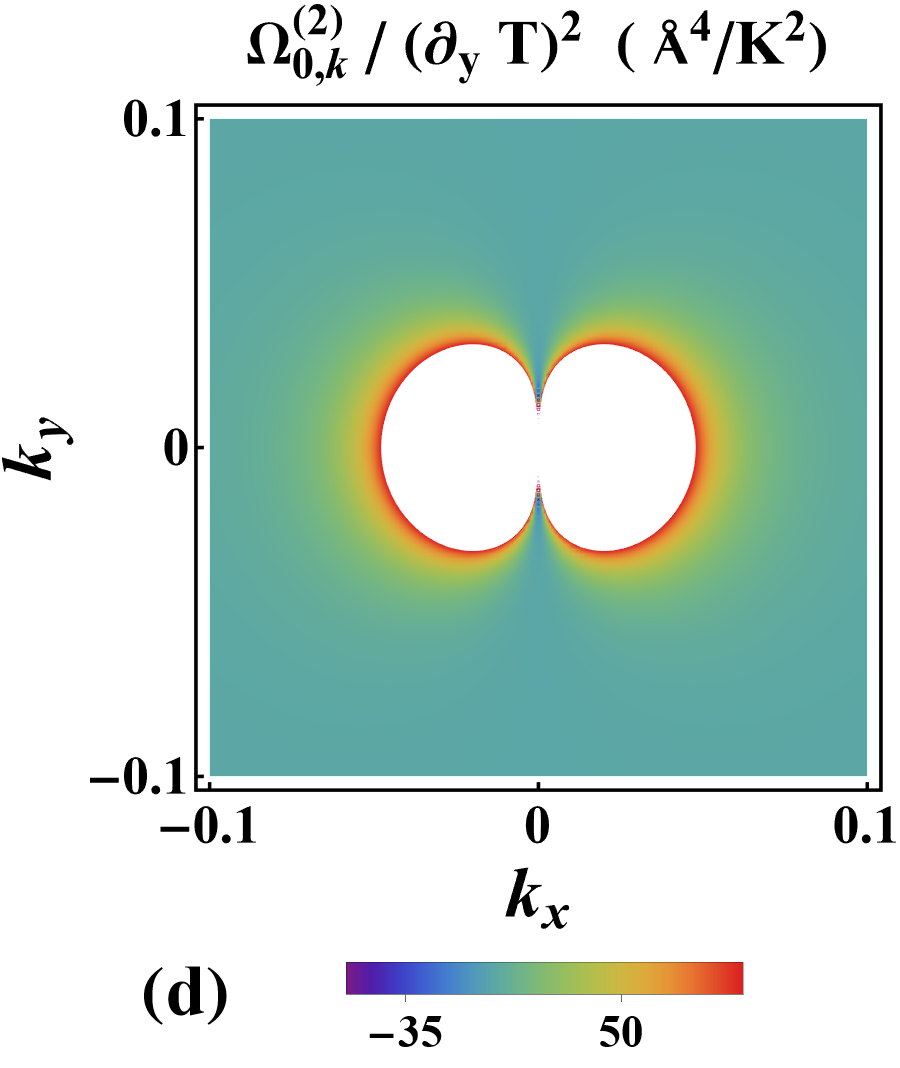}}
		\caption{Pictorial representation of the T-BPT components of conduction band  and the leading order term in thermal field induced second-order Berry curvature $\Omega_{n,\boldsymbol{k}}^{(2)}$ in a Rasbha spin-orbit coupling model when the field is in y-direction. Plot (a) and (b) represents the $\mathcal{T}^{T}_{1,xyy}$ and $\mathcal{T}^{T}_{1,yyy}$ components of T-BPT. Plot (c) and (d) represents the leading order term in  second-order Berry curvature $\Omega_{1,\boldsymbol{k}}^{(2)}$ (conduction band) and $\Omega_{0,\boldsymbol{k}}^{(2)}$ (valency band). For all the plots the values are same as in fig.(\ref{fig:5}). The white regions indicate the magnitudes larger than maximum values of blue and red color scales.}
		\label{fig:6}
        
	\end{figure*}
    The leading order term in second-order Berry curvatures for both the bands satisfies $\Omega_{0,\boldsymbol{k}}^{(2)}=-\Omega_{1,\boldsymbol{k}}^{(2)}$. A pictorial representation of T-BPT components for conduction band and field-induced $\Omega_{n,\boldsymbol{k}}^{(2)}$ for both the  bands are show in Fig.(\ref{fig:5}). The T-BPT components $\mathcal{T}_{1,xyy}^{T}$ exhibts four lobes like structure where as $\mathcal{T}_{1,yyy}^{T}$ exhibts a  dipole structure along $k_x$ direction. Unlike the dipole-like structured of first-order Berry curvature $\Omega_{n,\boldsymbol{k}}^{(1)}$, second-order Berry curvature $\Omega_{n,\boldsymbol{k}}^{(2)}$ exhibits like two lobes structural behavior when the induced thermal field is in the y-direction. The white region indicate positive or negative values whose magnitudes exceed the displayed color range and do not represnts a zero response. With the understanding of thermal weighted geometric quantities and the thermal field-induced $\Omega_{n,\boldsymbol{k}}^{(1)}$ and $\Omega_{n,\boldsymbol{k}}^{(2)}$ third-order anomalous thermal Hall responses are evaluated. \\

 \begin{figure*}
		\subfigure{\includegraphics[width=0.3\textwidth]{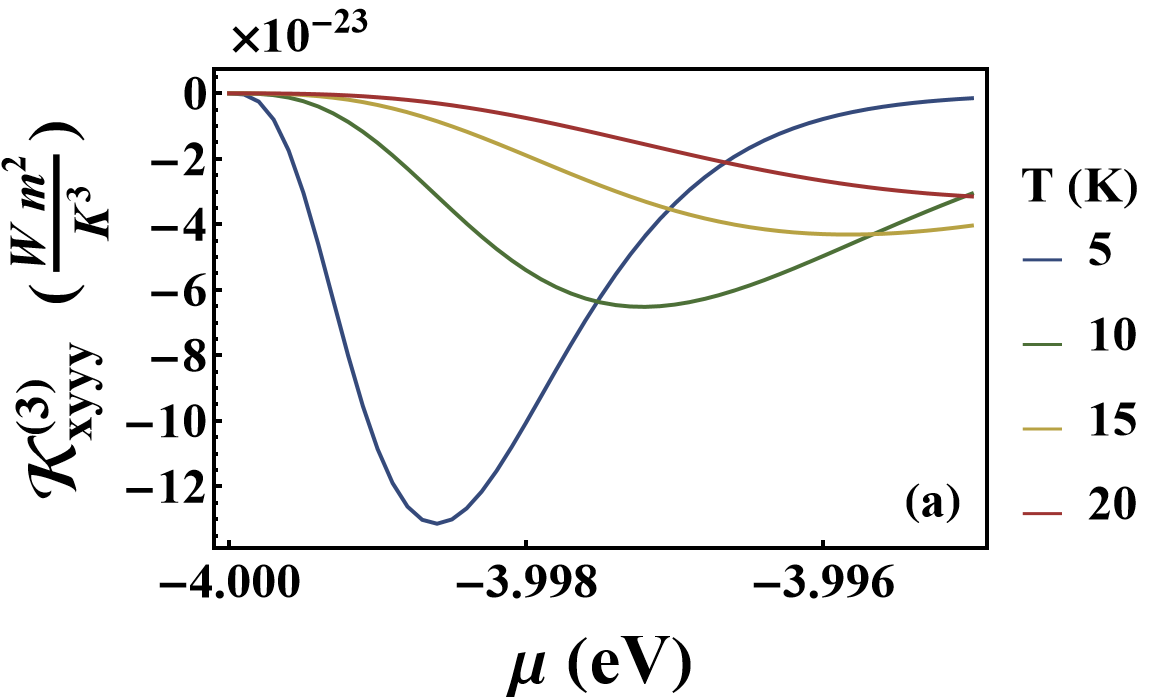}}
		\subfigure{\includegraphics[width=0.32\textwidth]{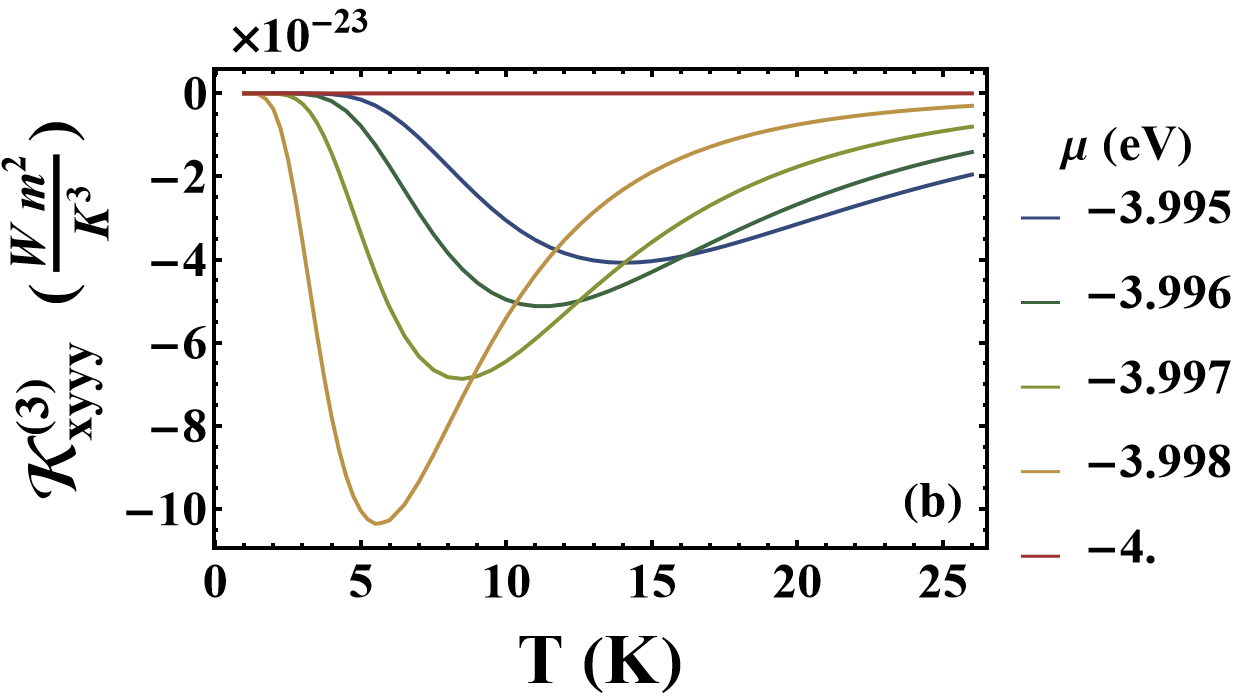}}
        \subfigure{\includegraphics[width=0.3\textwidth]{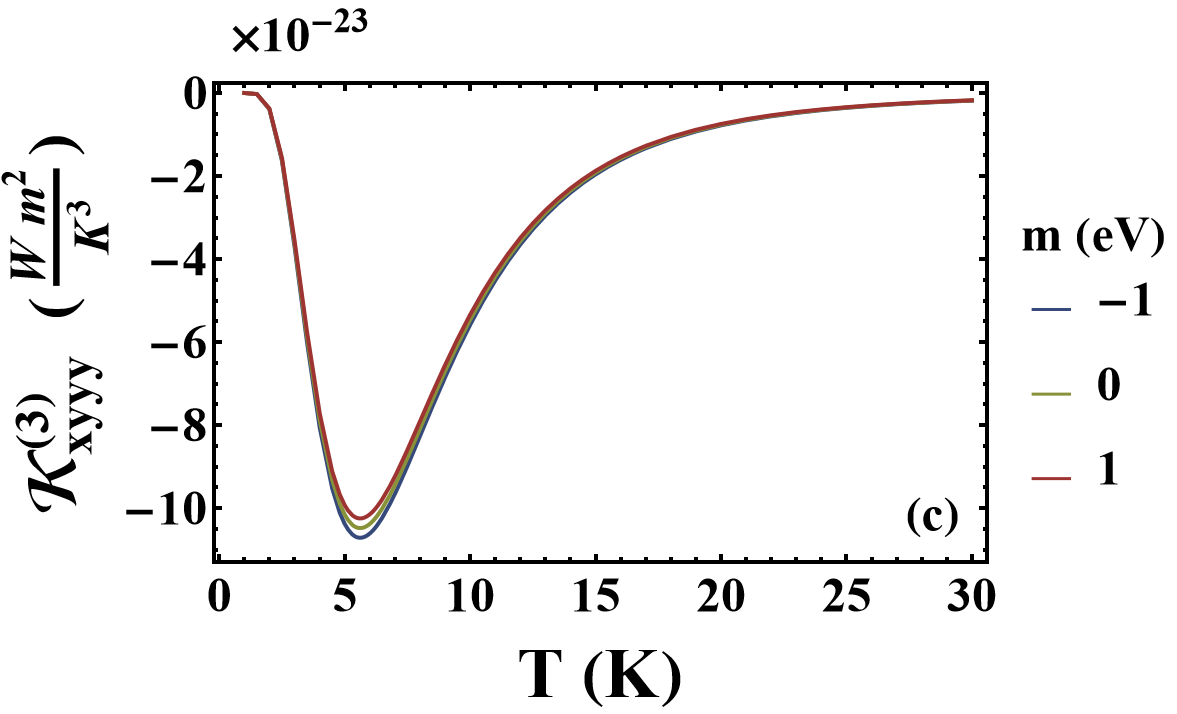}}
		\caption{Third-order anomalous thermal Hall conductivities in magnetic Rasbha model is plotted when the applied thermal field is in the y-direction. Plot (a) represented the third-order anomalous thermal Hall conductivity as a function of chemical potential for different temperatures with $w=1 \text{eV}, m=0.5w$ and $v=0.6w$. Plot (b) representes the represented the third-order anomalous thermal Hall conductivity as a function of temperature for different chemical potential with $w=1 \text{eV}, m=0.5w$ and $v=0.6w$. Plot (c) represented the third-order anomalous thermal Hall conductivity as a function temperature with different magnetic wraping with  $\mu=-3.998eV, w=1 \text{eV}, m=0.5w$ and $v=0.6w$.   For all the plots $\tau=10^{-13}$\text{s} is considered.}
        \label{fig:7}
	\end{figure*}
 \subsubsection{Results and Discussion}  
Figure (\ref{fig:7}) represents the third-order anomalous thermal Hall conductivity $\kappa_{xyyy}^{(3)}$  (a) as a function of chemical potential $\mu$ for different values of temperature at fixed $m=0.5w$, (b) as a function of temperature for different values of $\mu$ at fixed $m=0.5w$ and (c) as a function of temperatue for different values of $m$ (magnetic wrapping) with $\mu=-3.998eV$.  Unlike the gapped Dirac model, choosing $\mu$ inside the conduction band does not produce a sharp rise in the response shown in Fig(\ref{fig:7}.a). As discussed before, the Fermi-sea contribution of the filled bands can be balanced either by the thermal prefactor or by the equal and opposite thermal field-induced Berry curvatures of the filled states. In this model, near the $\Gamma-$point, the leading term from the second-order Berry curvature is equal and opposite for the upper and the lower bands. As a result, the Fermi-sea contributions of these two bands balance each other at low temperatures. So, as $T \rightarrow 0$, the divergence associated with orbital magnetization current in the non-linear transport current does not arise. For all temperatures, the third-order signal vanishes for $\mu=-4w$. As T increases, the curves broaden, with their magnitudes decreasing. The peak position shifts away from the band-touching point $-4w$, which is expected from the number of thermally activated states. This behavior is illustrated further in the temperature-dependent third-order response in Fig(\ref{fig:7}b).\\

For all the values of $\mu$, the third-order signal starts from zero at low temperature, reaches its maximum, and then decreases for high temperature. As T increases from zero, the number of thermally activated states in the lower band increases, causing the signal to rise. Further increases in temperature will activate states from the upper band, but with an opposite second-order Berry curvature. This will partially cancel the contribution from the lower band, where the signal starts to drop. For both of these plots, it is observed that the extremum in Fig.(\ref{fig:7}a) shifts away from the band-touching point in proportion to T, and the peak temperature in Fig.(\ref{fig:7}b) increases linearly with $|\mu+4w|$. This shows that the peak's position and width are controlled by $|\mu+4w|/k_BT$, which is  consistent with thermal activation of the states.  The Berry curvature is proportional to $1/k^5$ and the third-order thermal conductivity is propotional to $1/k^2$. Becasue of this the nonlinear Hall responses will strongly enhance near band touching point $k=0$. This kind of strongly enhanced nonlinear Hall responses are previously seen in transport theories in Dirac, nodal and Weyl semimetals \cite{79.PhysRevB.107.L201112,80.PhysRevX.10.041041,81.Zhang2022}. So a lower momentum cutoff is introduced and can be determined through thermal energy scale, chemical potential, interaction and also from system size. This cutoff changes the bound in the signal's  magnitude, but the thermal excitations (peak position) is insensitive to the lower cutoff. So a lower cutoff of $k_{min}=10^{-6}$ is choosen for this study.  Fig.(\ref{fig:7}c) shows the variation of the magnetic wrapping m, which changes the number of states available for thermal activation through the thermal kernel S. Since the response is governed mainly by $\mu$, through $(\mu+4w)$ in the leading second-order Berry curvature term, magnetic wrapping has only a minor effect on third-order response.  The estimated order for third-order current density  is $J \sim 10^{-14}\,\mathrm{W\,m^{-1}}$ when $\tau=10^{-13}$s and  $\partial_y T=1K/mm$ is considered. Since the order of magnitude dependences on $k_{min}$, for a physical experimental system the momentum cutoff may be associate with finite-size of the system as $k_{min} \sim 2\pi/L$ and the order of magnitude is bounded by the system size. The first- and second-order Hall responses  vanishes in this model and only the third-order Hall signal is the leading nonzero Hall response.

	\section{Conclusions }\label{sec: Conclusions}
In this paper, we developed a semiclassical theory of quantum geometry-induced third-order anomalous thermal Hall transport. By considering the Bloch electron as a heat carrier,  we corrected the wavefunction up to second-order coefficients with respect to the applied thermal field Eq.(\ref{eq:4}). To capture the quantum gemoteric aspects of the carriers, we renormalized the wavefunction, we derived the thermal field-induced first and second-order Berry curvatures originating from the first and second-order positional shifts Eq.(\ref{eq:10},\ref{eq:12}). Further, these positional shifts are defined by thermal field-induced geometrical quantities such as T-BCP and T-BPT  Eq.(\ref{eq:11},\ref{eq:13}), which are central concepts of our semiclassical theory of induced quantum geometry. We also derived the energy correction till third order in the thermal field Eq.(\ref{eq:17},\ref{eq:18}). Using Boltzmann transport theory in relaxation time approximation, we also corrected the equilibrium distribution functions to third-order in the field Eq.(\ref{eq:21},\ref{eq:22},\ref{eq:23}). Further third-order anomalous thermal  Hall transport expressions are derived using these corrected Berry curvatures, energies, and distribution functions Eq.(\ref{eq:29},\ref{eq:30}). we evaluate the third-order thermal Hall conductivity for two prototype systems: a gapped Dirac model and a magnetic Rashba  model, with broken IS and  TRS, respectively.\\

 We analyzed the nonlinear signal across different band gaps and chemical potentials for gapped Dirac model, different magnetic wrapping and chemical potentials for Rasbha spin-orbit coupling model by varying temperature keeping $\tau=10^-13$ and $\boldsymbol{\nabla}T=1K/mm$. We find that the strength of the nonlinear Hall signal increases as the band gap decreases becasue of the interband mixing phenomena in gapped Dirac model. The peaks in the signal is observed when $k_BT\approx (\epsilon_{n,\boldsymbol{k}}^{(0)}-\mu)$ for the bands and higher $k_BT$ energy is required to thermally activate states in the conduction band compared to valency band. In the magnetic Rashba model, the peak in the nonlinear Hall signal is observed when $T \approx |\mu+4w|/k_B$. For the magnetic Rashba model, the strength of the nonlinear Hall signal increases when $\mu$ is moved further to the band touching point $-4w$ and vanishes at the band touching point. \\

Finally, our work provides a comprehensive theory of third-order anomalous thermal transport, which is currently lacking in the existing literature. The framework eliminates the low temperature divergence and captures third-order anamolous thermal Hall responses in two-band models when
the field-induced Berry curvature corrections are equal and opposite . When these corrections are not
equal and opposite, it applies to empty states, where finite Fermi-sea contributions are accounted
at low temperature. Our results from transverse heat current experiments can be experimentally verified. In the future, this theory can be extended beyond the relaxation-time approximation. This extension can include variations of the relaxation time with respect to the applied thermal field and complex collision integrals corresponding to skew scattering and side jump. This treatment may also contribute to non-linear anomalous thermal Hall responses. Nevertheless, whether a good relaxation-time approximation exists for the non-linear anomalous thermal Hall response remains an open question. Our framework can be used to study non-linear thermal transport in a broader class of materials with gapped Dirac and Rashba spin-coupling models, including $\text{Bi}_2\text{Se}_3$ and $\text{Bi}_2\text{Te}_3$ thin films \cite{82.Zhang2010,83.PhysRevB.85.195442}, magnetic topological insulators \cite{Chen2010}, graphene \cite{Hunt2013}, $\text{SrTiO}_3$ interfaces and altermagnets \cite{84.PhysRevLett.104.126803,85.PhysRevB.110.L241405}. Beyond these systems, with sutiable extensions to bosonic quasiparticles  this theory can also serve as a framework for studying non-linear thermal phenomena in topological phonon and magnon systems \cite{86.PhysRevB.108.165412,87.5bns-qkgl}.

\section*{Acknowledgement}
Nabyendu Das and Manideep Gone sincerely thanks to The LNM Institute of Information Technology for financial support. Pankaj Bhalla acknowledge the Department of Science and Technology (DST), Government of India under the project number DST/INT/RUS/RSF/P-97/2025.
    
	\begin{widetext}

			\appendix

			\section{The construction of the heat carrier's wavepacket accurate up to the second order}\label{app:A}

		Considering the electron as a heat carrier, the heat carrier's wavepacket for $n^{th}$ band in the presence of thermal field $\boldsymbol{E_{T}}$ as:
		\begin{equation}
			\ket{\Psi}=\int_{k}e^{ik \cdot r}\Bigg(C_{n}^{(0)}(\boldsymbol{k})\ket{u_{n}(\boldsymbol{k})}+\sum_{m\neq n}[C_{m}^{(1)}(\boldsymbol{k})+C_{m}^{(2)}(\boldsymbol{k})]\ket{u_{m}(\boldsymbol{k})}\Bigg),
		\end{equation}
		where $C_{n}^{(0)}(\boldsymbol{k})$ is thermal field independent amplitude, $C_{m}^{(1)}(\boldsymbol{k})$ and $C_{m}^{(2)}(\boldsymbol{k})$ are first- and second-order amplitude in terms of the external thermal field $\boldsymbol{E_{T}}$, and $\ket{u_{n}(\boldsymbol{k})}$ is the periodic Bloch state. The Hamiltonian that accounts for the effects of thermal field is as follows:
		\begin{equation}
			\hat{H}_T=\hat{H}_{0}-(\hat{H}_{0}-\mu\hat{I})E_{T}\cdot r_{c}-\frac{1}{2}[(\hat{H}_{0}-\mu\hat{I}),(\hat{r}-r_c)]_{+} \cdot E_{T},
		\end{equation}
		where the first two terms are due to the local Hamiltonian $\hat{H}_c$ and the last term is related to petrubation. The coefficents $C_{m}^{(1)}(\boldsymbol{k})$ and $C_{m}^{(2)}(\boldsymbol{k})$ can be determined by solving the time-dependent Schrodinger equation.  $\hat{H}_T\ket{\Psi}=i\partial_t\ket{\Psi}$. The dynamical part of the Schrodinger equation is written as,
		\begin{equation}\label{eq:A3}
			\begin{split}
				i\partial_t\ket{\Psi}&=\int_{k}e^{ik\cdot r}\Bigg(i \dot{C}_{n}^{(0)}(\boldsymbol{k})\ket{u_{n}(\boldsymbol{k})}+\sum_{m\neq n}[i\dot{C}_{m}^{(1)}(\boldsymbol{k})+i\dot{C}_{m}^{(2)}(\boldsymbol{k})]\ket{u_{m}(\boldsymbol{k})}\Bigg)\\&
				=\int_{k}e^{ik \cdot r}\tilde{\epsilon}_{n,\boldsymbol{k}}\Bigg(C_{n}^{(0)}(\boldsymbol{k})\ket{u_{n}(\boldsymbol{k})}+\sum_{m\neq n}[C_{m}^{(1)}(\boldsymbol{k})+C_{m}^{(2)}(\boldsymbol{k})]\ket{u_{m}(\boldsymbol{k})}\Bigg),
			\end{split}
		\end{equation}
		where $\tilde{\epsilon}_{n,\boldsymbol{k}}=\bar{\epsilon}_{n,\boldsymbol{k}}^{(0)}+\epsilon_{n,\boldsymbol{k}}^{(1)}+\epsilon_{n,\boldsymbol{k}}^{(2)}$, indicated the perturbative energy series till second-order in terms of $\boldsymbol{E_{T}}$. Note that $\bar{\epsilon}_{n,\boldsymbol{k}}^{(0)}=\epsilon_{n,\boldsymbol{k}}^{(0)}-(\epsilon_{n,\boldsymbol{k}}^{(0)}-\mu)\boldsymbol{E_{T}}\cdot r_c$, where $\epsilon_{n,\boldsymbol{k}}^{(0)}$ is the unperturbed energy of $n^{th}-$band and $\epsilon_{n,\boldsymbol{k}}^{(1)}=0$ because of the perturbed Hamiltonian. Taking the inner product with $\bra{u_{l}(\boldsymbol{k'})}e^{-ik'\cdot r}$ $(l\neq n)$ on the Eq.(\ref{eq:A3}) and collecting the terms proportional to $\boldsymbol{E_{T}}$
        
		\begin{equation}\label{eq:A4}
			\begin{split}
			\bra{u_{l}(\boldsymbol{k'})}e^{-ik'\cdot r}	i\partial_t\ket{\Psi}&=\int_{k} -(\epsilon_{n,\boldsymbol{k}}^{(0)}-\mu)\boldsymbol{E_{T}}\cdot  r_cC_{n}^{(0)}(\boldsymbol{k})\bra{u_{l}(\boldsymbol{k'})}e^{-i(k'-k)\cdot r}\ket{u_{n}(\boldsymbol{k})}+\sum_{m\neq n}\epsilon_{n,\boldsymbol{k}}^{(0)}C_{m}^{(1)}(\boldsymbol{k})\bra{u_{l}(\boldsymbol{k'})}e^{-i(k'-k)\cdot r}\ket{u_{m}(\boldsymbol{k})}\Bigg)\\&
				=\epsilon_{n,\boldsymbol{k}}^{(0)}C_{l}^{(1)}(\boldsymbol{k'}).
			\end{split}
		\end{equation}
		The energetic part of Schrodinger equation reads as:
		
		\begin{equation}\label{eq:A5}
			\begin{split}
					\hat{H}_T\ket{\Psi}=&\int_{k}e^{ik \cdot r}C_{n}^{(0)}(\boldsymbol{k})\hat{H}_c\ket{u_{n}(\boldsymbol{k})}+\sum_{m\neq n}e^{ik \cdot r}C_{m}^{(1)}(\boldsymbol{k})\hat{H}_c\ket{u_{m}(\boldsymbol{k})}\\&
					+\int_{k}e^{ik \cdot r}C_{n}^{(0)}(\boldsymbol{k})\hat{H}^{'}\ket{u_{n}(\boldsymbol{k})}+\sum_{m\neq n}e^{ik \cdot r}C_{m}^{(1)}(\boldsymbol{k})\hat{H}^{'}\ket{u_{m}(\boldsymbol{k})}
			\end{split}
		\end{equation}
		
		The second and third terms in Eq.(\ref{eq:A5}) will contribute to the $\boldsymbol{E_{T}}$ after taking the inner product with $\bra{u_{l}(\boldsymbol{k'})}e^{-ik'\cdot r}$ $(l\neq n)$
		
		\begin{equation}\label{eq:A6}
			\begin{split}
				\bra{u_{l}(\boldsymbol{k'})}e^{-ik'\cdot r}\hat{H}_T\ket{\Psi}&=\sum_{m\neq n}\int_{k}e^{ik \cdot r}C_{m}^{(1)}(\boldsymbol{k})\bra{u_{l}(\boldsymbol{k'})}e^{-ik'\cdot r}\hat {H}_c\ket{u_{m}(\boldsymbol{k})}	+\int_{k}e^{ik \cdot r}C_{n}^{(0)}(\boldsymbol{k})\bra{u_{l}(\boldsymbol{k'})}e^{-ik'\cdot r}\hat{H}^{'}\ket{u_{n}(\boldsymbol{k})}\\&
				=\sum_{m\neq n}\int_k \epsilon_{m,\boldsymbol{k}}^{(0)}C_{m}^{(1)}(\boldsymbol{k})\bra{u_{l}(\boldsymbol{k'})}e^{i(k-k')\cdot r}\ket{u_{m}(\boldsymbol{k})}\\&\hspace{0.5cm}-\frac{1}{2}\boldsymbol{E_T}\int_kC_{n}^{(0)}(\boldsymbol{k})\bra{u_{l}(\boldsymbol{k'})}e^{i(k-k')\cdot r}[(\hat{H}_{0}-\mu\hat{I}),(\hat{r}-r_c)]_{+}\ket{u_{n}(\boldsymbol{k})}\\&
				=\epsilon_{l,\boldsymbol{k}}^{(0)}C_{l}^{(1)}(\boldsymbol{k})-\frac{1}{2}\boldsymbol{E_T}\int_kC_{n}^{(0)}(\boldsymbol{k})\Big((\epsilon_{l,\boldsymbol{k'}}^{(0)}-\mu)+(\epsilon_{n,\boldsymbol{k}}^{(0)}-\mu)\Big)\bra{u_{l}(\boldsymbol{k'})}e^{i(k-k')\cdot r}(\hat{r}-r_c)\ket{u_{n}(\boldsymbol{k})}
			\end{split}
		\end{equation}
		Apart from the Orthogonal property, this relation $\bra{u_{l}(\boldsymbol{k'})}e^{i(k-k')\cdot r}\hat{r}\ket{u_{n}(\boldsymbol{k})}=[\delta_{ln}i\partial_{\boldsymbol{k'}}+\boldsymbol{\mathcal{R}_{ln}}]\delta(\boldsymbol{k-k'})$ between the BLoch states. Equating Eq.(\ref{eq:A4}) and Eq.(\ref{eq:A6}) and replacing  $l$ with $m$ gives
		
		\begin{equation}
			\epsilon_{n,\boldsymbol{k}}^{(0)}C_{m}^{(1)}(\boldsymbol{k})=\epsilon_{m,\boldsymbol{k}}^{(0)}C_{m}^{(1)}(\boldsymbol{k})-\frac{1}{2}\boldsymbol{E_T}\Big((\epsilon_{m,\boldsymbol{k}}^{(0)}-\mu)+(\epsilon_{n,\boldsymbol{k}}^{(0)}-\mu)\Big)\boldsymbol{\mathcal{R}_{mn}}C_{n}^{(0)}(\boldsymbol{k}),
		\end{equation}
		from the above equation we obtain
		\begin{equation}\label{eq:A8}
			\begin{split}
					C_{m}^{(1)}(\boldsymbol{k})&=-\frac{1}{2}\boldsymbol{E_T}\frac{\Big((\epsilon_{m,\boldsymbol{k}}^{(0)}-\mu)+(\epsilon_{n,\boldsymbol{k}}^{(0)}-\mu)\Big)}{\epsilon_{nm}}\boldsymbol{\mathcal{R}_{mn}}C_{n}^{(0)}(\boldsymbol{k})\\&
				=\mathcal{M}^{T}_{mn}C_{n}^{(0)}(\boldsymbol{k})
			\end{split}
		\end{equation}
		where $\epsilon_{nm}=\epsilon_{n,\boldsymbol{k}}^{(0)}-\epsilon_{m,\boldsymbol{k}}^{(0)}$ and $T$ on the superscript indicates the geometric quantity is thermal weighted.\\
		Following the same procedure for the second-order coefficient $C_{m}^{(2)}(\boldsymbol{k})$, the dynamical part of Schrodinger equation yields
		
		\begin{equation}\label{eq:A9}
			\begin{split}
				\bra{u_{l}(\boldsymbol{k'})}e^{-ik'\cdot r}	i\partial_t\ket{\Psi}&=-(\epsilon_{n,\boldsymbol{k}}^{(0)}-\mu)\boldsymbol{E_{T}}\cdot r_c C_{l}^{(1)}(\boldsymbol{k})+\epsilon_{n,\boldsymbol{k}}^{(0)}C_{l}^{(2)}(\boldsymbol{k}),
			\end{split}
		\end{equation}
		and the energetic part of Schrodinger equation gives
		
		\begin{equation}\label{eq:A10}
			\begin{split}
				\bra{u_{l}(\boldsymbol{k'})}e^{-ik'\cdot r}\hat{H}_T\ket{\Psi}=\epsilon_{l,\boldsymbol{k}}^{(0)}C_{l}^{(2)}(\boldsymbol{k})-\frac{1}{2}\boldsymbol{E_T}\sum_{m\neq n}\Big((\epsilon_{l,\boldsymbol{k}}^{(0)}-\mu)+(\epsilon_{m,\boldsymbol{k}}^{(0)}-\mu)\Big)\boldsymbol{\mathcal{R}_{lm}}C_{m}^{(1)}(\boldsymbol{k})-\boldsymbol{E_{T}}(\epsilon_{l,\boldsymbol{k}}^{(0)}-\mu)i\partial_{\boldsymbol{k}}C_{l}^{(1)}(\boldsymbol{k})\\-\frac{\boldsymbol{E_{T}}}{2}C_{l}^{(1)}(\boldsymbol{k})i\partial_{\boldsymbol{k}}(\epsilon_{l,\boldsymbol{k}}^{(0)}-\mu)
			\end{split}
		\end{equation}
		Equating Eq.(\ref{eq:A9}) and Eq.(\ref{eq:A10}) and replace $m$ with $p$ and $l$ with $m$ gives
		\begin{equation}
			\begin{split}
				\epsilon_{nm}C_{m}^{(2)}(\boldsymbol{k})=-\frac{1}{2}\boldsymbol{E_T}\sum_{p\neq n}\Big((\epsilon_{m,\boldsymbol{k}}^{(0)}-\mu)+(\epsilon_{p,\boldsymbol{k}}^{(0)}-\mu)\Big)\boldsymbol{\mathcal{R}_{mp}}C_{p}^{(1)}(\boldsymbol{k})-\boldsymbol{E_{T}}\Bigg((\epsilon_{m,\boldsymbol{k}}^{(0)}-\mu)i\partial_{\boldsymbol{k}}-(\epsilon_{n,\boldsymbol{k}}^{(0)}-\mu)r_c\Bigg)C_{m}^{(1)}(\boldsymbol{k})\\-\frac{\boldsymbol{E_{T}}}{2}C_{m}^{(1)}(\boldsymbol{k})i\partial_{\boldsymbol{k}}(\epsilon_{m,\boldsymbol{k}}^{(0)}-\mu)
			\end{split}
		\end{equation}
		
		Using Eq.(\ref{eq:A8}), the second-order coefficient  $C_{m}^{(2)}(\boldsymbol{k})$ can be given as 
		
		\begin{equation}\label{eq:A12}
			\begin{split}
				C_{m}^{(2)}(\boldsymbol{k})=&-\frac{1}{2}\boldsymbol{E_{T}}\Bigg[\sum_{p\neq n}\frac{\Big((\epsilon_{m,\boldsymbol{k}}^{(0)}-\mu)+(\epsilon_{p,\boldsymbol{k}}^{(0)}-\mu)\Big)}{\epsilon_{nm}}\boldsymbol{\mathcal{R}_{mp}}\mathcal{M}^T_{pn}+\frac{2(\epsilon_{m,\boldsymbol{k}}^{(0)}-\mu)}{\epsilon_{nm}}(i\partial_{\boldsymbol{k}}\mathcal{M}^{T}_{mn})+\frac{\mathcal{M}^T_{mn}}{\epsilon_{nm}}i\partial_{\boldsymbol{k}}(\epsilon_{m,\boldsymbol{k}}^{(0)}-\mu)\Bigg]C_{n}^{(0)}(\boldsymbol{k})\\&
				-\boldsymbol{E_{T}}\frac{\mathcal{M}^{T}_{mn}}{\epsilon_{nm}}\Big((\epsilon_{m,\boldsymbol{k}}^{(0)}-\mu)i\partial_{\boldsymbol{k}}-(\epsilon_{n,\boldsymbol{k}}^{(0)}-\mu)r_c\Big)C_{n}^{(0)}(\boldsymbol{k})
			\end{split}
		\end{equation}
		In Euler-Lagrangian method $\ket{\Psi}$ must remain normalised upto second-order, which leads to second-order correction to $C_{n}^{(0)}(\boldsymbol{k})$[add reference]. The corrected term $\delta C_{n}^{(2)}(\boldsymbol{k})$ can be given as
		\begin{equation}
			\delta C_{n}^{(2)}(\boldsymbol{k})=	\sum_{m\neq n}\frac{\mathcal{M}^{T}_{nm}\mathcal{M}^{T}_{mn}}{2}C_{n}^{(0)}(\boldsymbol{k})
		\end{equation}
		Therefore, the second-order corrected heat carrier's wavepacket is
		\begin{equation}\label{eq:A14}
				\ket{\Psi}=\int_{k}e^{ik \cdot r}\Bigg([C_{n}^{(0)}(\boldsymbol{k})+\delta C_{n}^{(2)}(\boldsymbol{k})]\ket{u_{n}(\boldsymbol{k})}+\sum_{m\neq n}[C_{m}^{(1)}(\boldsymbol{k})+C_{m}^{(2)}(\boldsymbol{k})]\ket{u_{m}(\boldsymbol{k})}\Bigg)
		\end{equation}
	
 		\section{Derivation of first- and second-order positional shift}\label{app:B}
 		
 		To calcualte the first order positional shift $\boldsymbol{\mathcal{R}_{n}^{(1)}}=\bra{\Psi}\hat{r}\ket{\Psi}$, the wavepacket is restricted below the first-order coefficient.
 		
 		\begin{equation}
 			\begin{split}
 				\boldsymbol{\mathcal{R}}_{n}^{(1)}&=\int d\boldsymbol{k}d\boldsymbol{k'}\sum_{m\neq n}C_{n}^{(0)*}(\boldsymbol{k})C_{m}^{(1)}(\boldsymbol{k'})\bra{u_{n}(\boldsymbol{k})}\hat{r}\ket{u_{m}(\boldsymbol{k'})}+c.c\\&
 				=\int d\boldsymbol{k}d\boldsymbol{k'}\sum_{m\neq n}C_{n}^{(0)*}(\boldsymbol{k})C_{m}^{(1)}(\boldsymbol{k})(\delta_{nm}i\partial_{\boldsymbol{k}}+\boldsymbol{\mathcal{R}_{nm}^{}})\delta(\boldsymbol{k}-\boldsymbol{k'})+c.c\\&
 				=\sum_{m\neq n}\int d\boldsymbol{k} \mathcal{M}^{T}_{mn}\boldsymbol{\mathcal{R}_{nm}}|C_{n}^{(0)}(\boldsymbol{k})|^{2}+c.c\\&
 				=2Re\sum_{m\neq n}[\mathcal{M}^{T}_{mn}\boldsymbol{\mathcal{R}_{nm}}]\vert_{\boldsymbol{k}=\boldsymbol{k_c}}\\&
 				=-Re\sum_{m\neq n}\Big[\frac{(\epsilon_{m,\boldsymbol{k}}^{(0)}-\mu)+(\epsilon_{n,\boldsymbol{k}}^{(0)}-\mu)}{\epsilon_{nm}}\boldsymbol{\mathcal{R}}_{mn}^{\alpha}\boldsymbol{\mathcal{R}}_{nm}^{\beta}\Big]\boldsymbol{E}_{T,\beta}\\&
 			\end{split}
 		\end{equation}
 	    where c.c represents the complex conjugate and  field-independent coefficient follows $|C_{n}^{(0)}(\boldsymbol{k})|^2=\delta(\boldsymbol{k}-\boldsymbol{k}_{c})$. Here, $\boldsymbol{k}_c$ represents the peak of the heat carrier's wavepacket in momentum space.. In terms of thermal field $\boldsymbol{E_T}$ the first-order positional shift is given as consider
 		\begin{equation}
 			\boldsymbol{\mathcal{R}}_{n}^{\alpha,(1)}=-Re\sum_{m\neq n}\Big[\frac{(\epsilon_{m,\boldsymbol{k}}^{(0)}-\mu)+(\epsilon_{n,\boldsymbol{k}}^{(0)}-\mu)}{\epsilon_{nm}}\boldsymbol{\mathcal{R}}_{mn}^{\alpha}\boldsymbol{\mathcal{R}}_{nm}^{\beta}\Big]\boldsymbol{E}_{T,\beta},
 		\end{equation}
	     and both $\alpha$ and $\beta$ can either be $k_x$ or $k_y$.\\
		
		To calculate the second order position shift $\boldsymbol{\mathcal{R}}_{n}^{(2)}=\bra{\Psi}\hat{r}\ket{\Psi}$, the constructed wavepacket in Eq.(\ref{eq:A14}) is utilized:
		
		\begin{equation}\label{eq:B3}
			\begin{split}
				\boldsymbol{\mathcal{R}}_{n}^{(2)}=&\int d\boldsymbol{k}d\boldsymbol{k'}\sum_{m\neq n}C_{n}^{(0)*}(\boldsymbol{k})C_{m}^{(2)}(\boldsymbol{k'})\bra{u_{n}(\boldsymbol{k})}\hat{r}\ket{u_{m}(\boldsymbol{k'})}+c.c\\& + \int d\boldsymbol{k}d\boldsymbol{k'}C_{n}^{(0)*}(\boldsymbol{k})\delta C_{n}^{(2)}(\boldsymbol{k'})\bra{u_{n}(\boldsymbol{k})}\hat{r}\ket{u_{n}(\boldsymbol{k'})}+c.c\\&
				+ \sum_{m\neq n}\sum_{p \neq n}\int d\boldsymbol{k}d\boldsymbol{k'}[C_{m}^{(1)}]^{*}(\boldsymbol{k})C_{p}^{(1)}(\boldsymbol{k'})\bra{u_{m}(\boldsymbol{k})}\hat{r}\ket{u_{p}(\boldsymbol{k'})}
			\end{split}
		\end{equation}
		
		The first term in Eq.(\ref{eq:B3}) is denoted by $D$ and can be calculated as:
		
		\begin{equation}
			\begin{split}
			D&= \sum_{m\neq n }\int d\boldsymbol{k}d\boldsymbol{k'}C_{n}^{(0)*}(\boldsymbol{k})C_{m}^{(2)}(\boldsymbol{k'})[\delta_{nm}i\partial_{\boldsymbol{k}}+\boldsymbol{\mathcal{R}}_{nm}^{}]\delta(\boldsymbol{k}-\boldsymbol{k'})+c.c\\&
			 =\sum_{m\neq n }\int d\boldsymbol{k}C_{n}^{(0)*}(\boldsymbol{k})C_{m}^{(2)}(\boldsymbol{k})\boldsymbol{\mathcal{R}}_{nm} + c.c\\&
			 =-\frac{1}{2}\sum_{m \neq n}\int d\boldsymbol{k}|C_{n}^{(0)}(\boldsymbol{k})|^{2}\boldsymbol{E}_{T}\cdot\Bigg[\sum_{p\neq n}\frac{(\epsilon_{m,\boldsymbol{k}}^{(0)}-\mu)+(\epsilon_{p,\boldsymbol{k}}^{(0)}-\mu)}{\epsilon_{nm}}\boldsymbol{\mathcal{R}}_{nm} \boldsymbol{\mathcal{R}}_{mp}\mathcal{M}_{pn}^{T}+\frac{2(\epsilon_{m,\boldsymbol{k}}^{(0)}-\mu)}{\epsilon_{nm}}\boldsymbol{\mathcal{R}}_{nm} i\partial_{\boldsymbol{k}}\mathcal{M}_{mn}^{T}\\&\hspace{0.5cm}+\frac{\boldsymbol{\mathcal{R}}_{nm}\mathcal{M}^T_{mn}}{\epsilon_{nm}}i\partial_{\boldsymbol{k}}(\epsilon_{m,\boldsymbol{k}}^{(0)}-\mu)\Bigg]+c.c
			 -\sum_{m \neq n}\int d\boldsymbol{k}C_{n}^{(0)*}(\boldsymbol{k})\frac{\boldsymbol{\mathcal{R}}_{nm}\mathcal{M}_{mn}^{T}\boldsymbol{E}_{T}\cdot [(\epsilon_{m,\boldsymbol{k}}^{(0)}-\mu)i\partial_{\boldsymbol{k}}-(\epsilon_{n,\boldsymbol{k}}^{(0)}-\mu)r_c]C_{n}^{(0)}(\boldsymbol{k})}{\epsilon_{nm}}+c.c
			\end{split}
		\end{equation}

		where Eq.(\ref{eq:A12}) is used to obatain the above expression. The first term ($D_1$) in D is evaluated as:
		\begin{equation}
			\begin{split}
				D_1=&-Re\sum_{m \neq n}\Bigg[\sum_{p \neq n}\frac{(\epsilon_{m,\boldsymbol{k}}^{(0)}-\mu)+(\epsilon_{p,\boldsymbol{k}}^{(0)}-\mu)}{\epsilon_{nm}}\boldsymbol{\mathcal{R}}_{nm}\boldsymbol{E}_{T}\cdot \boldsymbol{\mathcal{R}}_{mp}\mathcal{M}_{pn}^{T}+\frac{2(\epsilon_{m,\boldsymbol{k}}^{(0)}-\mu)}{\epsilon_{nm}}\boldsymbol{\mathcal{R}}_{nm}\boldsymbol{E}_{T}\cdot i\partial_{\boldsymbol{k_c}}\mathcal{M}_{mn}^{T}\\&+\frac{\boldsymbol{\mathcal{R}}_{nm}\mathcal{M}^T_{mn}}{\epsilon_{nm}}\boldsymbol{E}_{T}\cdot i\partial_{\boldsymbol{k_c}}(\epsilon_{m,\boldsymbol{k}}^{(0)}-\mu)\Bigg]
			\end{split}
		\end{equation}
		the second term ($D_2$) is evaluated as:
		\begin{equation}\label{eq:B6}
			\begin{split}
				D_2&= -\sum_{m\neq n}\int d\boldsymbol{p}|C_{n}^{(0)}(\boldsymbol{k})|^{2}\frac{\boldsymbol{\mathcal{R}}_{nm}\mathcal{M}_{mn}^{T}\boldsymbol{E}_{T}\cdot [(\epsilon_{m,\boldsymbol{k}}^{(0)}-\mu)\partial_{\boldsymbol{k}}\gamma-(\epsilon_{n,\boldsymbol{k}}^{(0)}-\mu)r_c]}{\epsilon_{nm}}\\&\hspace{0.5cm}-\sum_{m \neq n}\int d\boldsymbol{k}\frac{(\epsilon_{m,\boldsymbol{k}}^{(0)}-\mu)\boldsymbol{\mathcal{R}}_{nm}\mathcal{M}_{mn}^{T}\boldsymbol{E}_{T}\cdot i\partial_{\boldsymbol{k}}|C_{n}^{(0)}(\boldsymbol{k})|^2}{2\epsilon_{nm}} +c.c \\&
				=Re\sum_{m \neq n}\Bigg[-\frac{2(\epsilon_{n,\boldsymbol{k}}^{(0)}-\mu)\boldsymbol{\mathcal{R}}_{nm}\mathcal{M}_{mn}^{T}\boldsymbol{E}_{T}\cdot (\partial_{\boldsymbol{k_c}}\gamma-r_c)}{\epsilon_{nm}}+
				\boldsymbol{E}_{T}\cdot i\partial_{\boldsymbol{k_c}}\Bigg(\frac{(\epsilon_{m,\boldsymbol{k}}^{(0)}-\mu)\boldsymbol{\mathcal{R}}_{nm}\mathcal{M}_{mn}^{T}}{\epsilon_{nm}}\Bigg)\\&\hspace{0.5cm}-2 \frac{(\epsilon_{m,\boldsymbol{k}}^{(0)}-\epsilon_{n,\boldsymbol{k}}^{(0)})}{\epsilon_{nm}}\boldsymbol{\mathcal{R}}_{nm}\mathcal{M}_{mn}^{T}\boldsymbol{E}_{T} \cdot \partial_{\boldsymbol{k_c}}\gamma\Bigg]\\&
				=Re\sum_{m \neq n}\Bigg[\frac{2(\epsilon_{n,\boldsymbol{k}}^{(0)}-\mu)\boldsymbol{\mathcal{R}}_{nm}\mathcal{M}_{mn}^{T}\boldsymbol{E}_{T}\cdot \mathcal{\boldsymbol{R}}_{nn}}{\epsilon_{nm}}+
				\boldsymbol{E}_{T}\cdot i\partial_{\boldsymbol{k_c}}\Bigg(\frac{(\epsilon_{m,\boldsymbol{k}}^{(0)}-\mu)\boldsymbol{\mathcal{R}}_{nm}\mathcal{M}_{mn}^{T}}{\epsilon_{nm}}\Bigg)+2\boldsymbol{\mathcal{R}}_{nm}\mathcal{M}_{mn}^{T}\boldsymbol{E}_{T} \cdot \partial_{\boldsymbol{k_c}}\gamma\Bigg]
			\end{split}
		\end{equation}
		The first term in $D_2$ is re-written as $\frac{\boldsymbol{\mathcal{R}}_{nm}\mathcal{M}_{mn}^{T}\boldsymbol{E}_{T}\cdot [(\epsilon_{n,\boldsymbol{k}}^{(0)}-\mu)\partial_{\boldsymbol{k}}\gamma-(\epsilon_{n,\boldsymbol{k}}^{(0)}-\mu)r_c]}{\epsilon_{nm}}+ \frac{(\epsilon_{m,\boldsymbol{k}}^{(0)}-\epsilon_{n,\boldsymbol{k}}^{(0)})\boldsymbol{\mathcal{R}}_{nm}\mathcal{M}_{mn}^{T}\boldsymbol{E}_{T}\cdot \partial_{\boldsymbol{k}}\gamma}{\epsilon_{nm}}$ by adding and subtracting $(\epsilon_{n,\boldsymbol{k}}^{(0)}-\mu)\partial_{\boldsymbol{k}}\gamma$. In addition to that, $C_{n}^{(0)}(\boldsymbol{k})=|C_{n}^{(0)}(\boldsymbol{k})|e^{-i\gamma(\boldsymbol{k})}$  and $r_c-\partial_{\boldsymbol{k_c}}\gamma=\boldsymbol{\mathcal{R}}_{nn}$ are used and carry out integration by part technique to obtain Eq.(\ref{eq:B6}).\\
		
		The second term in Eq.(\ref{eq:B3})(denoted by E) is evaluated as:
		
		\begin{equation}
			\begin{split}
				E&= \frac{1}{2}\sum_{m \neq n}\int d\boldsymbol{k}d\boldsymbol{k'}\mathcal{M}^{'T}_{nm}\mathcal{M}^{'T}_{mn}C_{n}^{(0)}(\boldsymbol{k'})C^{(0)*}_{n}(\boldsymbol{k})[i\partial_{\boldsymbol{k}}+\mathcal{R}^{}_{nn}]\delta(\boldsymbol{k}-\boldsymbol{k'})+c.c\\&
				=\frac{1}{2}\sum_{m \neq n}\int d\boldsymbol{k}d\boldsymbol{k'}\mathcal{M}^{'T}_{nm}\mathcal{M}^{'T}_{mn}C_{n}(\boldsymbol{k'})C^{(0)*}_{n}(\boldsymbol{k})(-i\partial_{\boldsymbol{k'}})\delta(\boldsymbol{k}-\boldsymbol{k'})+\frac{1}{2}\sum_{m \neq n}\int d\boldsymbol{k}d\boldsymbol{k'}\mathcal{M}^{'T}_{nm}\mathcal{M}^{'T}_{mn}C_{n}^{(0)}(\boldsymbol{k'})C^{(0)*}_{n}(\boldsymbol{k})\mathcal{R}^{'}_{nn}\delta(\boldsymbol{k}-\boldsymbol{k'})\\&\hspace{0.5cm}+c.c\\&
				=Re\sum_{m \neq n}\Bigg[\mathcal{M}^{T}_{nm}\mathcal{M}^{T}_{mn}\partial_{\boldsymbol{k_c}}\gamma+\mathcal{M}^{T}_{nm}\mathcal{M}^{T}_{mn}\mathcal{R}_{nn}\Bigg]
			\end{split}
		\end{equation}
		where $\partial_{\boldsymbol{k'}}\delta(\boldsymbol{k}-\boldsymbol{k'})=-\partial_{\boldsymbol{k}}\delta(\boldsymbol{k}-\boldsymbol{k'})$ is used.\\
		
		The last term in Eq.(\ref{eq:B3}) (denoted by F) is calculated as:
		\begin{equation*}
			\begin{split}
				F&=\sum_{m\neq n}\sum_{p\neq n}\int d\boldsymbol{k}d\boldsymbol{k'}[C_{m}^{(1)}(\boldsymbol{k})]^{*}C_{p}^{(1)}(\boldsymbol{k'})[\delta_{mp}i\partial_{\boldsymbol{k}}+\mathcal{R}^{}_{mp}]\delta(\boldsymbol{k}-\boldsymbol{k'})\\&
				=\sum_{m\neq n}\int d\boldsymbol{k}d\boldsymbol{k'}\mathcal{M}^{'T}_{nm}C^{(0)*}_{n}(\boldsymbol{k'})\mathcal{M}^{T}_{mn}C_{n}^{(0)}(\boldsymbol{k})i\partial_{\boldsymbol{k}}\delta(\boldsymbol{k}-\boldsymbol{k'})-\sum_{m\neq n}\sum_{p \neq n}\int d\boldsymbol{k}d\boldsymbol{k'}\mathcal{M}^{'T}_{nm}C^{(0)*}_{n}(\boldsymbol{k'})\mathcal{M}^{T}_{pn}C_{n}(\boldsymbol{k})\mathcal{R}^{'}_{mp}\delta(\boldsymbol{k}-\boldsymbol{k'})
			\end{split}
		\end{equation*}
		where $\mathcal{M}_{mn}^{*T}=-\mathcal{M}_{nm}^{T}$ is used and doing integration by parts the first term ($F_1$) can be simplified as:
		
		\begin{equation}
			\begin{split}
				F_1&= -\sum_{m \neq n}\int d\boldsymbol{k}\mathcal{M}^{T}_{nm}C^{(0)*}_{n}(\boldsymbol{k})i\partial_{\boldsymbol{k}}(\mathcal{M}^{T}_{mn}C_{n}^{(0)}(\boldsymbol{k}))\\&
				= -\sum_{m \neq n}\int d\boldsymbol{k}\mathcal{M}^{T}_{nm}(i\partial_{\boldsymbol{k}}\mathcal{M}^{T}_{mn})|C_{n}^{(0)}(\boldsymbol{k})|^2  -\sum_{m \neq n}\int d\boldsymbol{k}\mathcal{M}^{T}_{nm}\mathcal{M}^{T}_{mn}C^{*}_{n}(\boldsymbol{k})(i\partial_{\boldsymbol{k}}C_{n}^{(0)}(\boldsymbol{k}))\\&
				=-\sum_{m \neq n}\Bigg[\mathcal{M}^{T}_{nm}i\partial_{\boldsymbol{k}}\mathcal{M}^{T}_{mn}+\mathcal{M}^{T}_{nm}\mathcal{M}^{T}_{mn}\partial_{\boldsymbol{k}}\gamma-\frac{1}{2}i\partial_{\boldsymbol{k}}[\mathcal{M}^{T}_{nm}\mathcal{M}^{T}_{mn}]\Bigg]\\&
				=-\sum_{m \neq n}\Bigg[\frac{1}{2}\mathcal{M}^{T}_{nm}i\partial_{\boldsymbol{k}}\mathcal{M}^{T}_{mn}-\frac{1}{2}\mathcal{M}^{T}_{mn}i\partial_{\boldsymbol{k}}\mathcal{M}^{T}_{nm}+\mathcal{M}^{T}_{nm}\mathcal{M}^{T}_{mn}\partial_{\boldsymbol{k}}\gamma\Bigg]\\&
				=-Re\sum_{m \neq n}\Bigg[\mathcal{M}^{T}_{nm}\mathcal{M}^{T}_{mn}\partial_{\boldsymbol{k_c}}\gamma+\mathcal{M}^{T}_{nm}i\partial_{\boldsymbol{k_c}}\mathcal{M}^{T}_{mn}\Bigg]	
			\end{split}
		\end{equation}
		The second term($F_2$) is evaluted as:
		\begin{equation}
			\begin{split}
				F_2=-\sum_{m\neq n}\sum_{p\neq n}\int d\boldsymbol{k}d\boldsymbol{k'}\mathcal{M}^{'T}_{nm}C^{(0)*}_{n}(\boldsymbol{k'})\mathcal{M}^{T}_{pn}C_{n}^{(0)}(\boldsymbol{k})\mathcal{R}^{'}_{mp}\delta(\boldsymbol{k}-\boldsymbol{k'})=-Re\sum_{m\neq n}\sum_{p\neq n}\Bigg[\mathcal{M}^{T}_{nm}\mathcal{R}_{mp}\mathcal{M}^{T}_{pn}\Bigg]
			\end{split}
		\end{equation}
		
		Gathering all the expression with $\boldsymbol{E_T}\cdot\partial_{\boldsymbol{k_c}}\gamma=0$ and  appropriate cancellation gives:
		
		\begin{equation}
		\begin{split}
			\boldsymbol{\mathcal{R}}_{n}^{(2)}=&Re\sum_{m \neq n}\Bigg[\frac{2(\epsilon_{n,\boldsymbol{k}}^{(0)}-\mu)}{\epsilon_{nm}} \boldsymbol{\mathcal{R}}_{nm} \mathcal{M}_{mn}^{T} \boldsymbol{E}_{T} \cdot \boldsymbol{\mathcal{R}}_{nn}+ \mathcal{M}^{T}_{nm}\mathcal{M}^{T}_{mn}\boldsymbol{\mathcal{R}}_{nn}\Bigg]
			-Re\sum_{m \neq n}^{p \neq n}\Bigg[\frac{(\epsilon_{m,\boldsymbol{k}}^{(0)}+\epsilon_{p,\boldsymbol{k}}^{(0)}-2\mu)}{\epsilon_{nm}}\boldsymbol{\mathcal{R}}_{nm} \boldsymbol{E}_{T} \cdot \boldsymbol{\mathcal{R}}_{mp} \mathcal{M}_{pn}^{T}\\&
            +\mathcal{M}^{T}_{nm}\boldsymbol{\mathcal{R}}_{mp}\mathcal{M}^{T}_{pn}\Bigg]
			-Re\sum_{m \neq n}\Bigg[\mathcal{M}^{T}_{nm}i\partial_{\boldsymbol{k}_c} \mathcal{M}^{T}_{mn}
			+\frac{(\epsilon_{m,\boldsymbol{k}}^{(0)}-\mu)}{\epsilon_{nm}}\boldsymbol{\mathcal{R}}_{nm}  \boldsymbol{E}_{T} \cdot i\partial_{\boldsymbol{k}_c}\mathcal{M}_{mn}^{T}
			-\frac{(\epsilon_{m,\boldsymbol{k}}^{(0)}-\mu)}{\epsilon_{nm}}
            \mathcal{M}_{mn}^{T}
			\boldsymbol{E}_{T} \cdot i\partial_{\boldsymbol{k}_c}\boldsymbol{\mathcal{R}}_{nm}\Bigg]\\&
            -Re\sum_{m \neq n}\Bigg[\frac{\mathcal{M}^{T}_{mn}}{\epsilon_{nm}}\mathcal{R}_{nm}\boldsymbol{E}_{T}\cdot i\partial_{\boldsymbol{k}_c}\epsilon_{m,\boldsymbol{k}}^{(0)}
            -\mathcal{M}^{T}_{mn}\mathcal{R}_{nm}\boldsymbol{E}_{T}\cdot i\partial_{\boldsymbol{k}_c}\Bigg(\frac{\epsilon_{m,\boldsymbol{k}}^{(0)}-\mu}{\epsilon_{nm}}\Bigg)\Bigg].
		\end{split}
	\end{equation}
		
		In terms of thermal field $\boldsymbol{E}_{T}$ the second-order positional shift is given as:

        \begin{equation}\label{eq:13}
		\begin{split}
			\boldsymbol{\mathcal{R}}_{n}^{\alpha,(2)}=&Re\sum_{m \neq n}\Bigg[\frac{2(\epsilon_{n,\boldsymbol{k}}^{(0)}-\mu)}{\epsilon_{nm}}\boldsymbol{\mathcal{R}}_{nm}^{\alpha}\mathcal{M}_{mn}^{T,\gamma} \mathcal{\boldsymbol{R}}_{nn}^{\beta}+\mathcal{M}^{T,\beta}_{nm}\mathcal{M}^{T,\gamma}_{mn}\mathcal{R}_{nn}^{\alpha}\Bigg]\boldsymbol{E}_{T,\beta}\boldsymbol{E}_{T,\gamma}
			-Re\sum_{m \neq n, p \neq n}\Bigg[\frac{(\epsilon_{m,\boldsymbol{k}}^{(0)}+\epsilon_{p,\boldsymbol{k}}^{(0)}-2\mu)}{\epsilon_{nm}}\boldsymbol{\mathcal{R}}_{nm}^{\alpha} \boldsymbol{\mathcal{R}}_{mp}^{\beta}\mathcal{M}_{pn}^{T,\gamma}\\&
            +\mathcal{M}^{T,\beta}_{nm}\mathcal{R}_{mp}^{\alpha}\mathcal{M}^{T,\gamma}_{pn}\Bigg]\boldsymbol{E}_{T,\beta}\boldsymbol{E}_{T,\gamma}
			-Re\sum_{m \neq n}\Bigg[\mathcal{M}^{T,\beta}_{nm}i\partial_{\alpha}\mathcal{M}^{T,\gamma}_{mn}+\frac{(\epsilon_{m,\boldsymbol{k}}^{(0)}-\mu)}{\epsilon_{nm}}\boldsymbol{\mathcal{R}}_{nm}^{\alpha} i\partial_{\beta}\mathcal{M}_{mn}^{T,\gamma}-\frac{(\epsilon_{m,\boldsymbol{k}}^{(0)}-\mu)}{\epsilon_{nm}}\mathcal{M}_{mn}^{T,\gamma}
			i\partial_{\beta}\boldsymbol{\mathcal{R}}_{nm}^{\alpha}\Bigg]\\&\boldsymbol{E}_{T,\beta}\boldsymbol{E}_{T,\gamma}
        -Re\sum_{m \neq n}\Bigg[\frac{\mathcal{M}^{T,\gamma}_{mn}}{\epsilon_{nm}}\mathcal{R}^{\alpha}_{nm}i\partial_{\beta}\epsilon_{m,\boldsymbol{k}}^{(0)}-\mathcal{M}^{T,\gamma}_{mn}\mathcal{R}^{\alpha}_{nm} i\partial_{\beta}\Bigg(\frac{\epsilon_{m,\boldsymbol{k}}^{(0)}-\mu}{\epsilon_{nm}}\Bigg)\Bigg]\boldsymbol{E}_{T,\beta}\boldsymbol{E}_{T,\gamma}.\\
		\end{split}
	\end{equation}
		where $\partial_{\alpha}=\partial/\partial (k_{c})_{\alpha}$ and $\mathcal{M}_{mn}^{T,\alpha}=-\frac{1}{2}\frac{\Big((\epsilon_{m,\boldsymbol{k}}^{(0)}-\mu)+(\epsilon_{n.\boldsymbol{k}}^{(0)}-\mu)\Big)}{\epsilon_{nm}}\boldsymbol{\mathcal{R}_{mn}^{\alpha}}$.
		
		\section{Derivation of second- and third-order energy corrections}\label{app:C}
		
		By using the wave-packet approach, the semi-classical energy corrected upto third-order under the external thermal field $\boldsymbol{E}_T$. The terms that contribute to the second-order correction are as follows:
		
		\begin{equation}
			\begin{split}
				\epsilon_{n,\boldsymbol{k}}^{(2)}&=\sum_{m \neq n}\int d\boldsymbol{k}d\boldsymbol{k'}C^{(0)*}_{n}(\boldsymbol{k})C_{m}^{(1)}(\boldsymbol{k'}) \bra{u_{n}(\boldsymbol{k})}-(\hat{H}_0-\mu)\boldsymbol{E}_T \cdot r_c+\hat{H'}\ket{u_{m}(\boldsymbol{k'})}+c.c.\\&
				=\sum_{m \neq n}\int d\boldsymbol{k}d\boldsymbol{k'}C^{(0)*}_{n}(\boldsymbol{k})C_{m}^{(1)}(\boldsymbol{k'}) \bra{u_{n}(\boldsymbol{k})}-\frac{1}{2}[(\hat{H}_0-\mu),\hat{\boldsymbol{r}}]_{+}\cdot \boldsymbol{E}_T\ket{u_{m}(\boldsymbol{k'})}+c.c.\\&
				=-\frac{1}{2}\boldsymbol{E}_T \cdot \sum_{m \neq n}\int d\boldsymbol{k}d\boldsymbol{k'}C^{(0)*}_{n}(\boldsymbol{k})C_{m}^{(1)}(\boldsymbol{k'})\Big((\epsilon_{n,\boldsymbol{k}}^{(0)}-\mu)+(\epsilon_{m,\boldsymbol{k'}}^{(0)}-\mu)\Big) \bra{u_{n}(\boldsymbol{k})}\hat{\boldsymbol{r}}\ket{u_{m}(\boldsymbol{k'})}+c.c.\\&
				=-\frac{1}{2}\boldsymbol{E}_T \cdot \sum_{m \neq n}\int d\boldsymbol{k}d\boldsymbol{k'}C^{(0)*}_{n}(\boldsymbol{k})C_{m}^{(1)}(\boldsymbol{k'})\Big((\epsilon_{n,\boldsymbol{k}}^{(0)}-\mu)+(\epsilon_{m,\boldsymbol{k'}}^{(0)}-\mu)\Big) \boldsymbol{\mathcal{R}}_{nm}\delta(\boldsymbol{k}-\boldsymbol{k'})+c.c.\\&
				=-\frac{1}{2}\boldsymbol{E}_T \cdot \sum_{m \neq n}\int d\boldsymbol{k}\Big((\epsilon_{n,\boldsymbol{k}}^{(0)}-\mu)+(\epsilon_{m,\boldsymbol{k}}^{(0)}-\mu)\Big)\boldsymbol{\mathcal{R}}_{nm}\mathcal{M}^{T}_{mn}|C_{n}^{(0)}(\boldsymbol{k})|^2+c.c\\&
				=-\frac{1}{2}\boldsymbol{E}_T \cdot \sum_{m \neq n}\Big((\epsilon_{n,\boldsymbol{k}}^{(0)}-\mu)+(\epsilon_{m,\boldsymbol{k}}^{(0)}-\mu)\Big)\boldsymbol{\mathcal{R}}_{nm}\mathcal{M}^{T}_{mn}+c.c.\\&
					=\frac{1}{2}Re\sum_{m \neq n}\Bigg[\frac{\Big((\epsilon_{n,\boldsymbol{k}}^{(0)}-\mu)+(\epsilon_{m,\boldsymbol{k}}^{(0)}-\mu)\Big)^2}{\epsilon_{nm}}\boldsymbol{\mathcal{R}}_{nm}^{\alpha}\boldsymbol{\mathcal{R}}_{mn}^{\beta}\Bigg] \boldsymbol{E}_{T,\alpha} \boldsymbol{E}_{T,\beta}\\&
			\end{split}
		\end{equation}
		The third-order energy correction for can be evaluated as:
		\begin{equation}\label{eq:C2}
			\begin{split}
				\epsilon^{(3)}_{n,\boldsymbol{k}}=&\int d\boldsymbol{k}d\boldsymbol{k'}\sum_{m\neq n}C_{n}^{(0)*}(\boldsymbol{k})C_{m}^{(2)}(\boldsymbol{k'})\bra{u_{n}(\boldsymbol{k})}-(\hat{H}_0-\mu)\boldsymbol{E}_T \cdot r_c+\hat{H'}\ket{u_{m}(\boldsymbol{k'})}+c.c\\& + \int d\boldsymbol{k}d\boldsymbol{k'}C_{n}^{(0)*}(\boldsymbol{k})\delta C_{n}^{(2)}(\boldsymbol{k'})\bra{u_{n}(\boldsymbol{k})}-(\hat{H}_0-\mu)\boldsymbol{E}_T \cdot r_c+\hat{H'}\ket{u_{n}(\boldsymbol{k'})}+c.c\\&
				+ \sum_{m\neq n}\sum_{p \neq n}\int d\boldsymbol{k}d\boldsymbol{k'}[C_{m}^{(1)}]^{*}(\boldsymbol{k})C_{p}^{(1)}(\boldsymbol{k'})\bra{u_{m}(\boldsymbol{k})}-(\hat{H}_0-\mu)\boldsymbol{E}_T \cdot r_c+\hat{H'}\ket{u_{k}(\boldsymbol{k'})}
			\end{split}
		\end{equation}
	The first term in Eq.(\ref{eq:C2})(denoted by $H_1$) is evaluated as:
	
	\begin{equation}
		\begin{split}
			H_1&=\int d\boldsymbol{k}d\boldsymbol{k'}\sum_{m\neq n}C_{n}^{(0)*}(\boldsymbol{k})C_{m}^{(2)}(\boldsymbol{k'})\bra{u_{n}(\boldsymbol{k})}-\frac{1}{2}[(\hat{H}_0-\mu),\hat{\boldsymbol{r}}]_{+}\cdot\boldsymbol{E}_T  \ket{u_{m}(\boldsymbol{k'})}+c.c.\\&
			=-\frac{1}{2}\boldsymbol{E}_T\cdot\sum_{m\neq n}\int d\boldsymbol{k}d\boldsymbol{k'}C_{n}^{(0)*}(\boldsymbol{k})C_{m}^{(2)}(\boldsymbol{k'})\Big((\epsilon_{n,\boldsymbol{k}}^{(0)}-\mu)+(\epsilon_{m,\boldsymbol{k'}}^{(0)}-\mu)\Big)\bra{u_{n}(\boldsymbol{k})}\hat{\boldsymbol{r}}\ket{u_{m}(\boldsymbol{k'})}+c.c\\&
			=Re\sum_{m \neq n}\Bigg[\sum_{p \neq n}\frac{\boldsymbol{E}_{T}}{2} \cdot \frac{\Big((\epsilon_{n,\boldsymbol{k}}^{(0)}-\mu)+(\epsilon_{m,\boldsymbol{k}}^{(0)}-\mu)\Big)\Big((\epsilon_{m,\boldsymbol{k}}^{(0)}-\mu)+(\epsilon_{p,\boldsymbol{k}}^{(0)}-\mu)\Big)}{\epsilon_{nm}}\boldsymbol{\mathcal{R}}_{nm}\boldsymbol{E}_{T}\cdot \boldsymbol{\mathcal{R}}_{mp}\mathcal{M}_{pn}^{T}\Bigg]\\&\hspace{0.5cm}+Re\sum_{m \neq n}\Bigg[\boldsymbol{E}_{T} \cdot\frac{\Big((\epsilon_{n,\boldsymbol{k}}^{(0)}-\mu)+(\epsilon_{m,\boldsymbol{k}}^{(0)}-\mu)\Big)(\epsilon_{m,\boldsymbol{k}}^{(0)}-\mu)}{\epsilon_{nm}}\boldsymbol{\mathcal{R}}_{nm}\boldsymbol{E}_{T}\cdot i\partial_{\boldsymbol{k_c}}\mathcal{M}_{mn}^{T}\Bigg]\\&
			\hspace{0.5cm}+Re\sum_{m \neq n}\frac{\boldsymbol{E}_{T}}{2}\cdot i\partial_{\boldsymbol{k}}\Bigg(\Big((\epsilon_{n,\boldsymbol{k}}^{(0)}-\mu)+(\epsilon_{m,\boldsymbol{k}}^{(0)}-\mu)\Big)\frac{(\epsilon_{m,\boldsymbol{k}}^{(0)}-\mu)\boldsymbol{E}_{T} \cdot\boldsymbol{\mathcal{R}}_{nm}\mathcal{M}_{mn}^{T}}{\epsilon_{nm}}\Bigg)\Bigg]\\&\hspace{0.5cm}
			-Re\sum_{m \neq n}\Bigg[\boldsymbol{E}_{T} \cdot\frac{\Big((\epsilon_{n,\boldsymbol{k}}^{(0)}-\mu)+(\epsilon_{m,\boldsymbol{k}}^{(0)}-\mu)\Big)(\epsilon_{n,\boldsymbol{k}}^{(0)}-\mu)\boldsymbol{\mathcal{R}}_{nm}\mathcal{M}_{mn}^{T}\boldsymbol{E}_{T}\cdot \mathcal{\boldsymbol{R}}_{nn}}{\epsilon_{nm}}+
			\boldsymbol{E}_{T} \cdot\Big((\epsilon_{n,\boldsymbol{k}}^{(0)}-\mu)+(\epsilon_{m,\boldsymbol{k}}^{(0)}-\mu)\Big)\\&\hspace{14cm}\boldsymbol{\mathcal{R}}_{nm}\mathcal{M}_{mn}^{T}\boldsymbol{E}_{T} \cdot \partial_{\boldsymbol{k_c}}\gamma\Bigg]
		\end{split}
	\end{equation}
	
	The second term in Eq.(\ref{eq:C2}) (denoted by $H_2$) is calcualted as:
	\begin{equation}
		\begin{split}
			H_{2}&=\int d\boldsymbol{k}d\boldsymbol{k'}C_{n}^{(0)*}(\boldsymbol{k})\delta C_{n}^{(2)}(\boldsymbol{k'})\bra{u_{n}(\boldsymbol{k})}-\frac{1}{2}[(\hat{H}_0-\mu),\hat{\boldsymbol{r}}]_{+}\cdot\boldsymbol{E}_T \ket{u_{n}(\boldsymbol{k'})}+c.c\\&
			=-\frac{\boldsymbol{E}_{T}}{2} \cdot\int d\boldsymbol{k}d\boldsymbol{k'}C_{n}^{(0)*}(\boldsymbol{k})\delta C_{n}^{(2)}(\boldsymbol{k'})\Big((\epsilon_{n,\boldsymbol{k}}^{(0)}-\mu)+(\epsilon_{n,\boldsymbol{k'}}^{(0)}-\mu)\Big)\bra{u_{n}(\boldsymbol{k})}\hat{r} \ket{u_{n}(\boldsymbol{k'})}+c.c\\&
			= -Re\sum_{m \neq n}\Bigg[(\epsilon_{n,\boldsymbol{k}}^{(0)}-\mu)\mathcal{M}_{nm}^{T}\mathcal{M}_{mn}^{T}\boldsymbol{E}_{T} \cdot \partial_{\boldsymbol{k_c}}\gamma+(\epsilon_{n,\boldsymbol{k}}^{(0)}-\mu)\mathcal{M}_{nm}^{T}\mathcal{M}_{mn}^{T}\boldsymbol{E}_{T}\cdot \boldsymbol{\mathcal{R}}_{nn}\Bigg]
		\end{split}
	\end{equation}
	The third term in Eq.(\ref{eq:C2})(denoted to $H_3$) is calculated as:
	\begin{equation}
		\begin{split}
			H_{3}&=\sum_{m\neq n}\sum_{p \neq n}\int d\boldsymbol{k}d\boldsymbol{k'}[C_{m}^{(1)}]^{*}(\boldsymbol{k})C_{p}^{(1)}(\boldsymbol{k'})\bra{u_{m}(\boldsymbol{k})}-\frac{1}{2}[(\hat{H}_0-\mu),\hat{\boldsymbol{r}}]_{+}\cdot\boldsymbol{E}_T \ket{u_{p}(\boldsymbol{k'})}\\&
			=-\frac{\boldsymbol{E}_T}{2}\cdot \sum_{m\neq n}\sum_{p \neq n}\int d\boldsymbol{k}d\boldsymbol{k'}[C_{m}^{(1)}(\boldsymbol{k})]^{*}C_{p}^{(1)}(\boldsymbol{k'})\Big((\epsilon_{m,\boldsymbol{k}}^{(0)}-\mu)+\epsilon_{p,\boldsymbol{k}}^{(0)}-\mu))\Big)\bra{u_{m}(\boldsymbol{k})}\hat{r} \ket{u_{p}(\boldsymbol{k'})}\\&
			=-Re\sum_{m \neq n}\Bigg[-(\epsilon_{m,\boldsymbol{k}}^{(0)}-\mu)\mathcal{M}^{T}_{nm}\boldsymbol{E}_{T} \cdot i\partial_{\boldsymbol{k_c}}\mathcal{M}^{T}_{mn}-(\epsilon_{m,\boldsymbol{k}}^{(0)}-\mu)\mathcal{M}^{T}_{nm}\mathcal{M}^{T}_{mn}\boldsymbol{E}_{T} \cdot \partial_{\boldsymbol{k_c}}\gamma\\&\hspace{0.5cm}-\sum_{p \neq n}\frac{(\epsilon_{m,\boldsymbol{k}}^{(0)}-\mu)+(\epsilon_{p,\boldsymbol{k}}^{(0)}-\mu)}{2}\mathcal{M}^{T}_{nm}\boldsymbol{E}_{T} \cdot \boldsymbol{\mathcal{R}}_{mp}\mathcal{M}^{T}_{pn}\Big)\Bigg]
		\end{split}
	\end{equation}
	Collecting all the terms and after cancellation the third-order energy can be written as:
	\begin{equation}
		\begin{split}
			\epsilon_{n,\boldsymbol{k}}^{(3)}&=3Re\sum_{m \neq n}\Bigg[\mathcal{M}^{T}_{nm}\boldsymbol{E}_{T} \cdot\Big((\epsilon_{m,\boldsymbol{k}}^{(0)}-\mu) i\partial_{\boldsymbol{k}}-(\epsilon_{n,\boldsymbol{k}}^{(0)}-\mu) \boldsymbol{\mathcal{R}}_{nn}\Big)\mathcal{M}^{T}_{mn}+\sum_{p \neq n}\frac{(\epsilon_{m,\boldsymbol{k}}^{(0)}-\mu)+(\epsilon_{p,\boldsymbol{k}}^{(0)}-\mu)}{2} \mathcal{M}^{T}_{nm}\mathcal{M}^{T}_{pn}\boldsymbol{E}_{T} \cdot \boldsymbol{\mathcal{R}}_{mp} \Bigg]
		\end{split}
	\end{equation}
	
	\end{widetext}
	
	\bibliographystyle{unsrt}
    \bibliography{reference}

@PREAMBLE{
	"\providecommand{\noopsort}[1]{}" 
	# "\providecommand{\singleletter}[1]{#1}%" 
}

@article{1.1984,
	author  = {Berry, M. V.},
	title   = {Quantal Phase Factors Accompanying Adiabatic Changes},
	volume  = {392},
	ISSN    = {0080-4630},
	url     = {http://dx.doi.org/10.1098/rspa.1984.0023},
	DOI     = {10.1098/rspa.1984.0023},
	number  = {1802},
	journal = {Proceedings of the Royal Society of London. A. Mathematical and Physical Sciences},
	publisher = {The Royal Society},
	year    = {1984},
	month   = mar,
	pages   = {45--57}
}

@article{2.PhysRevLett.62.2747,
	title = {Berry's phase for energy bands in solids},
	author = {Zak, J.},
	journal = {Phys. Rev. Lett.},
	volume = {62},
	issue = {23},
	pages = {2747--2750},
	numpages = {0},
	year = {1989},
	month = {Jun},
	publisher = {American Physical Society},
	doi = {10.1103/PhysRevLett.62.2747},
	url = {https://link.aps.org/doi/10.1103/PhysRevLett.62.2747}
}

@article{3.PhysRevLett.49.405,
	title = {Quantized Hall Conductance in a Two-Dimensional Periodic Potential},
	author = {Thouless, D. J. and Kohmoto, M. and Nightingale, M. P. and den Nijs, M.},
	journal = {Phys. Rev. Lett.},
	volume = {49},
	issue = {6},
	pages = {405--408},
	numpages = {0},
	year = {1982},
	month = {Aug},
	publisher = {American Physical Society},
	doi = {10.1103/PhysRevLett.49.405},
	url = {https://link.aps.org/doi/10.1103/PhysRevLett.49.405}
}

@article{4.PhysRevLett.61.2015,
	title = {Model for a Quantum Hall Effect without Landau Levels: Condensed-Matter Realization of the "Parity Anomaly"},
	author = {Haldane, F. D. M.},
	journal = {Phys. Rev. Lett.},
	volume = {61},
	issue = {18},
	pages = {2015--2018},
	numpages = {0},
	year = {1988},
	month = {Oct},
	publisher = {American Physical Society},
	doi = {10.1103/PhysRevLett.61.2015},
	url = {https://link.aps.org/doi/10.1103/PhysRevLett.61.2015}
}

@article{5.RevModPhys.82.1959,
	title = {Berry phase effects on electronic properties},
	author = {Xiao, Di and Chang, Ming-Che and Niu, Qian},
	journal = {Rev. Mod. Phys.},
	volume = {82},
	issue = {3},
	pages = {1959--2007},
	numpages = {0},
	year = {2010},
	month = {Jul},
	publisher = {American Physical Society},
	doi = {10.1103/RevModPhys.82.1959},
	url = {https://link.aps.org/doi/10.1103/RevModPhys.82.1959}
}

@article{5.b.Provost1980,
	title = {Riemannian structure on manifolds of quantum states},
	volume = {76},
	ISSN = {1432-0916},
	url = {http://dx.doi.org/10.1007/BF02193559},
	DOI = {10.1007/bf02193559},
	number = {3},
	journal = {Communications in Mathematical Physics},
	publisher = {Springer Science and Business Media LLC},
	author = {Provost,  J. P. and Vallee,  G.},
	year = {1980},
	month = Sept,
	pages = {289–301}
}

@book{fubini1904sulle,
	title={Sulle metriche definite da una forma hermitiana: nota},
	author={Fubini, Guido},
	year={1904},
	publisher={Office graf. C. Ferrari}
}

@article{Study1905,
	title = {Karzeste Wege im komplexen Gebiet},
	volume = {60},
	ISSN = {1432-1807},
	url = {http://dx.doi.org/10.1007/BF01457616},
	DOI = {10.1007/bf01457616},
	number = {3},
	journal = {Mathematische Annalen},
	publisher = {Springer Science and Business Media LLC},
	author = {Study,  E.},
	year = {1905},
	month = Sept,
	pages = {321–378}
}

@article{6.PhysRevB.47.1651,
	title = {Theory of polarization of crystalline solids},
	author = {King-Smith, R. D. and Vanderbilt, David},
	journal = {Phys. Rev. B},
	volume = {47},
	issue = {3},
	pages = {1651--1654},
	numpages = {0},
	year = {1993},
	month = {Jan},
	publisher = {American Physical Society},
	doi = {10.1103/PhysRevB.47.1651},
	url = {https://link.aps.org/doi/10.1103/PhysRevB.47.1651}
}

@article{7.RevModPhys.66.899,
	title = {Macroscopic polarization in crystalline dielectrics: the geometric phase approach},
	author = {Resta, Raffaele},
	journal = {Rev. Mod. Phys.},
	volume = {66},
	issue = {3},
	pages = {899--915},
	numpages = {0},
	year = {1994},
	month = {Jul},
	publisher = {American Physical Society},
	doi = {10.1103/RevModPhys.66.899},
	url = {https://link.aps.org/doi/10.1103/RevModPhys.66.899}
}

@article{8.PhysRevLett.95.137205,
	title = {Orbital Magnetization in Periodic Insulators},
	author = {Thonhauser, T. and Ceresoli, Davide and Vanderbilt, David and Resta, R.},
	journal = {Phys. Rev. Lett.},
	volume = {95},
	issue = {13},
	pages = {137205},
	numpages = {4},
	year = {2005},
	month = {Sep},
	publisher = {American Physical Society},
	doi = {10.1103/PhysRevLett.95.137205},
	url = {https://link.aps.org/doi/10.1103/PhysRevLett.95.137205}
}

@article{9.RevModPhys.82.3045,
	title = {Colloquium: Topological insulators},
	author = {Hasan, M. Z. and Kane, C. L.},
	journal = {Rev. Mod. Phys.},
	volume = {82},
	issue = {4},
	pages = {3045--3067},
	numpages = {0},
	year = {2010},
	month = {Nov},
	publisher = {American Physical Society},
	doi = {10.1103/RevModPhys.82.3045},
	url = {https://link.aps.org/doi/10.1103/RevModPhys.82.3045}
}

@article{10.RevModPhys.83.1057,
	title = {Topological insulators and superconductors},
	author = {Qi, Xiao-Liang and Zhang, Shou-Cheng},
	journal = {Rev. Mod. Phys.},
	volume = {83},
	issue = {4},
	pages = {1057--1110},
	numpages = {0},
	year = {2011},
	month = {Oct},
	publisher = {American Physical Society},
	doi = {10.1103/RevModPhys.83.1057},
	url = {https://link.aps.org/doi/10.1103/RevModPhys.83.1057}
}

@article{11.RevModPhys.88.021004,
	title = {Colloquium: Topological band theory},
	author = {Bansil, A. and Lin, Hsin and Das, Tanmoy},
	journal = {Rev. Mod. Phys.},
	volume = {88},
	issue = {2},
	pages = {021004},
	numpages = {37},
	year = {2016},
	month = {Jun},
	publisher = {American Physical Society},
	doi = {10.1103/RevModPhys.88.021004},
	url = {https://link.aps.org/doi/10.1103/RevModPhys.88.021004}
}

@article{12.PhysRevB.27.6083,
	title = {Quantization of particle transport},
	author = {Thouless, D. J.},
	journal = {Phys. Rev. B},
	volume = {27},
	issue = {10},
	pages = {6083--6087},
	numpages = {0},
	year = {1983},
	month = {May},
	publisher = {American Physical Society},
	doi = {10.1103/PhysRevB.27.6083},
	url = {https://link.aps.org/doi/10.1103/PhysRevB.27.6083}
}

@article{13.Yasuda2016,
	title = {Geometric Hall effects in topological insulator heterostructures},
	volume = {12},
	ISSN = {1745-2481},
	url = {http://dx.doi.org/10.1038/nphys3671},
	DOI = {10.1038/nphys3671},
	number = {6},
	journal = {Nature Physics},
	publisher = {Springer Science and Business Media LLC},
	author = {Yasuda,  K. and Wakatsuki,  R. and Morimoto,  T. and Yoshimi,  R. and Tsukazaki,  A. and Takahashi,  K. S. and Ezawa,  M. and Kawasaki,  M. and Nagaosa,  N. and Tokura,  Y.},
	year = {2016},
	month = feb,
	pages = {555–559}
}

@article{14.Huimin2025,
	title = {Quantum geometric renormalization of the Hall coefficient and unconventional Hall resistivity in ZrTe5},
	volume = {8},
	ISSN = {2399-3650},
	url = {http://dx.doi.org/10.1038/s42005-025-02294-9},
	DOI = {10.1038/s42005-025-02294-9},
	number = {1},
	journal = {Communications Physics},
	publisher = {Springer Science and Business Media LLC},
	author = {Huimin,  Xie and Bo,  Fu and Huan-Wen,  Wang and Wenyu,  Shan and Shun-Qing,  Shen},
	year = {2025},
	month = sep 
}

@article{15.PhysRevLett.93.096806,
	title = {Topological Hall Effect and Berry Phase in Magnetic Nanostructures},
	author = {Bruno, P. and Dugaev, V. K. and Taillefumier, M.},
	journal = {Phys. Rev. Lett.},
	volume = {93},
	issue = {9},
	pages = {096806},
	numpages = {4},
	year = {2004},
	month = {Aug},
	publisher = {American Physical Society},
	doi = {10.1103/PhysRevLett.93.096806},
	url = {https://link.aps.org/doi/10.1103/PhysRevLett.93.096806}
}

@article{16.PhysRevLett.102.186602,
	title = {Topological Hall Effect in the $A$ Phase of MnSi},
	author = {Neubauer, A. and Pfleiderer, C. and Binz, B. and Rosch, A. and Ritz, R. and Niklowitz, P. G. and B\"oni, P.},
	journal = {Phys. Rev. Lett.},
	volume = {102},
	issue = {18},
	pages = {186602},
	numpages = {4},
	year = {2009},
	month = {May},
	publisher = {American Physical Society},
	doi = {10.1103/PhysRevLett.102.186602},
	url = {https://link.aps.org/doi/10.1103/PhysRevLett.102.186602}
}

@article{17.PhysRevLett.102.186601,
	title = {Unusual Hall Effect Anomaly in MnSi under Pressure},
	author = {Lee, Minhyea and Kang, W. and Onose, Y. and Tokura, Y. and Ong, N. P.},
	journal = {Phys. Rev. Lett.},
	volume = {102},
	issue = {18},
	pages = {186601},
	numpages = {4},
	year = {2009},
	month = {May},
	publisher = {American Physical Society},
	doi = {10.1103/PhysRevLett.102.186601},
	url = {https://link.aps.org/doi/10.1103/PhysRevLett.102.186601}
}

@article{18.PhysRev.95.1154,
	title = {Hall Effect in Ferromagnetics},
	author = {Karplus, Robert and Luttinger, J. M.},
	journal = {Phys. Rev.},
	volume = {95},
	issue = {5},
	pages = {1154--1160},
	numpages = {0},
	year = {1954},
	month = {Sep},
	publisher = {American Physical Society},
	doi = {10.1103/PhysRev.95.1154},
	url = {https://link.aps.org/doi/10.1103/PhysRev.95.1154}
}

@article{19.Onoda2002,
	title = {Topological Nature of Anomalous Hall Effect in Ferromagnets},
	volume = {71},
	ISSN = {1347-4073},
	url = {http://dx.doi.org/10.1143/JPSJ.71.19},
	DOI = {10.1143/jpsj.71.19},
	number = {1},
	journal = {Journal of the Physical Society of Japan},
	publisher = {Physical Society of Japan},
	author = {Onoda,  Masaru and Nagaosa,  Naoto},
	year = {2002},
	month = jan,
	pages = {19–22}
}

@article{20.PhysRevLett.88.207208,
	title = {Anomalous Hall Effect in Ferromagnetic Semiconductors},
	author = {Jungwirth, T. and Niu, Qian and MacDonald, A. H.},
	journal = {Phys. Rev. Lett.},
	volume = {88},
	issue = {20},
	pages = {207208},
	numpages = {4},
	year = {2002},
	month = {May},
	publisher = {American Physical Society},
	doi = {10.1103/PhysRevLett.88.207208},
	url = {https://link.aps.org/doi/10.1103/PhysRevLett.88.207208}
}

@article{21.RevModPhys.82.1539,
	title = {Anomalous Hall effect},
	author = {Nagaosa, Naoto and Sinova, Jairo and Onoda, Shigeki and MacDonald, A. H. and Ong, N. P.},
	journal = {Rev. Mod. Phys.},
	volume = {82},
	issue = {2},
	pages = {1539--1592},
	numpages = {0},
	year = {2010},
	month = {May},
	publisher = {American Physical Society},
	doi = {10.1103/RevModPhys.82.1539},
	url = {https://link.aps.org/doi/10.1103/RevModPhys.82.1539}
}

@article{22.PhysRevLett.126.256601,
	title = {Generating a Topological Anomalous Hall Effect in a Nonmagnetic Conductor: An In-Plane Magnetic Field as a Direct Probe of the Berry Curvature},
	author = {Cullen, James H. and Bhalla, Pankaj and Marcellina, E. and Hamilton, A. R. and Culcer, Dimitrie},
	journal = {Phys. Rev. Lett.},
	volume = {126},
	issue = {25},
	pages = {256601},
	numpages = {7},
	year = {2021},
	month = {Jun},
	publisher = {American Physical Society},
	doi = {10.1103/PhysRevLett.126.256601},
	url = {https://link.aps.org/doi/10.1103/PhysRevLett.126.256601}
}

@article{23.Ghiasi2025,
	title = {Quantum spin Hall effect in magnetic graphene},
	volume = {16},
	ISSN = {2041-1723},
	url = {http://dx.doi.org/10.1038/s41467-025-60377-1},
	DOI = {10.1038/s41467-025-60377-1},
	number = {1},
	journal = {Nature Communications},
	publisher = {Springer Science and Business Media LLC},
	author = {Ghiasi,  Talieh S. and Petrosyan,  Davit and Ingla-Aynés,  Josep and Bras,  Tristan and Watanabe,  Kenji and Taniguchi,  Takashi and Mañas-Valero,  Samuel and Coronado,  Eugenio and Zollner,  Klaus and Fabian,  Jaroslav and Kim,  Philip and van der Zant,  Herre S. J.},
	year = {2025},
	month = jun 
}

@article{24.RevModPhys.87.1213,
	title = {Spin Hall effects},
	author = {Sinova, Jairo and Valenzuela, Sergio O. and Wunderlich, J. and Back, C. H. and Jungwirth, T.},
	journal = {Rev. Mod. Phys.},
	volume = {87},
	issue = {4},
	pages = {1213--1260},
	numpages = {47},
	year = {2015},
	month = {Oct},
	publisher = {American Physical Society},
	doi = {10.1103/RevModPhys.87.1213},
	url = {https://link.aps.org/doi/10.1103/RevModPhys.87.1213}
}

@article{25.PhysRevLett.95.146802,
	title = {${Z}_{2}$ Topological Order and the Quantum Spin Hall Effect},
	author = {Kane, C. L. and Mele, E. J.},
	journal = {Phys. Rev. Lett.},
	volume = {95},
	issue = {14},
	pages = {146802},
	numpages = {4},
	year = {2005},
	month = {Sep},
	publisher = {American Physical Society},
	doi = {10.1103/PhysRevLett.95.146802},
	url = {https://link.aps.org/doi/10.1103/PhysRevLett.95.146802}
}

@article{26.Bernevig2006,
	title = {Quantum Spin Hall Effect and Topological Phase Transition in HgTe Quantum Wells},
	volume = {314},
	ISSN = {1095-9203},
	url = {http://dx.doi.org/10.1126/science.1133734},
	DOI = {10.1126/science.1133734},
	number = {5806},
	journal = {Science},
	publisher = {American Association for the Advancement of Science (AAAS)},
	author = {Bernevig,  B. Andrei and Hughes,  Taylor L. and Zhang,  Shou-Cheng},
	year = {2006},
	month = dec,
	pages = {1757–1761}
}

@article{27.Rycerz2007,
	title = {Valley filter and valley valve in graphene},
	volume = {3},
	ISSN = {1745-2481},
	url = {http://dx.doi.org/10.1038/nphys547},
	DOI = {10.1038/nphys547},
	number = {3},
	journal = {Nature Physics},
	publisher = {Springer Science and Business Media LLC},
	author = {Rycerz,  A. and Tworzydło,  J. and Beenakker,  C. W. J.},
	year = {2007},
	month = feb,
	pages = {172–175}
}

@article{28.PhysRevLett.99.236809,
	title = {Valley-Contrasting Physics in Graphene: Magnetic Moment and Topological Transport},
	author = {Xiao, Di and Yao, Wang and Niu, Qian},
	journal = {Phys. Rev. Lett.},
	volume = {99},
	issue = {23},
	pages = {236809},
	numpages = {4},
	year = {2007},
	month = {Dec},
	publisher = {American Physical Society},
	doi = {10.1103/PhysRevLett.99.236809},
	url = {https://link.aps.org/doi/10.1103/PhysRevLett.99.236809}
}

@article{29.Tahir2013,
	title = {Valley polarized quantum Hall effect and topological insulator phase transitions in silicene},
	volume = {3},
	ISSN = {2045-2322},
	url = {http://dx.doi.org/10.1038/srep01075},
	DOI = {10.1038/srep01075},
	number = {1},
	journal = {Scientific Reports},
	publisher = {Springer Science and Business Media LLC},
	author = {Tahir,  M. and Schwingenschl\"{o}gl,  U.},
	year = {2013},
	month = jan 
}

@article{30.PhysRevB.111.094411,
	title = {Crystal valley Hall effect},
	author = {Tan, Chao-Yang and Gao, Ze-Feng and Yang, Huan-Cheng and Liu, Zheng-Xin and Liu, Kai and Guo, Peng-Jie and Lu, Zhong-Yi},
	journal = {Phys. Rev. B},
	volume = {111},
	issue = {9},
	pages = {094411},
	numpages = {8},
	year = {2025},
	month = {Mar},
	publisher = {American Physical Society},
	doi = {10.1103/PhysRevB.111.094411},
	url = {https://link.aps.org/doi/10.1103/PhysRevB.111.094411}
}

@article{31.Weng2015,
	title = {Quantum anomalous Hall effect and related topological electronic states},
	volume = {64},
	ISSN = {1460-6976},
	url = {http://dx.doi.org/10.1080/00018732.2015.1068524},
	DOI = {10.1080/00018732.2015.1068524},
	number = {3},
	journal = {Advances in Physics},
	publisher = {Informa UK Limited},
	author = {Weng,  Hongming and Yu,  Rui and Hu,  Xiao and Dai,  Xi and Fang,  Zhong},
	year = {2015},
	month = may,
	pages = {227–282}
}

@article{31.1.PhysRevLett.112.166601,
	title = {Field Induced Positional Shift of Bloch Electrons and Its Dynamical Implications},
	author = {Gao, Yang and Yang, Shengyuan A. and Niu, Qian},
	journal = {Phys. Rev. Lett.},
	volume = {112},
	issue = {16},
	pages = {166601},
	numpages = {5},
	year = {2014},
	month = {Apr},
	publisher = {American Physical Society},
	doi = {10.1103/PhysRevLett.112.166601},
	url = {https://link.aps.org/doi/10.1103/PhysRevLett.112.166601}
}

@article{31.2.PhysRevB.91.214405,
	title = {Geometrical effects in orbital magnetic susceptibility},
	author = {Gao, Yang and Yang, Shengyuan A. and Niu, Qian},
	journal = {Phys. Rev. B},
	volume = {91},
	issue = {21},
	pages = {214405},
	numpages = {12},
	year = {2015},
	month = {Jun},
	publisher = {American Physical Society},
	doi = {10.1103/PhysRevB.91.214405},
	url = {https://link.aps.org/doi/10.1103/PhysRevB.91.214405}
}

@article{31.3.PhysRevB.103.045401,
	title = {Thermoelectric generation of orbital magnetization in metals},
	author = {Xiao, Cong and Liu, Huiying and Zhao, Jianzhou and Yang, Shengyuan A. and Niu, Qian},
	journal = {Phys. Rev. B},
	volume = {103},
	issue = {4},
	pages = {045401},
	numpages = {5},
	year = {2021},
	month = {Jan},
	publisher = {American Physical Society},
	doi = {10.1103/PhysRevB.103.045401},
	url = {https://link.aps.org/doi/10.1103/PhysRevB.103.045401}
}

@article{31.4.PhysRevLett.129.086602,
	title = {Intrinsic Nonlinear Electric Spin Generation in Centrosymmetric Magnets},
	author = {Xiao, Cong and Liu, Huiying and Wu, Weikang and Wang, Hui and Niu, Qian and Yang, Shengyuan A.},
	journal = {Phys. Rev. Lett.},
	volume = {129},
	issue = {8},
	pages = {086602},
	numpages = {6},
	year = {2022},
	month = {Aug},
	publisher = {American Physical Society},
	doi = {10.1103/PhysRevLett.129.086602},
	url = {https://link.aps.org/doi/10.1103/PhysRevLett.129.086602}
}

@article{32.PhysRevLett.115.216806,
	title = {Quantum Nonlinear Hall Effect Induced by Berry Curvature Dipole in Time-Reversal Invariant Materials},
	author = {Sodemann, Inti and Fu, Liang},
	journal = {Phys. Rev. Lett.},
	volume = {115},
	issue = {21},
	pages = {216806},
	numpages = {5},
	year = {2015},
	month = {Nov},
	publisher = {American Physical Society},
	doi = {10.1103/PhysRevLett.115.216806},
	url = {https://link.aps.org/doi/10.1103/PhysRevLett.115.216806}
}

@article{33.Morimoto2016,
	title = {Topological nature of nonlinear optical effects in solids},
	volume = {2},
	ISSN = {2375-2548},
	url = {http://dx.doi.org/10.1126/sciadv.1501524},
	DOI = {10.1126/sciadv.1501524},
	number = {5},
	journal = {Science Advances},
	publisher = {American Association for the Advancement of Science (AAAS)},
	author = {Morimoto,  Takahiro and Nagaosa,  Naoto},
	year = {2016},
	month = may 
}

@article{34.Sinha2022,
	title = {Berry curvature dipole senses topological transition in a moiré superlattice},
	volume = {18},
	ISSN = {1745-2481},
	url = {http://dx.doi.org/10.1038/s41567-022-01606-y},
	DOI = {10.1038/s41567-022-01606-y},
	number = {7},
	journal = {Nature Physics},
	publisher = {Springer Science and Business Media LLC},
	author = {Sinha,  Subhajit and Adak,  Pratap Chandra and Chakraborty,  Atasi and Das,  Kamal and Debnath,  Koyendrila and Sangani,  L. D. Varma and Watanabe,  Kenji and Taniguchi,  Takashi and Waghmare,  Umesh V. and Agarwal,  Amit and Deshmukh,  Mandar M.},
	year = {2022},
	month = may,
	pages = {765–770}
}

@article{35.PhysRevB.103.L201202,
	title = {Nonlinear transport without spin-orbit coupling or warping in two-dimensional Dirac semimetals},
	author = {Samal, Sai Satyam and Nandy, S. and Saha, Kush},
	journal = {Phys. Rev. B},
	volume = {103},
	issue = {20},
	pages = {L201202},
	numpages = {6},
	year = {2021},
	month = {May},
	publisher = {American Physical Society},
	doi = {10.1103/PhysRevB.103.L201202},
	url = {https://link.aps.org/doi/10.1103/PhysRevB.103.L201202}
}

@article{36.Lai2021,
	title = {Third-order nonlinear Hall effect induced by the Berry-connection polarizability tensor},
	volume = {16},
	ISSN = {1748-3395},
	url = {http://dx.doi.org/10.1038/s41565-021-00917-0},
	DOI = {10.1038/s41565-021-00917-0},
	number = {8},
	journal = {Nature Nanotechnology},
	publisher = {Springer Science and Business Media LLC},
	author = {Lai,  Shen and Liu,  Huiying and Zhang,  Zhaowei and Zhao,  Jianzhou and Feng,  Xiaolong and Wang,  Naizhou and Tang,  Chaolong and Liu,  Yuanda and Novoselov,  K. S. and Yang,  Shengyuan A. and Gao,  Wei-bo},
	year = {2021},
	month = jun,
	pages = {869–873}
}

@article{37.PhysRevB.105.045118,
	title = {Berry connection polarizability tensor and third-order Hall effect},
	author = {Liu, Huiying and Zhao, Jianzhou and Huang, Yue-Xin and Feng, Xiaolong and Xiao, Cong and Wu, Weikang and Lai, Shen and Gao, Wei-bo and Yang, Shengyuan A.},
	journal = {Phys. Rev. B},
	volume = {105},
	issue = {4},
	pages = {045118},
	numpages = {7},
	year = {2022},
	month = {Jan},
	publisher = {American Physical Society},
	doi = {10.1103/PhysRevB.105.045118},
	url = {https://link.aps.org/doi/10.1103/PhysRevB.105.045118}
}

@article{38.PhysRevB.107.245141,
	title = {Third-order Hall effect in the surface states of a topological insulator},
	author = {Nag, Tanay and Das, Sanjib Kumar and Zeng, Chuanchang and Nandy, Snehasish},
	journal = {Phys. Rev. B},
	volume = {107},
	issue = {24},
	pages = {245141},
	numpages = {8},
	year = {2023},
	month = {Jun},
	publisher = {American Physical Society},
	doi = {10.1103/PhysRevB.107.245141},
	url = {https://link.aps.org/doi/10.1103/PhysRevB.107.245141}
}

@article{38.2.PhysRevB.107.075411,
	title = {Third-order intrinsic anomalous Hall effect with generalized semiclassical theory},
	author = {Xiang, Longjun and Zhang, Chao and Wang, Luyang and Wang, Jian},
	journal = {Phys. Rev. B},
	volume = {107},
	issue = {7},
	pages = {075411},
	numpages = {6},
	year = {2023},
	month = {Feb},
	publisher = {American Physical Society},
	doi = {10.1103/PhysRevB.107.075411},
	url = {https://link.aps.org/doi/10.1103/PhysRevB.107.075411}
}

@article{38.3.Xiao2006,
	title = {Berry-Phase Effect in Anomalous Thermoelectric Transport},
	volume = {97},
	ISSN = {1079-7114},
	url = {http://dx.doi.org/10.1103/PhysRevLett.97.026603},
	DOI = {10.1103/physrevlett.97.026603},
	number = {2},
	journal = {Physical Review Letters},
	publisher = {American Physical Society (APS)},
	author = {Xiao,  Di and Yao,  Yugui and Fang,  Zhong and Niu,  Qian},
	year = {2006},
	month = jul 
}

@article{39.PhysRevB.53.7010,
	title = {Berry phase, hyperorbits, and the Hofstadter spectrum: Semiclassical dynamics in magnetic Bloch bands},
	author = {Chang, Ming-Che and Niu, Qian},
	journal = {Phys. Rev. B},
	volume = {53},
	issue = {11},
	pages = {7010--7023},
	numpages = {0},
	year = {1996},
	month = {Mar},
	publisher = {American Physical Society},
	doi = {10.1103/PhysRevB.53.7010},
	url = {https://link.aps.org/doi/10.1103/PhysRevB.53.7010}
}

@article{40.PhysRevB.59.14915,
	title = {Wave-packet dynamics in slowly perturbed crystals: Gradient corrections and Berry-phase effects},
	author = {Sundaram, Ganesh and Niu, Qian},
	journal = {Phys. Rev. B},
	volume = {59},
	issue = {23},
	pages = {14915--14925},
	numpages = {0},
	year = {1999},
	month = {Jun},
	publisher = {American Physical Society},
	doi = {10.1103/PhysRevB.59.14915},
	url = {https://link.aps.org/doi/10.1103/PhysRevB.59.14915}
}

@article{41.PhysRevD.37.441,
	title = {Deformation of symplectic structure and anomalous commutators in field theories},
	author = {Kuratsuji, Hiroshi and Iida, Shinji},
	journal = {Phys. Rev. D},
	volume = {37},
	issue = {2},
	pages = {441--447},
	numpages = {0},
	year = {1988},
	month = {Jan},
	publisher = {American Physical Society},
	doi = {10.1103/PhysRevD.37.441},
	url = {https://link.aps.org/doi/10.1103/PhysRevD.37.441}
}

@article{42.PhysRevA.44.5239,
	title = {Geometric phases in the asymptotic theory of coupled wave equations},
	author = {Littlejohn, Robert G. and Flynn, William G.},
	journal = {Phys. Rev. A},
	volume = {44},
	issue = {8},
	pages = {5239--5256},
	numpages = {0},
	year = {1991},
	month = {Oct},
	publisher = {American Physical Society},
	doi = {10.1103/PhysRevA.44.5239},
	url = {https://link.aps.org/doi/10.1103/PhysRevA.44.5239}
}

@article{43.Panati2003,
	title = {Effective Dynamics for Bloch Electrons: Peierls Substitution and Beyond},
	volume = {242},
	ISSN = {0010-3616},
	url = {http://dx.doi.org/10.1007/s00220-003-0950-1},
	DOI = {10.1007/s00220-003-0950-1},
	number = {3},
	journal = {Communications in Mathematical Physics},
	publisher = {Springer Science and Business Media LLC},
	author = {Panati,  Gianluca and Spohn,  Herbert and Teufel,  Stefan},
	year = {2003},
	month = nov,
	pages = {547–578}
}

@article{44.PhysRevLett.95.137204,
	title = {Berry Phase Correction to Electron Density of States in Solids},
	author = {Xiao, Di and Shi, Junren and Niu, Qian},
	journal = {Phys. Rev. Lett.},
	volume = {95},
	issue = {13},
	pages = {137204},
	numpages = {4},
	year = {2005},
	month = {Sep},
	publisher = {American Physical Society},
	doi = {10.1103/PhysRevLett.95.137204},
	url = {https://link.aps.org/doi/10.1103/PhysRevLett.95.137204}
}

@ARTICLE{1931PhRv...37..405O,
	author = {{Onsager}, Lars},
	title = "{Reciprocal Relations in Irreversible Processes. I.}",
	journal = {Physical Review},
	year = 1931,
	month = feb,
	volume = {37},
	number = {4},
	pages = {405-426},
	doi = {10.1103/PhysRev.37.405},
	adsurl = {https://ui.adsabs.harvard.edu/abs/1931PhRv...37..405O}
}

@BOOK{Marder2010-vk,
	title     = "Condensed Matter Physics",
	author    = "Marder, Michael P",
	publisher = "Wiley-Blackwell",
	edition   =  2,
	month     =  oct,
	year      =  2010,
	address   = "Hoboken, NJ",
	language  = "en"
}

@article{59.PhysRevB.84.184406,
	title = {Rotational motion of magnons and the thermal Hall effect},
	author = {Matsumoto, Ryo and Murakami, Shuichi},
	journal = {Phys. Rev. B},
	volume = {84},
	issue = {18},
	pages = {184406},
	numpages = {9},
	year = {2011},
	month = {Nov},
	publisher = {American Physical Society},
	doi = {10.1103/PhysRevB.84.184406},
	url = {https://link.aps.org/doi/10.1103/PhysRevB.84.184406}
}

@article{60.PhysRevB.85.134411,
	title = {Effect of lattice geometry on magnon Hall effect in ferromagnetic insulators},
	author = {Ideue, T. and Onose, Y. and Katsura, H. and Shiomi, Y. and Ishiwata, S. and Nagaosa, N. and Tokura, Y.},
	journal = {Phys. Rev. B},
	volume = {85},
	issue = {13},
	pages = {134411},
	numpages = {11},
	year = {2012},
	month = {Apr},
	publisher = {American Physical Society},
	doi = {10.1103/PhysRevB.85.134411},
	url = {https://link.aps.org/doi/10.1103/PhysRevB.85.134411}
}

@article{61.PhysRevB.111.165424,
	title = {Second-order intrinsic Wiedemann-Franz law},
	author = {Zhang, Ying-Fei and Zhang, Zhi-Fan and Zhu, Zhen-Gang and Su, Gang},
	journal = {Phys. Rev. B},
	volume = {111},
	issue = {16},
	pages = {165424},
	numpages = {10},
	year = {2025},
	month = {Apr},
	publisher = {American Physical Society},
	doi = {10.1103/PhysRevB.111.165424},
	url = {https://link.aps.org/doi/10.1103/PhysRevB.111.165424}
}

@article{62.PhysRevResearch.4.013186,
	title = {Nonlinear magnon spin Nernst effect in antiferromagnets and strain-tunable pure spin current},
	author = {Kondo, Hiroki and Akagi, Yutaka},
	journal = {Phys. Rev. Res.},
	volume = {4},
	issue = {1},
	pages = {013186},
	numpages = {10},
	year = {2022},
	month = {Mar},
	publisher = {American Physical Society},
	doi = {10.1103/PhysRevResearch.4.013186},
	url = {https://link.aps.org/doi/10.1103/PhysRevResearch.4.013186}
}

@article{63.PhysRevB.107.245426,
	title = {Nonlinear magnon transport in bilayer van der Waals antiferromagnets},
	author = {Mukherjee, Rohit and Verma, Sonu and Kundu, Arijit},
	journal = {Phys. Rev. B},
	volume = {107},
	issue = {24},
	pages = {245426},
	numpages = {15},
	year = {2023},
	month = {Jun},
	publisher = {American Physical Society},
	doi = {10.1103/PhysRevB.107.245426},
	url = {https://link.aps.org/doi/10.1103/PhysRevB.107.245426}
}

@article{64.Li2024,
	title = {Intrinsic second-order magnon thermal Hall effect},
	volume = {36},
	ISSN = {1361-648X},
	url = {http://dx.doi.org/10.1088/1361-648X/ad5bb0},
	DOI = {10.1088/1361-648x/ad5bb0},
	number = {39},
	journal = {Journal of Physics: Condensed Matter},
	publisher = {IOP Publishing},
	author = {Li,  Jun-Cen and Zhu,  Zhen-Gang},
	year = {2024},
	month = July,
	pages = {395802}
}

@article{65.PhysRevB.106.035148,
	title = {Quantum theory of nonlinear thermal response},
	author = {Wang, YuanDong and Zhu, Zhen-Gang and Su, Gang},
	journal = {Phys. Rev. B},
	volume = {106},
	issue = {3},
	pages = {035148},
	numpages = {26},
	year = {2022},
	month = {Jul},
	publisher = {American Physical Society},
	doi = {10.1103/PhysRevB.106.035148},
	url = {https://link.aps.org/doi/10.1103/PhysRevB.106.035148}
}

@article{66.PhysRevLett.114.196601,
	title = {Thermal Vector Potential Theory of Transport Induced by a Temperature Gradient},
	author = {Tatara, Gen},
	journal = {Phys. Rev. Lett.},
	volume = {114},
	issue = {19},
	pages = {196601},
	numpages = {5},
	year = {2015},
	month = {May},
	publisher = {American Physical Society},
	doi = {10.1103/PhysRevLett.114.196601},
	url = {https://link.aps.org/doi/10.1103/PhysRevLett.114.196601}
}

@article{67.PhysRevB.55.2344,
	title = {Thermoelectric response of an interacting two-dimensional electron gas in a quantizing magnetic field},
	author = {Cooper, N. R. and Halperin, B. I. and Ruzin, I. M.},
	journal = {Phys. Rev. B},
	volume = {55},
	issue = {4},
	pages = {2344--2359},
	numpages = {0},
	year = {1997},
	month = {Jan},
	publisher = {American Physical Society},
	doi = {10.1103/PhysRevB.55.2344},
	url = {https://link.aps.org/doi/10.1103/PhysRevB.55.2344}
}

@article{68.PhysRevLett.131.240001,
	title = {Essay: Where Can Quantum Geometry Lead Us?},
	author = {T\"orm\"a, P\"aivi},
	journal = {Phys. Rev. Lett.},
	volume = {131},
	issue = {24},
	pages = {240001},
	numpages = {7},
	year = {2023},
	month = {Dec},
	publisher = {American Physical Society},
	doi = {10.1103/PhysRevLett.131.240001},
	url = {https://link.aps.org/doi/10.1103/PhysRevLett.131.240001}
}

@misc{69.gopalakrishnan2026intrinsicanomalousthermalhall,
	title={Intrinsic anomalous thermal hall effect as a signature of quantum metric in d-wave altermagnets}, 
	author={Rishi G. Gopalakrishnan and Srimayi Korrapati and Sumanta Tewari},
	year={2026},
	eprint={2604.28184},
	archivePrefix={arXiv},
	primaryClass={cond-mat.mes-hall},
	url={https://arxiv.org/abs/2604.28184}, 
}

@book{70.ashcroft1976solid,
	title={Solid State Physics},
	author={Ashcroft, N.W. and Mermin, N.D.},
	isbn={9780030839931},
	lccn={lc74009772},
	series={HRW international editions},
	url={https://books.google.co.in/books?id=1C9HAQAAIAAJ},
	year={1976},
	publisher={Holt, Rinehart and Winston}
}

@article{71.PhysRevLett.119.176804,
	title = {Chiral Anomaly as the Origin of the Planar Hall Effect in Weyl Semimetals},
	author = {Nandy, S. and Sharma, Gargee and Taraphder, A. and Tewari, Sumanta},
	journal = {Phys. Rev. Lett.},
	volume = {119},
	issue = {17},
	pages = {176804},
	numpages = {6},
	year = {2017},
	month = {Oct},
	publisher = {American Physical Society},
	doi = {10.1103/PhysRevLett.119.176804},
	url = {https://link.aps.org/doi/10.1103/PhysRevLett.119.176804}
}

@article{72.RevModPhys.82.3045,
	title = {Colloquium: Topological insulators},
	author = {Hasan, M. Z. and Kane, C. L.},
	journal = {Rev. Mod. Phys.},
	volume = {82},
	issue = {4},
	pages = {3045--3067},
	numpages = {0},
	year = {2010},
	month = {Nov},
	publisher = {American Physical Society},
	doi = {10.1103/RevModPhys.82.3045},
	url = {https://link.aps.org/doi/10.1103/RevModPhys.82.3045}
}

@article{73.RevModPhys.81.109,
	title = {The electronic properties of graphene},
	author = {Castro Neto, A. H. and Guinea, F. and Peres, N. M. R. and Novoselov, K. S. and Geim, A. K.},
	journal = {Rev. Mod. Phys.},
	volume = {81},
	issue = {1},
	pages = {109--162},
	numpages = {0},
	year = {2009},
	month = {Jan},
	publisher = {American Physical Society},
	doi = {10.1103/RevModPhys.81.109},
	url = {https://link.aps.org/doi/10.1103/RevModPhys.81.109}
}

@article{74.RevModPhys.83.1057,
	title = {Topological insulators and superconductors},
	author = {Qi, Xiao-Liang and Zhang, Shou-Cheng},
	journal = {Rev. Mod. Phys.},
	volume = {83},
	issue = {4},
	pages = {1057--1110},
	numpages = {0},
	year = {2011},
	month = {Oct},
	publisher = {American Physical Society},
	doi = {10.1103/RevModPhys.83.1057},
	url = {https://link.aps.org/doi/10.1103/RevModPhys.83.1057}
}

@article{75.PhysRevLett.103.266801,
	title = {Hexagonal Warping Effects in the Surface States of the Topological Insulator ${\mathrm{Bi}}_{2}{\mathrm{Te}}_{3}$},
	author = {Fu, Liang},
	journal = {Phys. Rev. Lett.},
	volume = {103},
	issue = {26},
	pages = {266801},
	numpages = {4},
	year = {2009},
	month = {Dec},
	publisher = {American Physical Society},
	doi = {10.1103/PhysRevLett.103.266801},
	url = {https://link.aps.org/doi/10.1103/PhysRevLett.103.266801}
}

@article{76.PhysRevB.107.115142,
	title = {Higher-order nonlinear anomalous Hall effects induced by Berry curvature multipoles},
	author = {Zhang, Cheng-Ping and Gao, Xue-Jian and Xie, Ying-Ming and Po, Hoi Chun and Law, K. T.},
	journal = {Phys. Rev. B},
	volume = {107},
	issue = {11},
	pages = {115142},
	numpages = {16},
	year = {2023},
	month = {Mar},
	publisher = {American Physical Society},
	doi = {10.1103/PhysRevB.107.115142},
	url = {https://link.aps.org/doi/10.1103/PhysRevB.107.115142}
}

@article{52.Nag2020,
	title = {Magneto-transport phenomena of type-I multi-Weyl semimetals in co-planar setups},
	volume = {33},
	ISSN = {1361-648X},
	url = {http://dx.doi.org/10.1088/1361-648X/abc310},
	DOI = {10.1088/1361-648x/abc310},
	number = {7},
	journal = {Journal of Physics: Condensed Matter},
	publisher = {IOP Publishing},
	author = {Nag,  Tanay and Nandy,  Snehasish},
	year = {2020},
	month = nov,
	pages = {075504}
}

@article{78.PhysRev.135.A1505,
  title = {Theory of Thermal Transport Coefficients},
  author = {Luttinger, J. M.},
  journal = {Phys. Rev.},
  volume = {135},
  issue = {6A},
  pages = {A1505--A1514},
  numpages = {0},
  year = {1964},
  month = {Sep},
  publisher = {American Physical Society},
  doi = {10.1103/PhysRev.135.A1505},
  url = {https://link.aps.org/doi/10.1103/PhysRev.135.A1505}
}

@article{79.PhysRevB.107.L201112,
  title = {Topological enhancement of nonlinear transport in unconventional point-node semimetals},
  author = {Ahn, Junyeong},
  journal = {Phys. Rev. B},
  volume = {107},
  issue = {20},
  pages = {L201112},
  numpages = {6},
  year = {2023},
  month = {May},
  publisher = {American Physical Society},
  doi = {10.1103/PhysRevB.107.L201112},
  url = {https://link.aps.org/doi/10.1103/PhysRevB.107.L201112}
}

@article{80.PhysRevX.10.041041,
  title = {Low-Frequency Divergence and Quantum Geometry of the Bulk Photovoltaic Effect in Topological Semimetals},
  author = {Ahn, Junyeong and Guo, Guang-Yu and Nagaosa, Naoto},
  journal = {Phys. Rev. X},
  volume = {10},
  issue = {4},
  pages = {041041},
  numpages = {28},
  year = {2020},
  month = {Nov},
  publisher = {American Physical Society},
  doi = {10.1103/PhysRevX.10.041041},
  url = {https://link.aps.org/doi/10.1103/PhysRevX.10.041041}
}

@article{81.Zhang2022,
  title = {Giant Berry curvature dipole density in a ferroelectric Weyl semimetal},
  volume = {7},
  ISSN = {2397-4648},
  url = {http://dx.doi.org/10.1038/s41535-022-00512-z},
  DOI = {10.1038/s41535-022-00512-z},
  number = {1},
  journal = {npj Quantum Materials},
  publisher = {Springer Science and Business Media LLC},
  author = {Zhang,  Cheng-Long and Liang,  Tian and Kaneko,  Yoshio and Nagaosa,  Naoto and Tokura,  Yoshinori},
  year = {2022},
  month = Oct 
}

@article{82.Zhang2010,
  title = {Crossover of the three-dimensional topological insulator Bi2Se3 to the two-dimensional limit},
  volume = {6},
  ISSN = {1745-2481},
  url = {http://dx.doi.org/10.1038/nphys1689},
  DOI = {10.1038/nphys1689},
  number = {8},
  journal = {Nature Physics},
  publisher = {Springer Science and Business Media LLC},
  author = {Zhang,  Yi and He,  Ke and Chang,  Cui-Zu and Song,  Can-Li and Wang,  Li-Li and Chen,  Xi and Jia,  Jin-Feng and Fang,  Zhong and Dai,  Xi and Shan,  Wen-Yu and Shen,  Shun-Qing and Niu,  Qian and Qi,  Xiao-Liang and Zhang,  Shou-Cheng and Ma,  Xu-Cun and Xue,  Qi-Kun},
  year = {2010},
  month = June,
  pages = {584–588}
}

@article{83.PhysRevB.85.195442,
  title = {Topological limit of ultrathin quasi-free-standing Bi${}_{2}$Te${}_{3}$ films grown on Si(111)},
  author = {Liu, Yang and Bian, Guang and Miller, T. and Bissen, Mark and Chiang, T.-C.},
  journal = {Phys. Rev. B},
  volume = {85},
  issue = {19},
  pages = {195442},
  numpages = {7},
  year = {2012},
  month = {May},
  publisher = {American Physical Society},
  doi = {10.1103/PhysRevB.85.195442},
  url = {https://link.aps.org/doi/10.1103/PhysRevB.85.195442}
}

@article{Chen2010,
  title = {Massive Dirac Fermion on the Surface of a Magnetically Doped Topological Insulator},
  volume = {329},
  ISSN = {1095-9203},
  url = {http://dx.doi.org/10.1126/science.1189924},
  DOI = {10.1126/science.1189924},
  number = {5992},
  journal = {Science},
  publisher = {American Association for the Advancement of Science (AAAS)},
  author = {Chen,  Y. L. and Chu,  J.-H. and Analytis,  J. G. and Liu,  Z. K. and Igarashi,  K. and Kuo,  H.-H. and Qi,  X. L. and Mo,  S. K. and Moore,  R. G. and Lu,  D. H. and Hashimoto,  M. and Sasagawa,  T. and Zhang,  S. C. and Fisher,  I. R. and Hussain,  Z. and Shen,  Z. X.},
  year = {2010},
  month = Aug,
  pages = {659–662}
}

@article{Hunt2013,
  title = {Massive Dirac Fermions and Hofstadter Butterfly in a van der Waals Heterostructure},
  volume = {340},
  ISSN = {1095-9203},
  url = {http://dx.doi.org/10.1126/science.1237240},
  DOI = {10.1126/science.1237240},
  number = {6139},
  journal = {Science},
  publisher = {American Association for the Advancement of Science (AAAS)},
  author = {Hunt,  B. and Sanchez-Yamagishi,  J. D. and Young,  A. F. and Yankowitz,  M. and LeRoy,  B. J. and Watanabe,  K. and Taniguchi,  T. and Moon,  P. and Koshino,  M. and Jarillo-Herrero,  P. and Ashoori,  R. C.},
  year = {2013},
  month = June,
  pages = {1427–1430}
}

@article{84.PhysRevLett.104.126803,
  title = {Tunable Rashba Spin-Orbit Interaction at Oxide Interfaces},
  author = {Caviglia, A. D. and Gabay, M. and Gariglio, S. and Reyren, N. and Cancellieri, C. and Triscone, J.-M.},
  journal = {Phys. Rev. Lett.},
  volume = {104},
  issue = {12},
  pages = {126803},
  numpages = {4},
  year = {2010},
  month = {Mar},
  publisher = {American Physical Society},
  doi = {10.1103/PhysRevLett.104.126803},
  url = {https://link.aps.org/doi/10.1103/PhysRevLett.104.126803}
}

@article{85.PhysRevB.110.L241405,
  title = {Intrinsic nonlinear conductivity induced by quantum geometry in altermagnets and measurement of the in-plane N\'eel vector},
  author = {Ezawa, Motohiko},
  journal = {Phys. Rev. B},
  volume = {110},
  issue = {24},
  pages = {L241405},
  numpages = {6},
  year = {2024},
  month = {Dec},
  publisher = {American Physical Society},
  doi = {10.1103/PhysRevB.110.L241405},
  url = {https://link.aps.org/doi/10.1103/PhysRevB.110.L241405}
}

@article{86.PhysRevB.108.165412,
  title = {Intrinsic nonlinear thermal Hall transport of magnons: A quantum kinetic theory approach},
  author = {Varshney, Harsh and Mukherjee, Rohit and Kundu, Arijit and Agarwal, Amit},
  journal = {Phys. Rev. B},
  volume = {108},
  issue = {16},
  pages = {165412},
  numpages = {17},
  year = {2023},
  month = {Oct},
  publisher = {American Physical Society},
  doi = {10.1103/PhysRevB.108.165412},
  url = {https://link.aps.org/doi/10.1103/PhysRevB.108.165412}
}

@article{87.5bns-qkgl,
  title = {Symmetry-enforced third-order nonlinear thermal Hall effects in altermagnets},
  author = {Li, Yun-Mei and Yao, Jiacheng and Wang, Hua and Chang, Kai},
  journal = {Phys. Rev. B},
  volume = {114},
  issue = {14},
  pages = {L140406},
  numpages = {7},
  year = {2026},
  month = {Sep},
  publisher = {American Physical Society},
  doi = {10.1103/5bns-qkgl},
  url = {https://link.aps.org/doi/10.1103/5bns-qkgl}
}
\end{document}